%% file: main.tex
\documentclass[11pt]{article}
\usepackage[margin=1in]{geometry}
\usepackage{amsmath,amssymb,amsthm,mathtools}
\usepackage{booktabs,array,multirow}
\usepackage{algorithm,algpseudocode}
\usepackage[dvipsnames]{xcolor}
\usepackage{graphicx}
\usepackage{enumitem}
\usepackage{caption}
\usepackage[numbers,sort&compress]{natbib}
\usepackage[colorlinks=true,linkcolor=blue!60!black,citecolor=green!40!black,urlcolor=blue!60!black]{hyperref}
\usepackage[capitalise,nameinlink]{cleveref}
\newcolumntype{P}[1]{>{\raggedright\arraybackslash}p{#1}}
\newtheorem{theorem}{Theorem}
\newtheorem{lemma}[theorem]{Lemma}
\newtheorem{proposition}[theorem]{Proposition}
\newtheorem{corollary}[theorem]{Corollary}
\theoremstyle{definition}
\newtheorem{definition}[theorem]{Definition}
\newtheorem{problem}{Problem}
\newtheorem{assumption}{Assumption}
\crefname{assumption}{Assumption}{Assumptions}

\newtheorem{example}[theorem]{Example}
\theoremstyle{remark}
\newtheorem{remark}[theorem]{Remark}

\newcommand{\C}{\mathbb{C}}
\newcommand{\R}{\mathbb{R}}
\providecommand{\ket}[1]{|#1\rangle}
\providecommand{\bra}[1]{\langle #1|}
\newcommand{\norm}[1]{\lVert #1\rVert}
\newcommand{\dist}{\operatorname{dist}}
\newcommand{\Lab}{\mathcal{L}}
\newcommand{\Sig}{\Sigma_K}
\newcommand{\Apad}{A_{\mathrm{pad}}}
\DeclareMathOperator{\spec}{spec}

\title{Contour-Integral Quantum Algorithm for Nonlinear Dynamics}
\author{Soumyadip Das$^{1}$, Mehul Pandita$^{1}$, Ugo Varetto$^{2}$, Jingbo B.\ Wang$^{1}$\\[6pt]
\small $^{1}$Centre for Quantum Information, Simulation and Algorithms,\\
\small The University of Western Australia, Perth, WA 6009, Australia\\[3pt]
\small $^{2}$Pawsey Supercomputing Research Centre, Perth, WA 6152, Australia}
\date{}

\begin{document}
\input{part1}
\input{part2}
\input{part3}

\input{part_cert}
\input{part3b}
\input{part4}

\input{part5}

\end{document}

%% file: part1.tex
\maketitle

\begin{abstract}
Carleman linearization turns a quadratic differential equation into a linear system on tensor powers of the state. An open problem is to simulate this lift with a cost that does not grow explicitly with the evolution time when the lifted generator is non-normal and need not be dissipative. We resolve it for unforced, time-independent systems by writing the lifted evolution as a contour integral of resolvents. The resolvent of the truncated lift terminates exactly, which bounds its norm without diagonalization, certifies the contour error of the non-normal lift, and writes the physical output as a finite sum over merge histories. From this we prove the end-to-end cost of the black-box route, which inverts the lift by quantum singular value transformation, including its regime without explicit time dependence. We show that Carleman truncation is the Taylor polynomial of the solution in its amplitude, and certify a truncation order valid for all times even when the lift is not dissipative and existing sufficient conditions fail: in closed form under a gap condition, and by a computer-assisted verification beyond it. A second, node-coherent construction never inverts the lift and so avoids its stiffness. Both constructions are compiled and verified by simulation.
\end{abstract}

{\setcounter{tocdepth}{1}\tableofcontents}
\newpage

%=====================================================================
\section{Introduction}\label{sec:intro}
%=====================================================================
Many problems in fluid dynamics, transport and reaction kinetics reduce to integrating a nonlinear ordinary differential equation obtained by spatial discretization. Quantum algorithms can store an $n$-dimensional state in $O(\log n)$ qubits and act on it coherently, and quantum linear-system and linear-ODE algorithms~\cite{HHL2009,Berry2017,GSLW2019,An2023LCHS} make this representation useful for linear dynamics. Because unitary evolution is linear, nonlinear dynamics require an embedding. Carleman linearization introduces the tensor powers $x^{\otimes\ell}$ of the state and truncates the resulting infinite linear hierarchy at degree $K$. For dissipative quadratic systems it underlies the first efficient quantum algorithm~\cite{Liu2021}, with subsequent improvements in precision, scope and convergence theory~\cite{Krovi2023,Costa2025,Jennings2025,Wang2026pivot}.

The truncated linear system must still be evolved, and only its first block is physical. Existing implementations evolve the whole lift: by time stepping or linear-system solving~\cite{Liu2021,Krovi2023,Costa2025}, by linear combinations of Hamiltonian simulations (LCHS)~\cite{An2023LCHS,LiAn2026}, or by LCHS with a permutation-matrix representation (PMR) of the Carleman generator~\cite{Sabharwal2026}. Contour-integral methods offer a different route, writing $e^{TA}$ as a weighted sum of resolvents $(z_mI-A)^{-1}$~\cite{Takahira2020,Takahira2021,Tong2021,JiangAn2026}; Jiang and An~\cite{JiangAn2026} analysed this route completely for linear problems, and a contour-based matrix decomposition~\cite{Wang2025CBMD} writes holomorphic non-Hermitian matrix functions as combinations of Hermitian components without assuming diagonalizability; both concern linear dynamics and do not exploit Carleman structure. Li and An sketched it for Carleman embeddings of homogeneous, time-independent systems: discretize Cauchy's integral, implement each resolvent of the full lift with a quantum linear-system solver, and combine nodes by linear combination of unitaries~\cite[Sec.~5.3.3]{LiAn2026}. Their motivation is that for non-resonant systems the truncated Carleman system can fail to be dissipative even when the embedding converges, so that dissipative LCHS-based fast-forwarding does not apply. They identify a complete rigorous analysis of the contour approach as an open problem.

\begin{figure}[t]
\centering
\includegraphics[width=\textwidth]{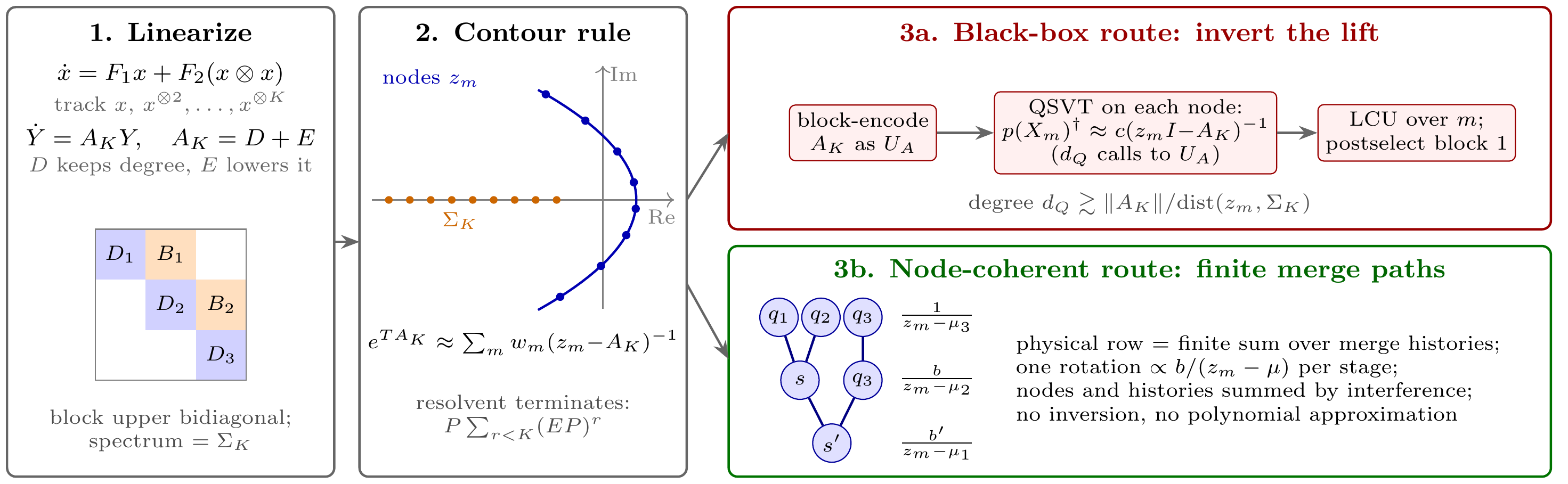}
\caption{Overview. \textbf{1.}~Carleman linearization gives a block upper-bidiagonal generator $A_K=D+E$ whose spectrum is the set $\Sigma_K$ of eigenvalue sums. \textbf{2.}~A contour rule writes $e^{TA_K}$ as a weighted sum of resolvents, and the degree structure makes each resolvent a terminating Neumann series. The two constructions then diverge. \textbf{3a.}~The black-box route block-encodes $A_K$, inverts $z_mI-A_K$ at every node by QSVT, and adds the nodes; its degree grows with $\|A_K\|$. \textbf{3b.}~The node-coherent route uses the terminating series directly: when the linear part is diagonal, the physical block row is a finite sum over merge histories weighted by $\sum_mw_m\prod_j(z_m-\mu_j)^{-1}$, which the circuit builds with one reciprocal rotation per stage, summing nodes and histories by interference.}
\label{fig:overview}
\end{figure}

\paragraph{This work.} We show that the degree structure of the Carleman lift makes the contour route far more explicit than a black-box resolvent. Writing the lifted generator as $A_K=D+E$, where $D$ preserves tensor degree and $E$ lowers it,
\begin{equation}\label{eq:intro-neumann}
(zI-A_K)^{-1}=P(z)\sum_{r=0}^{K-1}[EP(z)]^r,\qquad P(z)=(zI-D)^{-1},
\end{equation}
holds exactly with no smallness condition. Its spectrum, its norm and its blocks are therefore explicit. When the linear part is diagonal in a known basis, the physical block row of \eqref{eq:intro-neumann} becomes a finite sum over merge histories (ordered sequences of adjacent tensor-factor merges), each weighted by $\prod_j(z-\mu_j)^{-1}$, where $\mu_j$ is the running eigenvalue sum at degree $j$. For $K=2$ this reduces, after summing over contour nodes, to the familiar second-order Carleman formula with first divided differences of $e^{T\lambda}$ (\cref{ex:K2}). We use this structure three times: to make the black-box route of~\cite{LiAn2026} rigorous, to certify a truncation order that holds for all times, and to build a node-coherent algorithm that never inverts the lift (\cref{fig:overview}).

\paragraph{Main results.} Results (II) and (III) together answer the question left open in~\cite{LiAn2026}: for strictly stable lifts, including non-dissipative ones, both the contour solver and the truncation order are independent of the evolution time. Results (IV) and (V) go further and remove the cost of inverting the stiff lift.
\begin{enumerate}[label=\textbf{(\Roman*)},leftmargin=2.6em,itemsep=2pt]
\item \emph{Structure and certified contour error} (\cref{thm:resolvent,thm:dd,thm:certified}). The spectrum of $A_K$ is the set of eigenvalue sums; its resolvent norm is bounded by the spectral norm of a $K\times K$ matrix of block norms, without diagonalizability, so the bound stays finite at resonances. Path coefficients of a contour rule are divided differences of $R_M(\lambda)=\sum_mw_m/(z_m-\lambda)$, so the contour error of the non-normal lift is bounded by derivatives of a scalar function on a convex set containing the running sums, and a priori by the scalar error on a neighbourhood of that set (\cref{cor:apriori}).
\item \emph{Black-box route} (\cref{thm:route1,cor:ff,prop:Mbound,thm:nonres,prop:lower}). An explicit block-encoding of the lift, the end-to-end guarantee, the regime without explicit dependence on $T$ for strictly stable linear parts, which does not require dissipativity of the lift, and an explicit node count. Combined with the non-resonant truncation bound of~\cite{Jennings2025}, this gives an unconditional end-to-end complexity for non-resonant systems with $R_\Delta<1$. Combined with the analytic certificate of (III), it gives an end-to-end complexity whose truncation order depends on $T$ only through $\norm{x(T)}e^{aT}$, also when the lift is not dissipative and $R_P,R_\Delta>1$ (\cref{thm:nonres-unif}), completing the analysis left open in~\cite{LiAn2026} under a gap condition. A degree lower bound shows that QSVT inversion at fixed node normalization needs degree growing linearly in $\norm{A_K}$, hence quadratically in the grid resolution for diffusive problems.
\item \emph{Truncation certified for all times} (\cref{lem:taylor,thm:bromwich,thm:linearization,cor:certificate,thm:analytic}). Carleman truncation is the amplitude Taylor polynomial of the solution. An inverse Laplace integral of the terminating resolvent bounds every Taylor coefficient uniformly in time while keeping the phases and damping rates of every merge history. Poincar\'e linearization, checked by majorants with the exact divisors, bounds the radius of convergence for all times at once, without a trajectory bound as input. Together they certify a truncation order independent of $T$ for strictly stable lifts where dissipativity, $R_P<1$ and $R_\Delta<1$ all fail. Under a smallness condition relative to the normalized non-resonance gap, the majorants solve in closed form, which gives a pen-and-paper proof with bounds that decay at the slowest linear rate (\cref{thm:analytic}); it covers a non-dissipative instance with $R_P=111.6$, but its constants are large. Beyond that condition, the computed certificate is within a factor $1.7$--$1.9$ of the truth on the running example; its tail closure is a floating-point computer-assisted verification (\cref{rem:verify}).
\item \emph{Node-coherent algorithm} (\cref{alg:route2}, \cref{thm:route2}). Each stage applies a reversible label merge and a rotation controlled by a computed eigenvalue sum; postselection sums all merge histories and nodes by interference. The algorithm never inverts the lift and stores no per-pair or per-history coefficient, and at a fixed grid its end-to-end complexity is unconditional (\cref{thm:nc-e2e}).
\item \emph{Normalization and cost} (\cref{cor:Kuniform,thm:grid,cor:burgers}). The normalization is independent of the truncation order under a stage-wise dissipation condition and, with a weighted unpreparation schedule, independent of the grid for one-dimensional diffusive problems at fixed order. For periodic Burgers dynamics with band-limited data, the expected cost of an $\epsilon$-accurate output state is polylogarithmic in $n$, conditional on Carleman and contour accuracy. This is robustness under refinement, not an advantage: at fixed physical parameters the solution is resolved by $O(1)$ modes, and classical spectral solvers are then also essentially independent of $n$. Separately, the merge-history structure gives a truncation bound that is uniform in time and needs only strict stability of $F_1$ (\cref{prop:timeuniform}).
\item \emph{Scope and verification} (\cref{sec:bc,sec:numerics}). Routed couplings for periodic, Dirichlet and Neumann discretizations. Compiled node-coherent circuits reproduce $x_M(T)/\Lambda$ to $10^{-13}$ in gate-level simulation; benchmarks against the nonlinear solution show the error falling from $20\%$ for the linearized problem to $0.6\%$ at $K=4$. Both constructions are compiled on a common non-resonant instance of~\cite{LiAn2026}, where the node-coherent circuit needs about $3.7\times10^3$ times fewer two-qubit gates per accepted output, and grid refinement confirms the degree growth of the black-box route.
\end{enumerate}
\Cref{tab:comparison} positions the construction relative to existing Carleman-based approaches. The comparison concerns structure, not cost: we do not claim a speedup over these methods or over classical simulation.

\begin{table}[t]
\centering\small
\caption{Structural comparison with Carleman-based quantum approaches. ``Lift'' denotes the truncated Carleman system of dimension $\sum_{\ell\le K}n^\ell$.}
\label{tab:comparison}
\begin{tabular}{@{}P{3.0cm}P{5.4cm}P{6.2cm}@{}}
\toprule
Approach & Primitive applied to the lift & Treatment of the physical output\\
\midrule
Time stepping / QLSA \cite{Liu2021,Krovi2023,Costa2025} & linear-system solve for the full lifted evolution & evolve the full lift; project or measure the first block\\
LCHS \cite{An2023LCHS,LiAn2026} & Hamiltonian simulations of the full lift & evolve the full lift\\
LCHS with PMR \cite{Sabharwal2026} & diagonal masks and shift/modular-adder permutations inside LCHS, with a stabilizing shift & evolve the full lift; postselect the first block\\
Contour sketch \cite[Sec.~5.3.3]{LiAn2026} & QSVT resolvent of the full lift at each node; LCU over nodes & heuristic; rigorous analysis stated as open\\
\midrule
Black-box route (this work) & as the sketch, with an explicit block-encoding of the lift & postselect the first block; rigorous, degree $\propto\norm{A_K}$\\
Node-coherent route (this work) & no lift inversion: one reciprocal rotation and one label merge per stage, controlled by eigenvalue sums & only the physical block row is synthesized; certified contour error\\
\bottomrule
\end{tabular}
\end{table}

\paragraph{Organization.} The paper is written to be read in order. \Cref{sec:background} explains the three ingredients (Carleman linearization, contour integrals and the quantum tools) on simple examples and states precisely what was missing in the contour sketch of~\cite{LiAn2026}. \Cref{sec:setting} fixes the problem, the assumptions and the notation, and introduces a two-mode running example. \Cref{sec:structure} derives the structure of the lift and evaluates every result on the running example. \Cref{sec:warmup} builds the simplest node-coherent circuit ($K=2$) by hand and introduces the ingredients shared by both constructions. \Cref{sec:route1} presents the black-box route and explains why its cost grows with the grid; \cref{sec:route2} presents the general node-coherent algorithm. \Cref{sec:norm} analyses normalization, error and cost, and \cref{sec:bc} gives the couplings for standard boundary conditions. \Cref{sec:numerics} reports the numerical verification, organized by the question each experiment answers, and \cref{sec:discussion} discusses limitations and open problems. Technical lemmas are collected in the appendices.

%=====================================================================
\section{Background}\label{sec:background}
%=====================================================================
This section introduces the three ingredients of the paper at the level needed to follow the rest: how a nonlinear PDE becomes a quadratic ODE (\cref{sec:pde}), how Carleman linearization turns that ODE into a linear one (\cref{sec:carleman}), how a contour integral expresses the solution of a linear ODE (\cref{sec:contour-prelim}), and which quantum tools implement such expressions (\cref{sec:toolkit}). \Cref{sec:gap} then states what is missing in the existing contour proposal.

\subsection{From a nonlinear PDE to a quadratic ODE}\label{sec:pde}
Consider the viscous Burgers equation $u_t+uu_x=\nu u_{xx}$ on a periodic interval, discretized on $n$ grid points $x_j=jh$, $h=2\pi/n$. Writing $uu_x=\frac12(u^2)_x$ and using centred differences gives the conservative scheme
\begin{equation}\label{eq:burgers}
\dot u_j=\frac{\nu}{h^2}(u_{j+1}-2u_j+u_{j-1})-\frac{u_{j+1}^2-u_{j-1}^2}{4h},\qquad h=\frac{2\pi}n .
\end{equation}
This is a system of $n$ ODEs whose right-hand side has a linear part (diffusion) and a quadratic part (advection), i.e.\ it has the form
\begin{equation}\label{eq:ode-pre}
\dot x=F_1x+F_2(x\otimes x),\qquad F_1\in\C^{n\times n},\ F_2\in\C^{n\times n^2}.
\end{equation}
The matrices depend on the coordinates. In the grid basis $F_1$ is the tridiagonal second difference. In the Fourier basis, with coefficients $a_q=n^{-1}\sum_ju_je^{-2\pi ijq/n}$, diffusion becomes diagonal, $\lambda_q=-(4\nu/h^2)\sin^2(\pi q/n)$, and the product of two plane waves is a plane wave, so the quadratic term couples a pair of modes $(p,r)$ only to the mode $p+r\bmod n$:
\begin{equation}\label{eq:burgers-fourier}
\dot a_s=\lambda_sa_s+\sum_{p+r\equiv s}b(p,r)\,a_pa_r,\qquad b(p,r)=-\tfrac i2\,d_{p\oplus r},\quad d_q=h^{-1}\sin(2\pi q/n).
\end{equation}
Two features of \eqref{eq:burgers-fourier} drive everything in this paper: the linear part is \emph{diagonal} with explicitly computable entries, and each pair of input labels is sent to \emph{one} output label by a simple reversible rule (modular addition). We return to both in \cref{sec:setting}. The eigenvalues $\lambda_q$ range down to $-4\nu/h^2=-\nu n^2/\pi^2$, so the linear part becomes stiffer as the grid is refined; how an algorithm's cost depends on this range is a central question below.

\subsection{Carleman linearization}\label{sec:carleman}
\begin{figure}[t]
\centering
\includegraphics[width=0.95\textwidth]{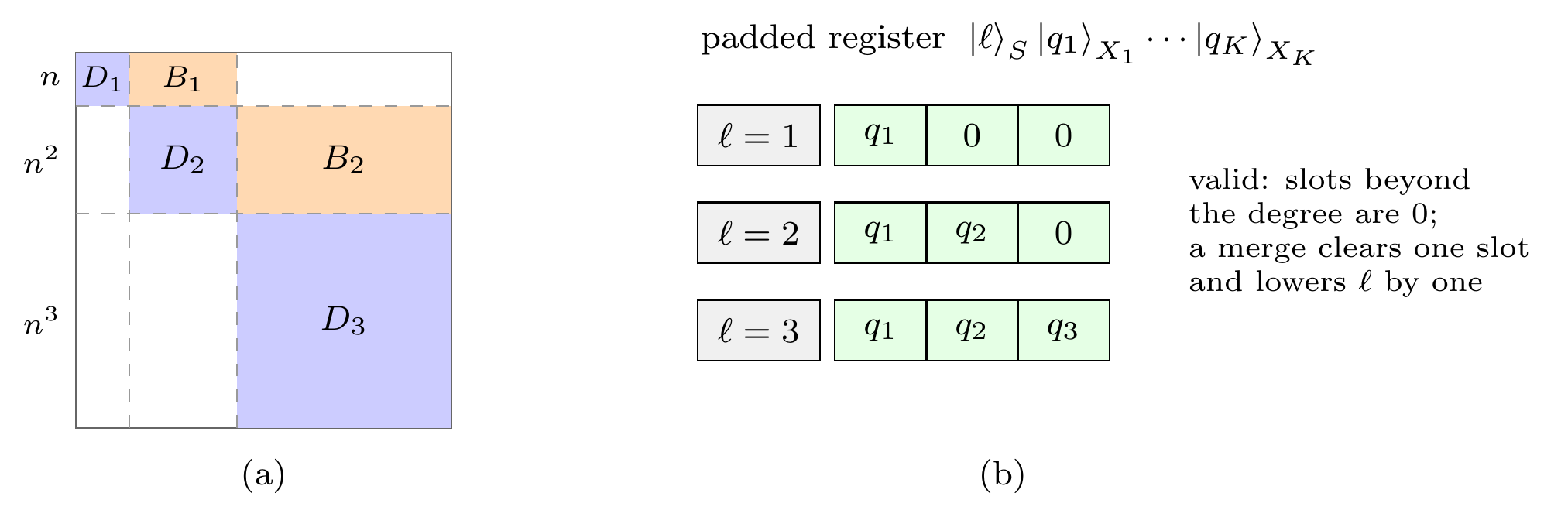}
\caption{(a) Block structure of the Carleman generator $A_3=D+E$, drawn to scale for $n=2$: diagonal blocks $D_\ell$ are Kronecker sums of $F_1$, superdiagonal blocks $B_\ell$ apply $F_2$ to adjacent pairs. (b) The same lift on qubits: a degree register and $K$ label slots, with unused slots set to $0$; a merge clears one slot and lowers the degree by one.}
\label{fig:blocks}
\end{figure}

The difficulty with \eqref{eq:ode-pre} is the product $x\otimes x$. Carleman linearization treats the tensor powers $x^{\otimes2},x^{\otimes3},\dots$ as new variables. By the product rule,
\begin{equation}\label{eq:hierarchy}
\frac{d}{dt}x^{\otimes\ell}=D_\ell\,x^{\otimes\ell}+B_\ell\,x^{\otimes(\ell+1)},
\end{equation}
where $D_\ell$ applies $F_1$ to each of the $\ell$ tensor factors and $B_\ell$ applies $F_2$ to each adjacent pair of factors, \emph{merging} two factors into one (explicit formulas in \eqref{eq:blocks}). Each equation involves the next higher power, so the hierarchy is infinite and linear. Truncating it at degree $K$, by dropping $B_Kx^{\otimes(K+1)}$, and collecting $Y=(x,x^{\otimes2},\dots,x^{\otimes K})$ gives a \emph{linear} system $\dot Y=A_KY$. Its generator is block upper bidiagonal (\cref{fig:blocks}a): diagonal blocks $D_\ell$ keep the degree, superdiagonal blocks $B_\ell$ lower it by one. Only the first block of $Y$ is the physical state; the others are auxiliary.

\begin{example}[Running example, $n=2$, $K=2$]\label{ex:lift}
Take $F_1=\mathrm{diag}(\lambda_0,\lambda_1)$ and $F_2=f_2\begin{psmallmatrix}0&1&0&0\\1&0&0&-1/2\end{psmallmatrix}$, the non-resonant Model~3 of~\cite{LiAn2026}, with damping added: $\lambda_0=-0.05-i$, $\lambda_1=-2$, $f_2=0.5$, $x_0=(1,0.3)$, $T=1$. Ordering $Y=(x_0,x_1,x_0x_0,x_0x_1,x_1x_0,x_1x_1)$,
\[
A_2=\left(\begin{array}{cc|cccc}
\lambda_0&0&0&f_2&0&0\\
0&\lambda_1&f_2&0&0&-f_2/2\\\hline
&&2\lambda_0&&&\\
&&&\lambda_0+\lambda_1&&\\
&&&&\lambda_0+\lambda_1&\\
&&&&&2\lambda_1
\end{array}\right).
\]
The upper-right block is $F_2$ itself, and the eigenvalues are the diagonal entries $\lambda_0,\lambda_1,2\lambda_0,\lambda_0+\lambda_1,2\lambda_1$: sums of eigenvalues of $F_1$. We use this example throughout \cref{sec:structure,sec:warmup}, and compile it in \cref{sec:compiled}.
\end{example}

Truncation is an approximation, and the error $x_K(T)-x(T)$ must be controlled separately from everything else in this paper. Known sufficient conditions are dissipativity with a small ratio of nonlinear to linear strength~\cite{Liu2021,Krovi2023,Costa2025}, its extension to strictly stable $F_1$ through Lyapunov-weighted norms~\cite{Jennings2025}, non-resonance of the eigenvalues of $F_1$~\cite{Jennings2025,Wu2024,LiAn2026}, and related conditions~\cite{Amini2022,Wang2026pivot,Boreale2026}. \Cref{prop:carleman} gives an elementary finite-time bound, and \cref{sec:certificate} gives a certificate that holds for all times under strict stability. The cost of the lift is its size: it has dimension $\sum_{\ell\le K}n^\ell$, which is why a quantum representation in $O(K\log n)$ qubits is attractive. In the running example, $K=2$ already brings the relative error at $T=1$ to $6.8\times10^{-2}$, and $K=4$ to $4.5\times10^{-3}$.

\subsection{Matrix exponentials as contour integrals}\label{sec:contour-prelim}
\begin{figure}[t]
\centering
\includegraphics[width=0.85\textwidth]{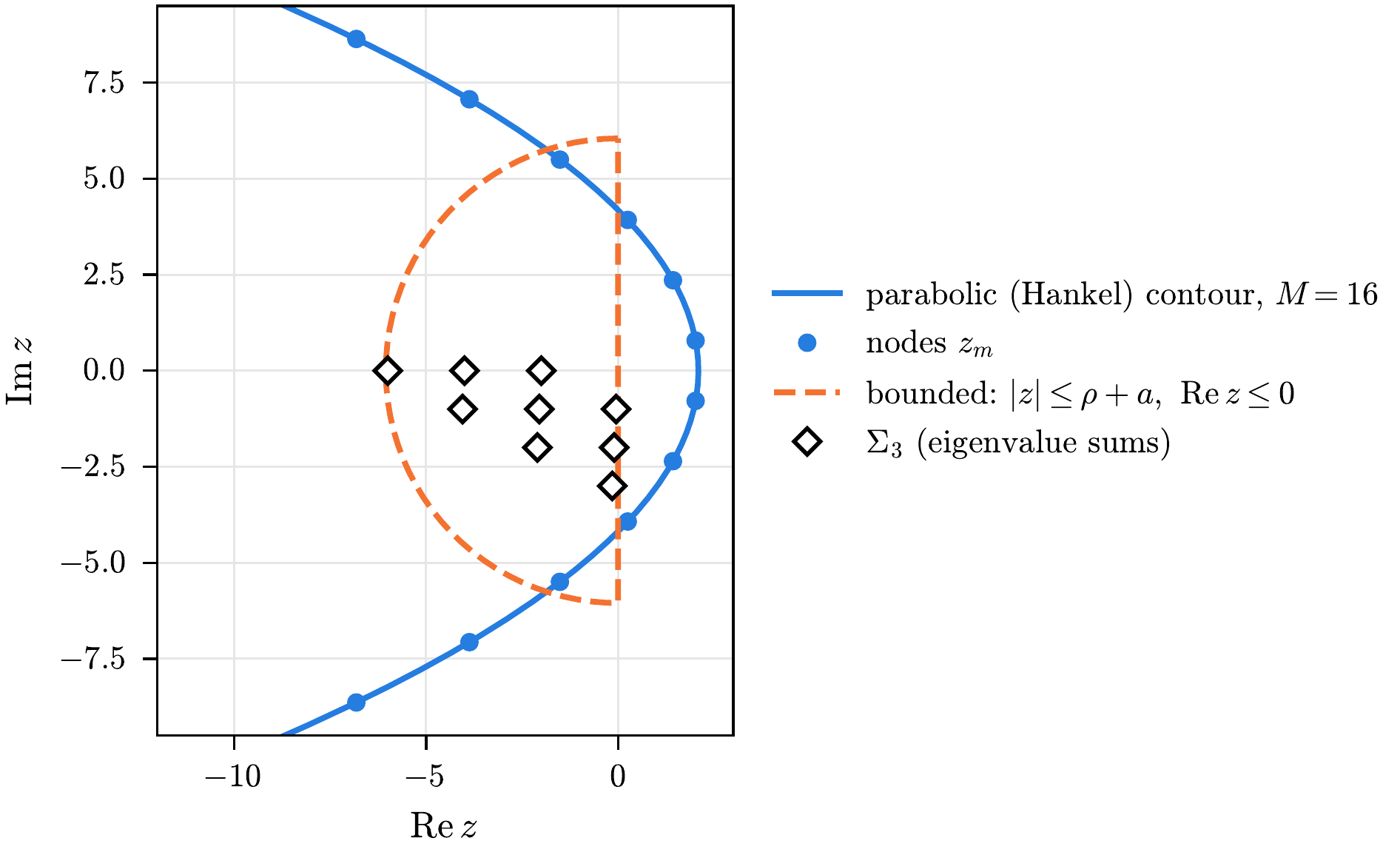}
\caption{Eigenvalue sums $\Sigma_3$ (diamonds) for the running example (the compiled circuits use $K=2$, i.e.\ the subset $\Sigma_2$), with a parabolic Hankel contour ($M=16$) and the bounded contour $\partial\{|z|\le\rho+a,\ \operatorname{Re}z\le0\}$ of \cref{cor:ff}. Eigenvalue sums close to the imaginary axis make the damping $a$ the controlling scale of the resolvent norm.}
\label{fig:contours}
\end{figure}

For a scalar $\lambda$ and a closed contour $\Gamma$ that winds once around $\lambda$, Cauchy's integral formula gives $e^{T\lambda}=\frac1{2\pi i}\oint_\Gamma e^{Tz}(z-\lambda)^{-1}dz$. The same holds for a matrix $A$ once $\Gamma$ encloses its whole spectrum, and a quadrature rule with nodes $z_m$ and weights $w_m$ (which absorb $e^{Tz_m}$ and $dz$) turns the integral into a finite sum of resolvents:
\begin{equation}\label{eq:cauchy}
e^{TA}=\frac1{2\pi i}\oint_\Gamma e^{Tz}(zI-A)^{-1}\,dz\ \approx\ \sum_{m=0}^{M-1}w_m(z_mI-A)^{-1}.
\end{equation}
The final time $T$ appears only in the scalar weights; each term needs one linear solve at a shifted matrix, with no time stepping. This is why contour methods can, in favourable cases, have a cost with no explicit dependence on $T$. Two families of contours are used (\cref{fig:contours}). \emph{Hankel contours}, such as the parabola of Weideman and Trefethen~\cite{WeidemanTrefethen2007}, $z(\vartheta)=(M/T)(0.1309-0.1194\vartheta^2+0.25i\vartheta)$ at midpoints of $[-\pi,\pi]$, open to the left and converge exponentially in $M$ for spectra near the negative real axis; their weight sum $W_M=\sum_m|w_m|$ grows slowly with $M$ (\cref{lem:WM}). \emph{Bounded contours}~\cite{JiangAn2026}, such as $\partial\{|z|\le\rho+a,\ \operatorname{Re}z\le a\}$, keep $|e^{Tz}|$ bounded but converge only algebraically.

Two quantities set the quantum cost of \eqref{eq:cauchy}: the weights $|w_m|$ and the resolvent norms $\norm{(z_mI-A)^{-1}}$. For a normal matrix the latter equal $1/\dist(z_m,\spec A)$. The Carleman generator is \emph{not} normal, and then both statements that make contour rules easy to analyse fail. The resolvent norm can greatly exceed $1/\dist$, and accuracy of the scalar rule on $\spec(A)$ does not imply accuracy for $A$: for $A=\begin{psmallmatrix}\lambda&c\\0&\mu\end{psmallmatrix}$ the off-diagonal entry of $g(A)$ is $c\,(g(\lambda)-g(\mu))/(\lambda-\mu)$, a divided difference, which a rule can get wrong even when it reproduces $g(\lambda)$ and $g(\mu)$ well. \Cref{sec:structure} shows that for Carleman lifts both quantities can nevertheless be controlled exactly.

\subsection{Quantum tools}\label{sec:toolkit}
We use four standard tools.
\emph{Block-encoding.} A unitary $U$ is an $(\alpha,a,0)$-block-encoding of a matrix $A$ if its top-left block is $A/\alpha$: $(\bra{0^a}\otimes I)U(\ket{0^a}\otimes I)=A/\alpha$. Applying $U$ and measuring $a$ ancillas in $\ket{0^a}$ applies $A/\alpha$ to the system.
\emph{Linear combination of unitaries (LCU).} Given block-encodings $U_j$ of $A_j$, preparing an index register, applying $U_j$ controlled on $j$, and unpreparing block-encodes $\sum_jc_jA_j$ with normalization $\sum_j|c_j|\alpha_j$. Complex coefficients are handled by placing their phases in the preparation and real amplitudes in the unpreparation.
\emph{Quantum singular value transformation (QSVT).} For an odd real polynomial $p$ with $|p|\le1$ on $[-1,1]$, QSVT applies $p$ to the singular values of a block-encoded matrix using $\deg p$ calls to $U$ or $U^\dagger$~\cite{GSLW2019}. Inverting a matrix with smallest singular value $\delta$ needs an odd $p\approx c/x$ on $[\delta,1]$, of degree $O(\delta^{-1}\log(1/\varepsilon))$; the degree is the dominant cost.
\emph{One-qubit amplitude encoding.} Any complex number $h$ with $|h|\le1$ is the $\ket0\to\ket0$ amplitude of three rotations,
\begin{equation}\label{eq:amp}
\bra0R_y(\theta)R_z(2\phi)R_y(\theta)\ket0=\cos\theta\cos\phi-i\sin\phi=h,\qquad \sin\phi=-\operatorname{Im}h,\ \cos\theta=\operatorname{Re}h/\cos\phi .
\end{equation}
If $h$ depends on the contents of other registers, the rotations are controlled by those registers; this is a multiplexed rotation~\cite{Mottonen2004}, or $(\theta,\phi)$ is computed by reversible fixed-point arithmetic. All our circuits end with \emph{postselection}: if the accepted branch carries the unnormalized vector $v/\Lambda$ with known $\Lambda$, the acceptance probability is $\norm v^2/\Lambda^2$, and amplitude amplification reduces the expected number of repetitions to $O(\Lambda/\norm v)$. The normalization $\Lambda$ is therefore the figure of merit of every construction in this paper.

\subsection{The contour route for Carleman lifts, and what was missing}\label{sec:gap}
Li and An proposed applying \eqref{eq:cauchy} to the Carleman generator~\cite[Sec.~5.3.3]{LiAn2026}: block-encode $A_K$; for each node implement $(z_mI-A_K)^{-1}$ by QSVT; add the nodes by LCU; postselect the first block. They gave a heuristic argument that the cost has no explicit $T$-dependence when $F_1$ is strictly stable, and stated a rigorous analysis as open. Making it rigorous requires answering three questions, each of which is complicated by non-normality:
\begin{enumerate}[label=(Q\arabic*),itemsep=1pt]
\item How large is $\norm{(z_mI-A_K)^{-1}}$? This sets the QSVT degree. The bound $\kappa_S/\dist$ via the eigenvector condition number~\cite{JiangAn2026} is infinite at resonances, where $A_K$ is not diagonalizable.
\item How accurate is the contour rule for the non-normal lift? Scalar accuracy on the spectrum is not enough (\cref{sec:contour-prelim}).
\item How is $A_K$ block-encoded, and what is the end-to-end cost?
\end{enumerate}
\Cref{sec:structure} answers (Q1) and (Q2), and \cref{sec:route1} answers (Q3). Combined with a non-resonant truncation bound from the literature~\cite{Jennings2025}, these answers give a complete end-to-end complexity for strictly stable, non-resonant systems with $R_\Delta<1$ (\cref{thm:nonres}). The answer to (Q3) contains a negative result: the QSVT degree must grow with $\norm{A_K}$, which for diffusion grows like $n^2$. Li and An's argument also needs a truncation order that does not grow with $T$. For strictly stable lifts that are not dissipative, \cref{sec:certificate} supplies one by a certificate built from the same resolvent structure. The structure found in \cref{sec:structure} also shows that the lift never needs to be inverted, and this leads to the node-coherent algorithm of \cref{sec:warmup,sec:route2}.

%=====================================================================
\section{Setting, assumptions and notation}\label{sec:setting}
%=====================================================================
\subsection{Problem}\label{sec:problem}
We consider
\begin{equation}\label{eq:ode}
\dot x=F_1x+F_2(x\otimes x),\qquad x(0)=x_0\in\C^n ,
\end{equation}
with $F_1$ and $F_2$ time-independent, and we assume that the solution exists on $[0,T]$. Under an invertible change of coordinates $y=Sx$, $F_1\mapsto SF_1S^{-1}$ and $F_2\mapsto SF_2(S^{-1}\otimes S^{-1})$; all quantities below refer to one declared coordinate system. For $\ell\ge1$ let $\mathcal H_\ell=(\C^n)^{\otimes\ell}$ and
\begin{equation}\label{eq:blocks}
D_\ell=\sum_{a=1}^{\ell}I^{\otimes(a-1)}\otimes F_1\otimes I^{\otimes(\ell-a)},\qquad
B_\ell=\sum_{a=1}^{\ell}I^{\otimes(a-1)}\otimes F_2\otimes I^{\otimes(\ell-a)}:\mathcal H_{\ell+1}\to\mathcal H_\ell .
\end{equation}
The $a$th summand of $B_\ell$ merges tensor factors $a$ and $a+1$. The truncated lift is $\dot Y=A_KY$, $Y(0)=Y_0=\bigoplus_\ell x_0^{\otimes\ell}$, with $A_K=D+E$, $D=\bigoplus_\ell D_\ell$ and $E_{\ell,\ell+1}=B_\ell$. With $\Pi_1$ the projection onto the first block, the retained solution is $x_K(T)=\Pi_1e^{TA_K}Y_0$. A contour rule with nodes $z_m\notin\spec(A_K)$ and weights $w_m$ defines its approximation and two scalar functions associated with the rule:
\begin{equation}\label{eq:xM}
x_M(T)=\sum_{m=0}^{M-1}w_m\,\Pi_1(z_mI-A_K)^{-1}Y_0,\qquad R_M(\lambda)=\sum_m\frac{w_m}{z_m-\lambda},\qquad W_M=\sum_m|w_m|.
\end{equation}
$R_M$ is the rule's approximation to $e^{T\lambda}$. Three errors separate the circuit output $v_C$ from the true solution: truncation, $x_K-x$; quadrature, $x_M-x_K$; and implementation, $v_C-x_M$. We report $\epsilon_{\rm lift}=\norm{v_C-x_K(T)}/\norm{x_K(T)}$ and $\epsilon_{\rm nl}=\norm{v_C-x(T)}/\norm{x(T)}$.

\subsection{Assumptions}
Each assumption is followed by what it means for the Burgers example of \cref{sec:pde}.
\begin{assumption}[Homogeneity]\label{as:hom}
\Cref{eq:ode} has no constant forcing and time-independent coefficients.
\end{assumption}
Forcing would add blocks that raise the degree and destroy the triangular structure on which \cref{sec:structure} rests. Burgers dynamics without a source satisfies \cref{as:hom}, and this assumption alone suffices for \cref{sec:structure} and for the black-box route.
\begin{assumption}[Diagonal linear part]\label{as:diag}
In the working coordinates $F_1=\mathrm{diag}(\lambda_q)_{q\in\Lab}$, and $\lambda_q$ can be evaluated coherently from the label $q$. The label set is encoded in $q_b=\lceil\log_2|\Lab'|\rceil$ qubits for an extended label set $\Lab'\supseteq\Lab$, and $L=2^{q_b}$.
\end{assumption}
For Burgers in Fourier coordinates, $\Lab=\{0,\dots,n-1\}$ and $\lambda_q=-(4\nu/h^2)\sin^2(\pi q/n)$ is a closed-form function of $q$; the discrete sine and cosine transforms play the same role for Dirichlet and Neumann closures (\cref{sec:bc}). The extended set $\Lab'$ is needed when a merge can produce an index outside $\Lab$ whose coefficient is zero.
\begin{assumption}[Routed coupling]\label{as:route}
There are $R$ routes with label maps $\sigma_t:\Lab\times\Lab\to\Lab'$, flags $\phi_t\in\{0,1\}^f$ and coefficients $b_t$ such that
\begin{equation}\label{eq:route}
F_2\ket{p,r}=\sum_{t=1}^Rb_t(p,r)\ket{\sigma_t(p,r)},\qquad b_t(p,r)=0\ \text{whenever}\ \sigma_t(p,r)\notin\Lab,
\end{equation}
each map $(p,r)\mapsto(\sigma_t(p,r),r,\phi_t(p,r))$ is injective and reversibly computable, and $b_t$ is coherently computable from $(t,\sigma_t,r,\phi_t)$. Write $\bar b=\max|b_t|$.
\end{assumption}
\Cref{as:route} says that $F_2$ sends each input pair to at most $R$ outputs by simple rules, and that the rule can be run on a quantum computer as a reversible map that keeps $r$ (so that $p$ can be recovered). For periodic Burgers, $R=1$, $f=0$, $\sigma(p,r)=p+r\bmod n$ (a modular adder) and $b(p,r)=-\frac i2d_{p\oplus r}$, from \eqref{eq:burgers-fourier}. In the running example, $R=1$, $\sigma(p,r)=p\oplus r\oplus1$, $b(0,0)=b(0,1)=f_2$, $b(1,0)=0$ and $b(1,1)=-f_2/2$. Dirichlet and Neumann closures need $R=2$ routes (sum and difference of wavenumbers) and a flag bit that records a reflection (\cref{sec:bc}).
\begin{assumption}[Input]\label{as:input}
$\rho=\norm{x_0}_2>0$ is known and a unitary $U_x\ket0=\rho^{-1}\sum_q(x_0)_q\ket q$ with a fixed phase convention is available. Repeated preparation produces $x_0^{\otimes\ell}/\rho^\ell$; this is repeated preparation of a classically specified state, not cloning.
\end{assumption}

With these assumptions, the computational task is the following.

\medskip\noindent\fbox{\begin{minipage}{0.965\textwidth}
\begin{problem}[Final-state preparation]\label{prob:main}
\emph{Given:} (i) a reversible circuit that computes $\lambda_q$ from the label $q$ to $\tau$ bits (\cref{as:diag}); (ii) reversible circuits for the route maps $\sigma_t,\phi_t$ and for the coefficients $b_t$ (\cref{as:route}); (iii) the state preparation $U_x$ and the norm $\rho=\norm{x_0}_2$ (\cref{as:input}); (iv) a final time $T>0$, an accuracy $\epsilon\in(0,1)$, a lower bound $\xi\le\norm{x(T)}_2$ and, where the chosen truncation bound needs it, an upper bound on the solution ($\bar x\ge\max_{t\le T}\norm{x(t)}_2$, or componentwise bounds $\bar X_q\ge\max_{t\le T}|x_q(t)|$).

\emph{Output:} with probability at least $2/3$, a flagged quantum state $\ket\psi$ with $\norm{\ket\psi-x(T)/\norm{x(T)}_2}_2\le\epsilon$.

\emph{Cost:} the number of calls to $U_x$ and of one- and two-qubit gates, with the arithmetic for $\lambda_q$, $b_t$, the contour nodes and the rotation angles counted in the $\tau$-bit model of \cref{app:technical}; for the black-box route, also the number of calls to the block-encoding $U_A$.
\end{problem}
\end{minipage}}\medskip

\noindent Our theorems are stated with output accuracy $2\epsilon$; apply them with $\epsilon/2$. Full classical readout of $x(T)$ is not part of the task: the norm $\norm{x(T)}_2$ is estimated from the acceptance frequency, and observables from repeated copies of $\ket\psi$ (\cref{sec:e2e}). Lower bounds on $\norm{x(T)}_2$ are part of the input, as in all postselected Carleman algorithms; for conservative dynamics such as periodic Burgers they follow from a conserved quantity.

\subsection{Model systems and notation}\label{sec:models}
\Cref{tab:models} lists the systems used. The Burgers examples carry the grid-dependence questions; the low-dimensional models of~\cite{LiAn2026} carry the questions about dissipativity, resonance and time; damped Korteweg--de Vries (KdV) probes a regime outside existing theory. \Cref{tab:notation} collects the symbols used repeatedly.

\begin{table}[t]
\centering\small
\caption{Model systems. All satisfy \cref{as:hom,as:diag}; routes are listed as $(R,f)$.}
\label{tab:models}
\begin{tabular}{@{}P{3.0cm}P{4.6cm}P{1.4cm}P{5.3cm}@{}}
\toprule
System & Linear part $\lambda_q$ & Routes & Role\\
\midrule
Periodic Burgers & $-(4\nu/h^2)\sin^2(\pi q/n)$ (Fourier) & $(1,0)$ & grid-uniform normalization; benchmark against the nonlinear solution; compiled circuits\\
Dirichlet Burgers & $-(4\nu/h^2)\sin^2(\theta_k/2)$ (sine) & $(2,1)$ & uniformity in $K$; grid refinement of both routes\\
Neumann reaction--diffusion & $-(4D/h^2)\sin^2(\pi k/2N)+\varrho_1$ & $(2,1)$ & cosine-basis routes\\
Li--An Model 2 & $\{0,-1\}$ (resonant) & $(1,0)$ & resolvent bound at resonance\\
Li--An Model 3, damped (running example) & $\{-\eta-i,-2\}$ & $(1,0)$ & both routes compiled; stability without dissipativity\\
Damped KdV & $-\nu k^2+ic_3k^3$ (Fourier) & $(1,0)$ & beyond existing convergence theory\\
\bottomrule
\end{tabular}
\end{table}

\begin{table}[t]
\centering\small
\caption{Notation used throughout.}
\label{tab:notation}
\begin{tabular}{@{}P{2.6cm}P{12.0cm}@{}}
\toprule
Symbol & Meaning\\
\midrule
$F_1,F_2$; $\lambda_q$ & linear and quadratic parts of \eqref{eq:ode}; eigenvalues of $F_1$ indexed by labels $q\in\Lab$\\
$K$; $A_K=D+E$ & truncation order; Carleman generator, degree-preserving part $D$, degree-lowering part $E$\\
$x_K$, $x_M$ & exact truncated solution; its contour approximation \eqref{eq:xM}\\
$z_m,w_m$; $M$; $W_M$ & contour nodes and weights; number of nodes; $\sum_m|w_m|$\\
$\mu(q)$; $\Sig$ & eigenvalue sum $\sum_i\lambda_{q_i}$ of a label tuple; set of all such sums up to degree $K$\\
$\sigma_t,\phi_t,b_t$; $R,f$ & route maps, flags and coefficients of \cref{as:route}; number of routes, flag bits\\
$q_b$, $L=2^{q_b}$ & qubits per label slot; size of a slot\\
$\rho$ & $\norm{x_0}_2$\\
$\Lambda$ & normalization: accepted amplitude is $x_M/\Lambda$; $p_{\rm acc}=\norm{x_M}^2/\Lambda^2$\\
$\alpha_m,\beta_{m,d}$ & scales of the node-coherent rotations \eqref{eq:scales}\\
$\Xi_d$, $\Theta_{m,\ell}$ & normalization of one merge stage; of one (node, degree) branch \eqref{eq:Lambda}\\
$\kappa_d$; $G_m$ & stage-wise dissipation parameter \eqref{eq:kappa}; weighted-unpreparation factor (\cref{thm:grid})\\
$\alpha_A$, $d_Q$, $\delta$ & block-encoding normalization of the lift; QSVT degree; inversion threshold (black-box route)\\
\bottomrule
\end{tabular}
\end{table}

%% file: part2.tex
%=====================================================================
\section{Structure of the Carleman lift}\label{sec:structure}
%=====================================================================
The idea of this section is simple. $E$ only ever lowers the degree, so any product containing more than $K-1$ factors of $E$ vanishes. Hence the resolvent is a \emph{finite} expression in the degree-preserving blocks, and when $F_1$ is diagonal those blocks are diagonal too. Everything below (spectrum, resolvent norm, contour error, and both circuits) follows from this observation. Write $\Sig=\{\lambda_{q_1}+\dots+\lambda_{q_\ell}:1\le\ell\le K\}$ for the set of \emph{running eigenvalue sums}.

\subsection{Spectrum, terminating resolvent and its norm}
\begin{lemma}[Spectrum]\label{lem:spectrum}
Under \cref{as:hom}, $A_K$ is block upper bidiagonal and $\spec(A_K)=\bigcup_\ell\spec(D_\ell)$. If $F_1$ is diagonalizable, $\spec(A_K)=\Sig$.
\end{lemma}
\begin{proof}
$E$ maps degree $\ell+1$ to degree $\ell$, so $\det(zI-A_K)=\prod_\ell\det(zI-D_\ell)$, and the eigenvalues of a Kronecker sum are the sums of the eigenvalues of its terms.
\end{proof}
In the running example, $\Sigma_2=\{\lambda_0,\lambda_1,2\lambda_0,\lambda_0+\lambda_1,2\lambda_1\}=\{-0.05-i,\,-2,\,-0.1-2i,\,-2.05-i,\,-4\}$, the diagonal of $A_2$. For Burgers, $\Sig$ extends to $-K\cdot4\nu/h^2$, so the spectrum the contour must enclose grows like $Kn^2$. Constant forcing breaks the lemma, because it adds degree-raising blocks; and the undamped Model~3 of~\cite{LiAn2026}, $F_1=\mathrm{diag}(-i,-2)$, has the purely imaginary sums $-i\ell$, so no contour in $\operatorname{Re}z<0$ encloses its spectrum. This is why we add damping in the running example.

\begin{proposition}[Terminating resolvent]\label{prop:neumann}
Under \cref{as:hom}, for $z\notin\spec(A_K)$, \eqref{eq:intro-neumann} holds, and the $(\ell,m)$ block, $m\ge\ell$, of the resolvent equals $P_\ell(z)B_\ell P_{\ell+1}(z)\cdots B_{m-1}P_m(z)$, where $P_\ell(z)=(zI-D_\ell)^{-1}$.
\end{proposition}
\begin{proof}
$zI-A_K=[I-EP(z)](zI-D)$, and $EP$ lowers the degree, so $(EP)^K=0$ and $(I-EP)^{-1}=\sum_{r<K}(EP)^r$. Reading off blocks gives the second claim.
\end{proof}
The identity uses only that $E$ strictly lowers degree, so it extends to polynomial nonlinearities without constant term. It is an algebraic statement about the finite lift, not a convergence statement about the infinite hierarchy. Since only the physical block is needed, only the first block row matters:

\begin{proposition}[Physical block row]\label{prop:row}
Let $T_1(z)=P_1(z)$ and $T_\ell(z)=P_1(z)B_1P_2(z)\cdots B_{\ell-1}P_\ell(z)$ for $\ell\ge2$. Then $x_M(T)=\sum_mw_m\sum_{\ell=1}^KT_\ell(z_m)x_0^{\otimes\ell}$.
\end{proposition}
\begin{proof}
$P(EP)^r$ maps degree $\ell$ to degree $\ell-r$, so its first block is nonzero only for $r=\ell-1$, where it equals $T_\ell$.
\end{proof}
Read from right to left, $T_\ell(z)x_0^{\otimes\ell}$ starts from $\ell$ copies of the input, applies a diagonal reciprocal $P_\ell$, merges two factors with $B_{\ell-1}$, applies $P_{\ell-1}$, and so on down to one factor. For $K=2$ and diagonal $F_1$,
\begin{equation}\label{eq:rowK2}
[x_M(T)]_s=\sum_mw_m\Big[\frac{(x_0)_s}{z_m-\lambda_s}+\sum_{(p,r):\,\sigma(p,r)=s}\frac{b(p,r)\,(x_0)_p(x_0)_r}{(z_m-\lambda_s)(z_m-\lambda_p-\lambda_r)}\Big].
\end{equation}
This formula is the whole computation for $K=2$, and the circuit of \cref{sec:warmup} implements it term by term.

\begin{theorem}[Block-norm resolvent bound]\label{thm:resolvent}
Under \cref{as:hom}, let $z\notin\spec(A_K)$, $p_\ell(z)=\norm{(zI-D_\ell)^{-1}}$ and $e_\ell=\norm{B_\ell}$. Define the upper-triangular $N(z)\in\R^{K\times K}$ by $N_{\ell\ell}=p_\ell$ and $N_{\ell m}=p_\ell\prod_{j=\ell}^{m-1}e_jp_{j+1}$ for $m>\ell$. Then
\begin{equation}\label{eq:resbound}
\norm{(zI-A_K)^{-1}}\le\norm{N(z)}_2\le\sum_{r=0}^{K-1}\bar p^{\,r+1}\bar e^{\,r},\qquad \bar p=\max_\ell p_\ell,\ \bar e=\max_\ell e_\ell .
\end{equation}
If $F_1$ is normal then $p_\ell(z)=1/\dist(z,\spec(D_\ell))$, and $e_\ell\le\ell\norm{F_2}$.
\end{theorem}
\begin{proof}
By \cref{prop:neumann} the $(\ell,m)$ block $G_{\ell m}$ of the resolvent satisfies $\norm{G_{\ell m}}\le N_{\ell m}$. For $y=(y_m)_m$, $\norm{(Gy)_\ell}\le\sum_m\norm{G_{\ell m}}\norm{y_m}\le(N\eta)_\ell$ with $\eta_m=\norm{y_m}$, so $\norm{Gy}\le\norm N_2\norm y$. The $r$th superdiagonal of $N$ has entries at most $\bar p^{\,r+1}\bar e^{\,r}$ and spectral norm equal to its largest entry. A normal matrix has resolvent norm equal to the reciprocal distance to its spectrum.
\end{proof}
This answers (Q1) of \cref{sec:gap}. Products of the inverses $((\lambda_{i_1}+\dots+\lambda_{i_m})I-F_1)^{-1}$ over eigenvalue sums also control the non-resonant truncation analysis of~\cite{Wu2024}; \cref{thm:resolvent} uses the same block structure to bound the full resolvent at complex $z$ on the contour, without eigenvectors and including resonant lifts. On the bounded contour of \cref{cor:ff}, the running example has $\sup_z\norm{(zI-A_2)^{-1}}=20.5$ and \eqref{eq:resbound} gives $22.8$.
\begin{remark}[Resonance]\label{rem:resonance}
The bound $\norm{(zI-A)^{-1}}\le\kappa_S/a$ used in~\cite[App.~A]{JiangAn2026}, with $\kappa_S$ the eigenvector condition number, is infinite when $A_K$ is not diagonalizable, which happens at resonances $\lambda_i=\sum_j\alpha_j\lambda_j$ across degrees. For Model~2 of~\cite{LiAn2026} the numerically computed $\kappa_S$ reaches $1.4\times10^{31}$ at $K=6$, while \eqref{eq:resbound} stays finite (\cref{tab:resbound}).
\end{remark}

\subsection{Merge histories}\label{sec:paths}
\begin{figure}[t]
\centering
\includegraphics[width=0.88\textwidth]{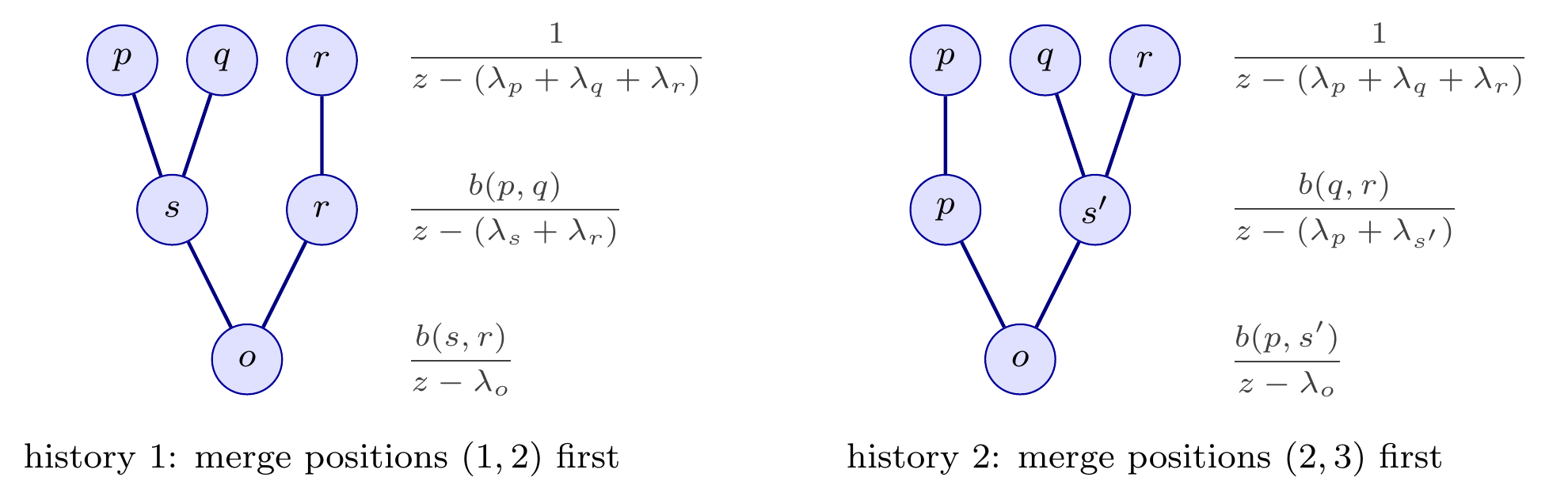}
\caption{The two merge histories of a three-label tuple. Each stage multiplies by a coupling coefficient and by the reciprocal of the running eigenvalue sum after the merge; terms reaching the same output label $o$ add.}
\label{fig:merge}
\end{figure}

For $K>2$, $T_\ell$ contains several merges, and each can act on any adjacent pair. Under \cref{as:diag}, write $\mu(q)=\sum_i\lambda_{q_i}$ for a label tuple $q$, so $P_j(z)\ket q=\ket q/(z-\mu(q))$.
\begin{definition}[Merge history]
Let $q^{(\ell)}\in\Lab^\ell$. A merge history is a sequence $h=((a_\ell,t_\ell),\dots,(a_2,t_2))$ with positions $a_d\in\{1,\dots,d-1\}$ and routes $t_d\in\{1,\dots,R\}$. It generates the tuples $q^{(d-1)}$ obtained by replacing $(q^{(d)}_{a_d},q^{(d)}_{a_d+1})$ with $\sigma_{t_d}(q^{(d)}_{a_d},q^{(d)}_{a_d+1})$, the coefficients $c_d=b_{t_d}(q^{(d)}_{a_d},q^{(d)}_{a_d+1})$ and the running sums $\mu_d=\mu(q^{(d)})$. Its output label is the single entry of $q^{(1)}$.
\end{definition}
Each source tuple has $R^{\ell-1}(\ell-1)!$ histories. \Cref{fig:merge} shows the two histories of a tuple $(p,q,r)$ with $R=1$. For the tuple $(a,b,c,d)$ the first merge gives $(a\oplus b,c,d)$, $(a,b\oplus c,d)$ or $(a,b,c\oplus d)$, and two and then one further choice follow, for six histories.

\begin{proposition}[Merge-history expansion]\label{prop:paths}
Under \cref{as:hom,as:diag,as:route}, for $z\notin\spec(A_K)$ and output label $s$,
\begin{equation}\label{eq:paths}
[T_\ell(z)x_0^{\otimes\ell}]_s=\sum_{q^{(\ell)}\in\Lab^\ell}\ \sum_{h:\,q^{(1)}=(s)}\Big(\prod_{d=2}^\ell c_d\Big)\Big(\prod_{j=1}^\ell\frac1{z-\mu_j}\Big)\prod_{i=1}^\ell(x_0)_{q_i^{(\ell)}} .
\end{equation}
\end{proposition}
\begin{proof}
Expand $T_\ell$ from the right. $P_\ell$ contributes $(z-\mu_\ell)^{-1}$. By \eqref{eq:blocks} and \eqref{eq:route}, $B_{d-1}\ket{q^{(d)}}=\sum_{a,t}c_d(a,t)\ket{q^{(d-1)}(a,t)}$, and $P_{d-1}$ then contributes $(z-\mu_{d-1})^{-1}$. Iterate down to $d=2$.
\end{proof}
Each term of \eqref{eq:paths} is a product of three kinds of simple numbers: input amplitudes, coupling coefficients, and reciprocals of running sums. The products $\prod_j(z-\mu_j)^{-1}$ along chains of running sums are the regular transfer functions of bilinear systems obtained by Carleman bilinearization~\cite{Rugh1981}; \eqref{eq:paths} is their diagonal-basis form evaluated at a single contour node.

\subsection{Divided differences and certified contour error}
Summing \eqref{eq:paths} over nodes produces sums $\sum_mw_m\prod_j(z_m-\mu_j)^{-1}$. These are divided differences, which explains both what the exact answer is and how the rule can fail. For $g$ analytic on and inside a contour $\gamma$ enclosing $\zeta_1,\dots,\zeta_k$, with repeated arguments taken confluently~\cite{deBoor2005},
\begin{equation}\label{eq:dd}
g[\zeta_1,\dots,\zeta_k]=\frac1{2\pi i}\oint_\gamma\frac{g(z)\,dz}{\prod_{j=1}^k(z-\zeta_j)},\qquad \Big(\frac1{z-\cdot}\Big)[\zeta_1,\dots,\zeta_k]=\prod_{j=1}^k\frac1{z-\zeta_j}.
\end{equation}
\begin{theorem}[Path coefficients as divided differences]\label{thm:dd}
Let $g_T(\lambda)=e^{T\lambda}$. Summing \eqref{eq:paths} against the contour rule replaces $\prod_j(z-\mu_j)^{-1}$ by $R_M[\mu_1,\dots,\mu_\ell]$ in $x_M(T)$. The exact retained evolution $x_K(T)$ is obtained by replacing it with $g_T[\mu_1,\dots,\mu_\ell]$.
\end{theorem}
\begin{proof}
By \eqref{eq:dd} and linearity of divided differences, $\sum_mw_m\prod_j(z_m-\mu_j)^{-1}=R_M[\mu_1,\dots,\mu_\ell]$. For $x_K$, insert \eqref{eq:paths} into Cauchy's integral; each $\mu_j\in\Sig$ is enclosed by $\Gamma$, so \eqref{eq:dd} applies term by term with $g=g_T$.
\end{proof}

\begin{example}[The second-order Carleman formula]\label{ex:K2}
For $K=2$, \cref{thm:dd} applied to \eqref{eq:rowK2} gives
\[
[x_2(T)]_s=e^{T\lambda_s}(x_0)_s+\sum_{\sigma(p,r)=s}b(p,r)(x_0)_p(x_0)_r\,\frac{e^{T\lambda_s}-e^{T(\lambda_p+\lambda_r)}}{\lambda_s-\lambda_p-\lambda_r},
\]
the linear solution plus the familiar first-order Duhamel correction. In the running example, label $0$ receives the pair $(0,1)$ and label $1$ receives $(0,0)$ and $(1,1)$; the formula gives $x_2(1)=(0.5473-0.8523i,\ 0.0835-0.1700i)$, agreeing with $\Pi_1e^{A_2}Y_0$ to $2\times10^{-16}$ and with the nonlinear solution to $6.8\%$. A contour rule computes the same expression with $R_M$ in place of $e^{T\lambda}$.
\end{example}
For general $\ell$ \cref{thm:dd} agrees with the classical formula for functions of bidiagonal matrices~\cite{Higham2008}. The contour form has a practical advantage: $\prod_j(z_m-\mu_j)^{-1}$ factorizes into stage-local reciprocals, each well conditioned when the nodes are separated from the running sums, whereas high-order divided differences of $e^{T\lambda}$ at clustered arguments need specialized algorithms~\cite{Higham2008}. \Cref{thm:dd} also identifies exactly what accuracy is needed: since $A_K$ is non-normal, $R_M\approx g_T$ on $\spec(A_K)$ is not enough, but closeness of the derivatives up to order $K-1$ is. Define the absolute route operator $\hat F_2\ket{p,r}=\sum_t|b_t(p,r)|\ket{\sigma_t(p,r)}$ and $\hat B_j$ from $\hat F_2$ as in \eqref{eq:blocks}.

\begin{theorem}[Certified contour error]\label{thm:certified}
Let $\Omega_K\subset\C$ be convex and contain every running sum, for instance $\Omega_K=\mathrm{conv}\bigcup_{j\le K}j\,\spec(F_1)$. Suppose $R_M$ is analytic on a neighbourhood of $\Omega_K$, and let $\Delta_\ell=\frac{1}{(\ell-1)!}\sup_{\zeta\in\Omega_K}|R_M^{(\ell-1)}(\zeta)-T^{\ell-1}e^{T\zeta}|$. Then
\begin{equation}\label{eq:certified}
\norm{x_M(T)-x_K(T)}_2\le\sum_{\ell=1}^K\Delta_\ell\norm{\hat B_1\cdots\hat B_{\ell-1}|x_0|^{\otimes\ell}}_2\le\sum_{\ell=1}^K\Delta_\ell(\ell-1)!\,\norm{\hat F_2}^{\ell-1}\rho^\ell .
\end{equation}
\end{theorem}
\begin{proof}
By \cref{thm:dd}, $x_M-x_K$ is \eqref{eq:paths} with the reciprocal product replaced by $(R_M-g_T)[\mu_1,\dots,\mu_\ell]$. By the Hermite--Genocchi formula~\cite{deBoor2005} this divided difference is the integral of $(R_M-g_T)^{(\ell-1)}$ over the standard simplex, evaluated at convex combinations of the $\mu_j\in\Omega_K$; the simplex has volume $1/(\ell-1)!$, so the divided difference has modulus at most $\Delta_\ell$. Bounding each history term in modulus, the sum over histories is the $s$-entry of $\hat B_1\cdots\hat B_{\ell-1}|x_0|^{\otimes\ell}$, which proves the first inequality. For the second, $\norm{\hat B_j}\le j\norm{\hat F_2}$ and $\norm{|x_0|^{\otimes\ell}}_2=\rho^\ell$.
\end{proof}
This answers (Q2) of \cref{sec:gap}. When $\spec(F_1)\subset(-\infty,0]$, $\Omega_K=[K\lambda_{\min},0]$, and the bound needs only the first $K-1$ derivatives of a scalar rational function on an interval, which can be certified on a grid with an analytic bound on the next derivative (\cref{app:technical}); \cref{sec:benchmark} reports the resulting certificates. Because $\norm{\hat F_2}$ grows with resolution for derivative couplings, the second inequality in \eqref{eq:certified} is not grid-uniform; the first is the useful one in practice.

\Cref{thm:certified} is a certificate: the suprema $\Delta_\ell$ are evaluated for a given rule. To turn known \emph{scalar} convergence rates of a contour rule into an a priori bound for the non-normal lift, it suffices to control the scalar error on a neighbourhood of the running sums.
\begin{corollary}[A priori contour error]\label{cor:apriori}
Let $\Omega_K$ be as in \cref{thm:certified}, let $r>0$, and let $\bar U_r=\{\zeta:\dist(\zeta,\Omega_K)\le r\}$ contain no node. If $\epsilon_s=\sup_{\zeta\in\bar U_r}|R_M(\zeta)-e^{T\zeta}|$, then $\Delta_\ell\le\epsilon_s\,r^{1-\ell}$, and therefore
\begin{equation}\label{eq:apriori}
\norm{x_M(T)-x_K(T)}_2\le\epsilon_s\sum_{\ell=1}^Kr^{1-\ell}\norm{\hat B_1\cdots\hat B_{\ell-1}|x_0|^{\otimes\ell}}_2\le\epsilon_s\sum_{\ell=1}^K(\ell-1)!\Big(\frac{\norm{\hat F_2}}r\Big)^{\ell-1}\rho^\ell .
\end{equation}
\end{corollary}
\begin{proof}
$f=R_M-g_T$ is analytic on a neighbourhood of $\bar U_r$, and for $\zeta\in\Omega_K$ the closed disk of radius $r$ about $\zeta$ lies in $\bar U_r$. Cauchy's estimate gives $|f^{(\ell-1)}(\zeta)|/(\ell-1)!\le r^{1-\ell}\max_{|w-\zeta|=r}|f(w)|\le\epsilon_sr^{1-\ell}$. Insert this into \eqref{eq:certified}.
\end{proof}
By the maximum principle, $\epsilon_s$ is attained on $\partial\bar U_r$. The price of non-normality is the factor $r^{1-\ell}$: the scalar rule must be accurate slightly beyond the convex hull of the spectrum, not just on it. On the running example with the parabolic rule ($K=2,3$; $M=12,16,24$; best $r\in[0.05,0.8]$), \eqref{eq:apriori} holds in all six cases and exceeds the observed error by factors between $50$ and $700$. For the bounded contour used in the time-independent regime, \cref{prop:Mbound} below gives a fully explicit node count.

%=====================================================================
\section{A first circuit, and the ingredients of both constructions}\label{sec:warmup}
%=====================================================================
Before the general algorithms we build the simplest case by hand: a circuit whose accepted output is proportional to $x_M(T)$ for the running example with $K=2$. It already contains every idea of the node-coherent algorithm, and its gate-level compilation is reported in \cref{sec:compiled}.

\subsection{The $K=2$ circuit}\label{sec:worked}
\paragraph{What must be computed.} By \eqref{eq:rowK2}, $[x_M]_s$ is a sum of terms indexed by a node $m$, a degree $\ell\in\{1,2\}$ and, for $\ell=2$, an input pair $(p,r)$ with $\sigma(p,r)=s$. Each term is a product of a weight $w_m$, input amplitudes, at most one coupling coefficient, and one or two reciprocals. The circuit puts every term in its own branch of a superposition, gives each branch the right product as an amplitude, and then makes all branches that end at the same $s$ coincide, so that their amplitudes add.

\paragraph{Registers.} A node register $J$ ($\lceil\log_2M\rceil$ qubits), a degree qubit $S$, two label slots $X_1,X_2$ ($q_b$ qubits each; $q_b=1$ in the running example), and two flag qubits $f_1,f_2$. For the running example with $M=8$ this is eight qubits.

\paragraph{Steps.} Follow one branch with node $m$, degree $\ell=2$ and inputs $(p,r)$, and write $s=\sigma(p,r)$.
\begin{enumerate}[itemsep=2pt]
\item \emph{Choose the node and degree.} A state preparation $A_w$ on $(J,S)$ gives amplitude $e^{i\arg w_m}\sqrt{|w_m|\rho^\ell\Theta_{m,\ell}/\Lambda}$ to $\ket m\ket\ell$; the constants $\Theta_{m,\ell}$ and $\Lambda$ are fixed below.
\item \emph{Load the input.} $U_x$ on $X_1$, and on $X_2$ controlled on $\ell=2$. The branch now has $X_1X_2=\ket{p,r}$ and extra amplitude $(x_0)_p(x_0)_r/\rho^2$.
\item \emph{First reciprocal.} Rotate $f_1$ by \eqref{eq:amp} with $h=[\alpha_m(z_m-\lambda_p-\lambda_r)]^{-1}$. The angle depends on $(m,p,r)$, so this is a rotation controlled by $J,X_1,X_2$. The scale $\alpha_m=\max_\mu|z_m-\mu|^{-1}$ ensures $|h|\le1$. Keeping only the $f_1=\ket0$ component multiplies the branch by $h$.
\item \emph{Merge.} Replace $X_1$ by $s=\sigma(p,r)$, keeping $X_2=r$. Because $(p,r)\mapsto(s,r)$ is injective (\cref{as:route}) this is a permutation of basis states, i.e.\ a reversible gate; for the running example it is a CNOT-type gate ($X_1\leftarrow X_1\oplus X_2\oplus1$).
\item \emph{Second reciprocal and coefficient.} Rotate $f_2$ with $h=b(p,r)/[\beta_m(z_m-\lambda_s)]$, where $\beta_m=\max|b|/|z_m-\lambda_s|$; the $f_2=\ket0$ component carries this factor.
\item \emph{Forget the retired label.} Apply $H^{\otimes q_b}$ to $X_2$ and keep the $\ket0$ component. Every $r$ contributes the same factor $\bra0H^{\otimes q_b}\ket r=L^{-1/2}$. This step is essential: before it, $X_2$ records which pair produced $s$, and branches with different $r$ cannot interfere. After it, they end in the same basis state.
\item \emph{Close the node sum.} Apply $A_{|w|}^\dagger$, the preparation of step~1 without the phases, and keep $\ket{0}_J\ket0_S$, which contributes $\sqrt{|w_m|\rho^2\Theta_{m,2}/\Lambda}$ and makes all nodes and both degrees interfere.
\end{enumerate}
\paragraph{Result.} Multiplying the factors, with $\Theta_{m,2}=\alpha_m\sqrt L\beta_m$, all scales cancel and the branch amplitude on $\ket s_{X_1}$ is
\[
\frac1\Lambda\,w_m\,\frac{b(p,r)}{(z_m-\lambda_s)(z_m-\lambda_p-\lambda_r)}\,(x_0)_p(x_0)_r ,
\]
exactly a degree-two term of \eqref{eq:rowK2}. The degree-one branch skips steps 4--6, with $\Theta_{m,1}=\alpha_m$ and $f_1$ rotated by $[\alpha_m(z_m-\lambda_s)]^{-1}$, and carries $w_m(x_0)_s/[\Lambda(z_m-\lambda_s)]$. All branches with output $s$ end in the same basis state with every other register at zero, so the accepted amplitude is $[x_M(T)]_s/\Lambda$, with
\[
\Lambda=\sum_m|w_m|\big(\rho\,\alpha_m+\rho^2\alpha_m\sqrt L\,\beta_m\big),\qquad p_{\rm acc}=\norm{x_M(T)}^2/\Lambda^2 .
\]
For the running example with the parabolic rule this circuit has $\Lambda=3.00$ and $p_{\rm acc}=0.106$ at $M=8$, and $\Lambda=4.20$ and $p_{\rm acc}=0.060$ at $M=16$ (nine qubits, 829 CX gates); the compiled circuit reproduces $x_M/\Lambda$ to $10^{-15}$ (\cref{tab:compiled}).

\paragraph{What this shows.} The circuit never forms or inverts $A_K$ and uses no polynomial approximation: each reciprocal is one rotation whose angle is a closed-form function of a node and an eigenvalue sum. The price is the normalization $\Lambda$, which collects the scales $\alpha_m,\beta_m$ and the factor $\sqrt L$ from forgetting the retired label. For general $K$ three things change, and \cref{sec:route2} handles them: there are several merges, each acting on any adjacent pair, so the merge position must be chosen in superposition and forgotten like the retired label; couplings with $R>1$ routes need a route register and flag bits; and eigenvalue sums of up to $K$ labels must be computed by reversible arithmetic, not by addressing all label tuples. \Cref{sec:norm} shows how to keep $\Lambda$ under control, including how to remove $\sqrt L$.

\subsection{The padded register}
Both general constructions store the lift in a \emph{padded register} $\mathcal H_{\rm pad}=\C^K\otimes(\C^L)^{\otimes K}$: a degree register $S$ and label slots $X_1,\dots,X_K$ (\cref{fig:blocks}b). The embedding $\iota$ sends a degree-$\ell$ basis vector to $\ket\ell\ket{q_1,\dots,q_\ell,0,\dots,0}$; a basis state is \emph{valid} if the slots beyond the degree are zero, and the degree register disambiguates a genuine label $0$ from padding.
\begin{lemma}[Padded lift]\label{lem:pad}
Let $D_{\rm pad}\ket{\ell,q,q'}=\mu(q)\ket{\ell,q,q'}$, where $q$ is the first $\ell$ slots and $q'$ the rest, and let $E_{\rm pad}$ act as $E$ on the first $\ell$ slots, retiring the merged-away label out of the system register and decrementing the degree, with $q'$ untouched. Then the valid subspace is invariant, $\Apad=\iota A_K\iota^\dagger\oplus A_{\rm inv}$, $\spec(A_{\rm inv})\subseteq\Sig$ (so $\spec(\Apad)=\Sig$ when $F_1$ is diagonal), and \cref{thm:resolvent} holds for $\Apad$ with the same $N(z)$.
\end{lemma}
\begin{proof}
$D_{\rm pad}$ is diagonal. $E_{\rm pad}$ maps a valid degree-$(\ell+1)$ state to valid degree-$\ell$ states, since the slot that held the retired label is cleared, and maps invalid states to invalid states because $q'$ is untouched; on the valid subspace it reproduces $E$. $A_{\rm inv}$ is block upper triangular in the degree with diagonal blocks $D_\ell\otimes I$, and its blocks have the same norms $p_\ell$ and at most the same $e_\ell$.
\end{proof}

\subsection{Shared coherent primitives}
Both constructions are assembled from the four operations that appeared in the $K=2$ circuit.
\begin{enumerate}[label=(P\arabic*),leftmargin=3em,itemsep=2pt]
\item \emph{Eigenvalue sum} $O_\Sigma$: $\ket{q}\ket0_W\mapsto\ket{q}\ket{\mu(q)}_W$, by coherent evaluation of $\lambda_q$ and reversible addition.
\item \emph{Route map}: controlled on a position $a$ and route $t$, $(X_a,X_{a+1},\Phi)\mapsto(\sigma_t,X_{a+1},\phi_t)$, followed by a cyclic shift that moves the second label to a retired location (step~4 above).
\item \emph{Amplitude rotation}: \eqref{eq:amp}, addressed by the registers that determine $h$ (steps~3 and 5).
\item \emph{Retired-label unpreparation}: projection of a retired label through $H^{\otimes q_b}$, with weight $L^{-1/2}$ (step~6), or through a node-dependent weighted preparation (\cref{thm:grid}).
\end{enumerate}

\subsection{Two ways to proceed}
\begin{figure}[t]
\centering
\includegraphics[width=\textwidth]{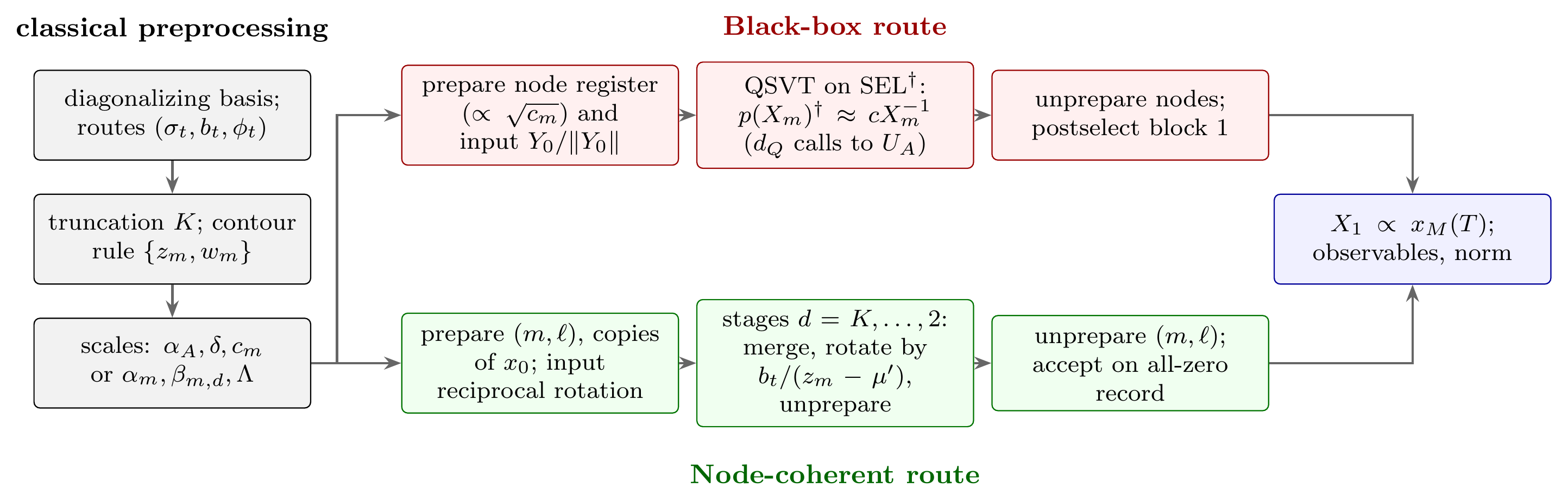}
\caption{The two constructions as pipelines. Classical preprocessing (left) is shared. The black-box route (top) prepares the nodes and the input, runs QSVT on the node-select operator, calling the block-encoded lift $d_Q$ times, and unprepares the nodes. The node-coherent route (bottom) applies one reciprocal rotation per stage and never forms the lift as an operator.}
\label{fig:pipeline}
\end{figure}

\Cref{fig:pipeline} shows the two general constructions as pipelines. They share the classical preprocessing and the primitives, and differ in what they do with the resolvent. The black-box route (\cref{sec:route1}) is the direct implementation of the Li--An sketch: it block-encodes the whole lift and inverts it at every node. The node-coherent route (\cref{sec:route2}) generalizes the circuit above. We present the black-box route first because it is the natural approach and because its limitation, a polynomial degree that grows with the grid, is what motivates the second.

%% file: part3.tex
%=====================================================================
\section{The black-box contour route}\label{sec:route1}
%=====================================================================
This construction implements the sketch of~\cite[Sec.~5.3.3]{LiAn2026}: block-encode the whole lift, implement each node resolvent by QSVT, and add the nodes by LCU~\cite{JiangAn2026}. It answers (Q3) of \cref{sec:gap}. The plan is: build a block-encoding $U_A$ of the padded lift from the primitives (\cref{lem:UA}); combine it with the nodes into one operator whose blocks are $z_mI-A_K$, suitably normalized; invert all blocks at once with one QSVT polynomial (\cref{lem:qsvt}); and add the nodes. The resolvent bound of \cref{thm:resolvent} controls the QSVT degree, and the same structure gives a lower bound on that degree (\cref{prop:lower}).

\subsection{Block-encoding the lift}
\begin{lemma}[Block-encoding of the lift]\label{lem:UA}
Under \cref{as:hom,as:diag,as:route}, there is an $(\alpha_A,a_A,0)$-block-encoding $U_A$ of $\Apad$ built from (P1)--(P4), with
\[
\alpha_A=\alpha_D+\alpha_E,\qquad \alpha_D\ge\max_{\mu\in\Sig}|\mu|,\qquad \alpha_E=\Xi_K\bar b,\qquad \Xi_K=(K-1)R\,2^{f/2}\sqrt L .
\]
\end{lemma}
\begin{proof}
$U_A$ is an LCU with one select qubit prepared as $\sqrt{\alpha_D/\alpha_A}\ket0+\sqrt{\alpha_E/\alpha_A}\ket1$. Branch~0 computes $\mu$ by (P1) and applies (P3) with $h=\mu/\alpha_D$ to a flag, block-encoding $D_{\rm pad}/\alpha_D$. Branch~1, controlled on degree $\ell\ge2$, prepares positions and routes uniformly over $(\ell-1)R$ values, applies (P2), applies (P3) with $h=b_t/\bar b$, moves the retired label into an ancilla register, decrements the degree, unprepares the ancilla through $H^{\otimes q_b}$ and the flags through $H^{\otimes f}$, and unprepares the positions. By \cref{lem:merge} below with the reciprocal omitted, this block-encodes $B_{\ell-1}/((\ell-1)R2^{f/2}\sqrt L\,\bar b)$; an extra rotation with amplitude $(\ell-1)/(K-1)$ equalizes the normalization to $\Xi_K\bar b$ across degrees. Degree-one inputs are flagged out of branch~1.
\end{proof}

\begin{figure}[t]
\centering
\includegraphics[width=0.8\textwidth]{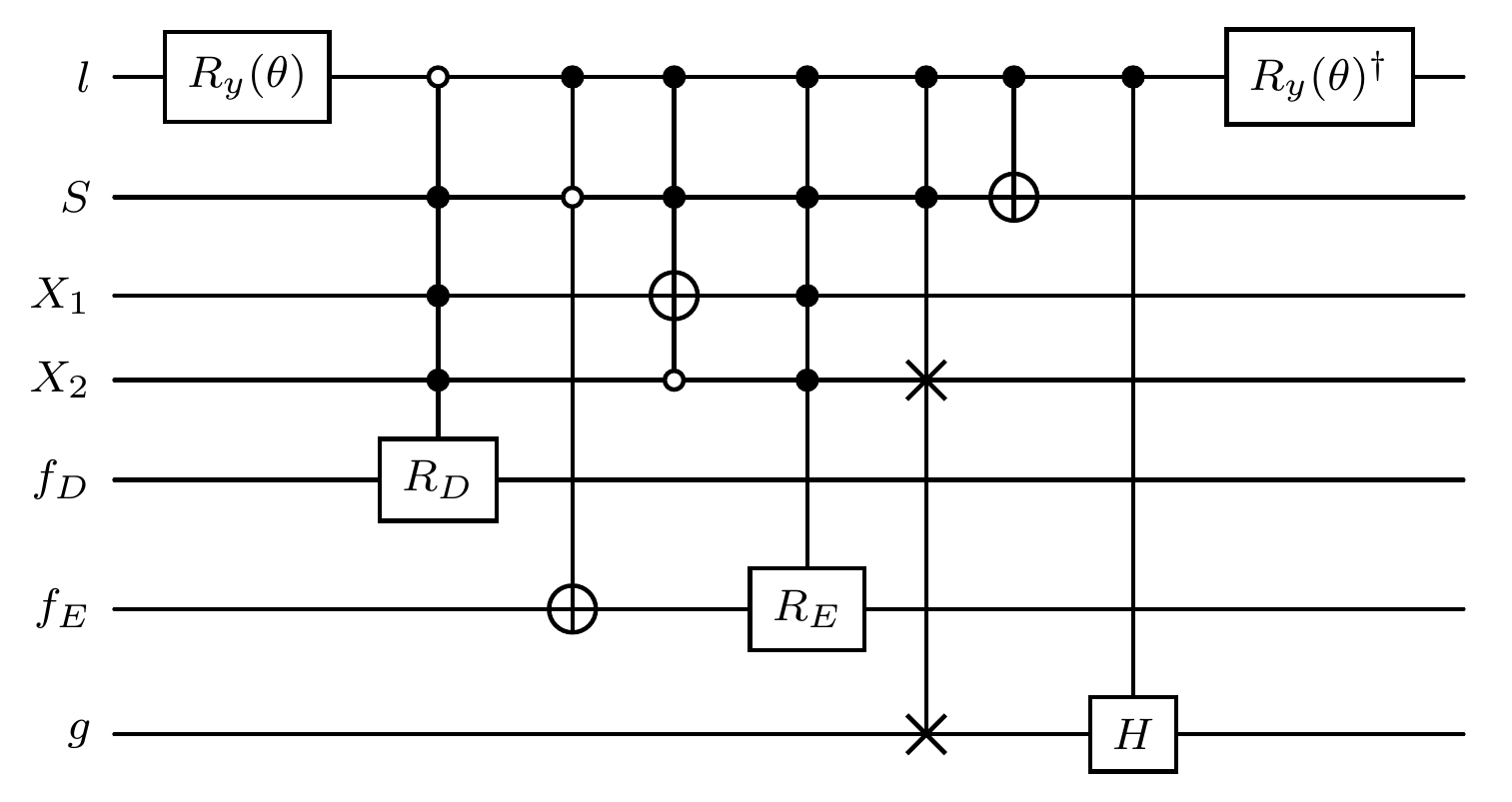}
\caption{Block-encoding $U_A$ of the padded lift for the compiled instance ($n=2$, $K=2$), as implemented and verified. Filled and open circles are controls on $\ket1$ and $\ket0$; plain dots on $S,X_1,X_2$ attached to $R_D$ and $R_E$ denote \emph{addressing}: these are multiplexed rotations whose amplitude depends on the register contents. The select qubit $l$ chooses the $D$-branch ($l=0$: rotate $f_D$ by $\mu(S,X_1,X_2)/\alpha_D$) or the $E$-branch ($l=1$): flag degree-one inputs on $f_E$; map $(p,r)\mapsto(\sigma(p,r),r)$, which for this instance flips $X_1$ when $X_2=0$; rotate $f_E$ by $b(p,r)/\bar b$ (degree two only); swap the retired label $X_2$ into $g$; lower the degree; project $g$ through $H$. The valid block of $\alpha_A\bra0U_A\ket0$ equals $A_2$ to $8\times10^{-15}$.}
\label{fig:UA}
\end{figure}

\subsection{Node resolvents by QSVT}
\begin{figure}[t]
\centering
\includegraphics[width=0.9\textwidth]{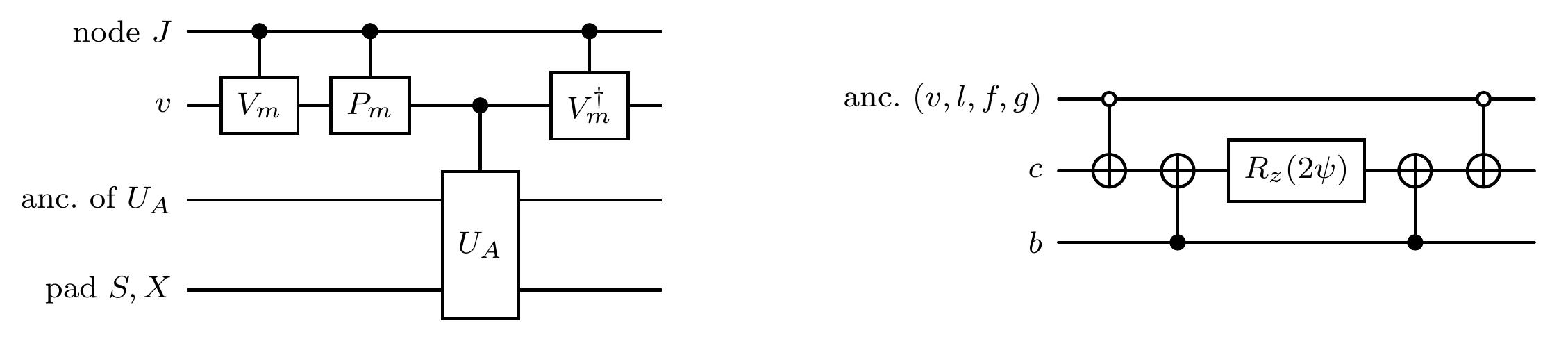}
\caption{Left: $\mathrm{SEL}$, block-encoding $(z_mI-\Apad)/(\alpha_A+|z_m|)$ for every node $m$; $V_m$ prepares $\sqrt{|z_m|/(\alpha_A+|z_m|)}\ket0+\sqrt{\alpha_A/(\alpha_A+|z_m|)}\ket1$ and $P_m=\mathrm{diag}(e^{i\arg z_m},-1)$, both multiplexed over the node register. Right: the projector rotation $e^{i(-1)^b\psi(2\Pi-I)}$ used between QSVT calls; the qubit $b$ selects the sign of the phases, which extracts the imaginary part of the QSP polynomial.}
\label{fig:sel}
\end{figure}

For each node define $X_m=(z_mI-\Apad)/(\alpha_A+|z_m|)$. A node-controlled LCU of $z_mI$ and $-U_A$ gives $\mathrm{SEL}=\sum_m\ket m\bra m\otimes U_{X_m}$ (\cref{fig:sel})~\cite{JiangAn2026}. Because $\mathrm{SEL}$ is block diagonal in the node register, a single QSVT sequence with $d_Q$ calls to $\mathrm{SEL}$ applies the same polynomial to every block, and so inverts all $M$ node resolvents simultaneously; the price is that this one polynomial, and hence one degree, must serve the worst-conditioned node. That conditioning is exactly the resolvent norm:
\begin{equation}\label{eq:sigmin}
\sigma_{\min}(X_m)=\frac{1}{\gamma(z_m)\,(\alpha_A+|z_m|)},\qquad \gamma(z)=\norm{(zI-\Apad)^{-1}}\le\norm{N(z)}_2 .
\end{equation}

\begin{lemma}[QSVT inversion]\label{lem:qsvt}
Let $0<\delta\le\min_m\sigma_{\min}(X_m)$ and let $p$ be an odd real polynomial of degree $d_Q$ with $|p|\le1$ on $[-1,1]$ and $|p(x)-c/x|\le\varepsilon_pc/x$ on $[\delta,1]$. QSVT with $d_Q$ calls to $\mathrm{SEL}$ or $\mathrm{SEL}^\dagger$, $d_Q+1$ projector rotations and one extra qubit $b$ block-encodes $\sum_m\ket m\bra m\otimes p(X_m)^\dagger$, and $\norm{p(X_m)^\dagger-cX_m^{-1}}\le\varepsilon_pc/\delta$. Such $p$ exist with $d_Q=O(\delta^{-1}\log(1/\varepsilon_p))$~\cite{GSLW2019}.
\end{lemma}
\begin{proof}
For odd real $p$, $p^\diamond(X)^\dagger=p^\diamond(X^\dagger)$, so QSVT applied to $\mathrm{SEL}^\dagger$ yields $p(X_m)^\dagger$ blockwise. With QSP phases in the $W_x$ convention, for which $\operatorname{Im}\bra0U_\Phi(x)\ket0=p(x)$, converted to reflection phases as in \cref{app:qsvt}, the projected sequence equals $i^{-d_Q}P^\diamond$ for the complex QSP polynomial $P$, and $(i^{d_Q}U_\Psi-(-i)^{d_Q}U_{-\Psi})/(2i)$ projects to $p^\diamond$. We verified this identity numerically to $6\times10^{-14}$ on random block-encodings. The error bound follows from the singular-value decomposition.
\end{proof}

\subsection{Algorithm and guarantee}
\begin{algorithm}[t]
\caption{Black-box contour route, one attempt (circuit in \cref{fig:bbcirc})}\label{alg:route1}
\begin{algorithmic}[1]
\State Prepare the node register $\sum_m\sqrt{|c_m|/\norm c_1}\,e^{i\arg c_m}\ket m$ with $c_m=w_m/(c\,(\alpha_A+|z_m|))$.
\State Prepare $Y_0/\norm{Y_0}$ on the padded register: degree amplitudes $\rho^\ell/\norm{Y_0}$, then $U_x$ on slots $1,\dots,\ell$.
\State Apply the QSVT sequence of \cref{lem:qsvt} to $\mathrm{SEL}^\dagger$ ($d_Q$ calls, each containing one call to $U_A$).
\State Unprepare the node register with real amplitudes $\sqrt{|c_m|/\norm c_1}$.
\State Accept iff all ancillas, the node register, the degree register and slots $2,\dots,K$ read $0$; the output is in $X_1$.
\end{algorithmic}
\end{algorithm}

\begin{figure}[t]
\centering
\includegraphics[width=\textwidth]{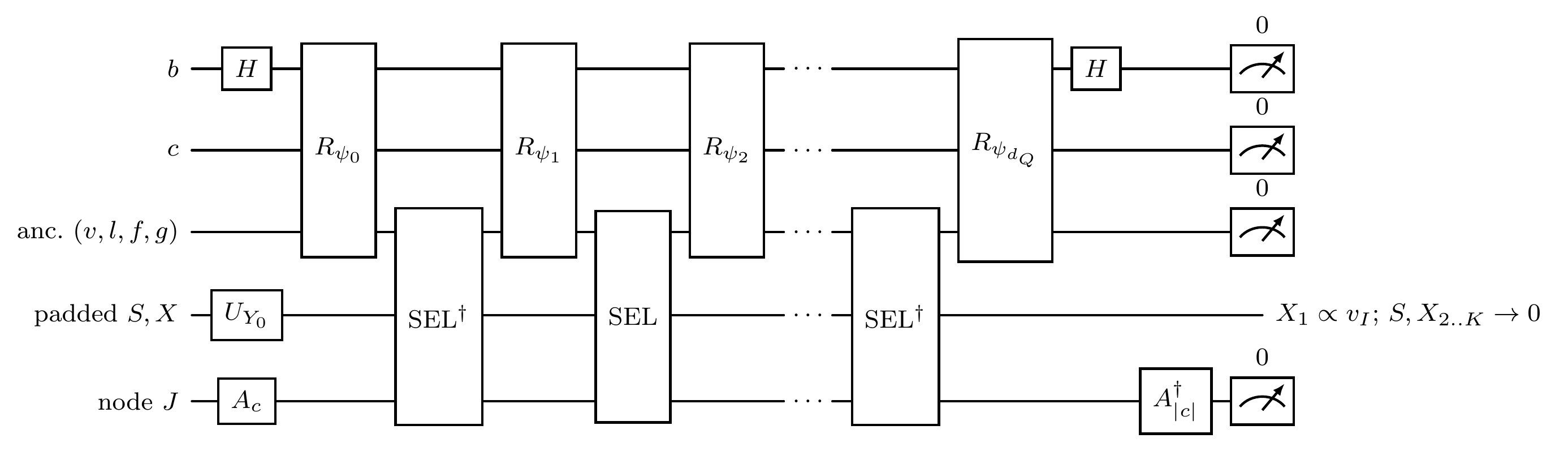}
\caption{Circuit of \cref{alg:route1} for odd $d_Q$. $A_c$ prepares the node amplitudes $\sqrt{|c_m|/\norm c_1}\,e^{i\arg c_m}$ and $U_{Y_0}$ prepares $Y_0/\norm{Y_0}$ on the padded register. The QSVT sequence alternates $\mathrm{SEL}^\dagger$ and $\mathrm{SEL}$ ($d_Q$ calls, each containing one call to $U_A$) with $d_Q+1$ projector rotations $R_{\psi_j}$ (\cref{fig:sel}, right). Since $\mathrm{SEL}$ is block diagonal in $J$, the one sequence applies $p(X_m)^\dagger$ to every node's block at once. The Hadamards on $b$ combine the runs with phases $\pm\Psi$; for odd $d_Q$, $(i^{d_Q}U_\Psi-(-i)^{d_Q}U_{-\Psi})/(2i)=i^{d_Q-1}(U_\Psi+U_{-\Psi})/2$, which projects to $p(X_m)^\dagger$ (\cref{lem:qsvt}, \cref{app:qsvt}). $A_{|c|}^\dagger$ unprepares the nodes with real amplitudes, summing them as an LCU. An attempt is accepted when $b$, $c$, every ancilla and $J$ read $0$ and the degree register and slots $2,\dots,K$ read $0$; $X_1$ then holds $v_I/\Lambda_I$ (\cref{thm:route1}).}
\label{fig:bbcirc}
\end{figure}

\begin{theorem}[Black-box route, end to end]\label{thm:route1}
Under \cref{as:hom,as:diag,as:route,as:input}, an accepted run of \cref{alg:route1} leaves $v_I/\Lambda_I$ in $X_1$, where $\Lambda_I=\norm c_1\norm{Y_0}$, $\norm c_1=\sum_m|w_m|/(c(\alpha_A+|z_m|))$, and
\[
\norm{v_I-x_M(T)}\le\frac{\varepsilon_p\norm{Y_0}}{\delta}\sum_m\frac{|w_m|}{\alpha_A+|z_m|}.
\]
Each attempt uses $d_Q=O(\delta^{-1}\log(1/\varepsilon_p))$ calls to $U_A$ with $\delta^{-1}\le\max_m\norm{N(z_m)}_2(\alpha_A+|z_m|)$, and succeeds with probability $\norm{v_I}^2/\Lambda_I^2$.
\end{theorem}
\begin{proof}
By \cref{lem:pad,lem:UA,lem:qsvt} and the LCU lemma, the accepted unnormalized vector is $\norm c_1^{-1}\sum_mc_m\Pi_1p(X_m)^\dagger Y_0/\norm{Y_0}$. Since $(z_mI-\Apad)^{-1}=X_m^{-1}/(\alpha_A+|z_m|)$ and $c_m=w_m/(c(\alpha_A+|z_m|))$, replacing $p(X_m)^\dagger$ by $cX_m^{-1}$ gives exactly $x_M/\Lambda_I$ on the valid subspace. The error follows from \cref{lem:qsvt}, and the bound on $\delta$ from \eqref{eq:sigmin} and \cref{thm:resolvent}.
\end{proof}

\begin{corollary}[No explicit time dependence]\label{cor:ff}
Suppose $F_1$ is normal with $\max_q\operatorname{Re}\lambda_q\le-a<0$. Then $\operatorname{Re}\Sig\le-a$. On $\Gamma=\partial\{|z|\le\rho(A_K)+a,\ \operatorname{Re}z\le0\}$ we have $|e^{Tz}|\le1$ and $\dist(\Gamma,\Sig)\ge a$, hence $p_\ell\le1/a$ and $\gamma(z)\le\sum_{r<K}a^{-r-1}\bar e^{\,r}$. Consequently $d_Q$ and $\norm c_1$ admit bounds with no explicit dependence on $T$; the remaining dependence is through $\norm{x_M(T)}$ and through the number of nodes, which enters only through the node register and its preparation and is made explicit in \cref{prop:Mbound}.
\end{corollary}
\begin{proof}
Every element of $\Sig$ is a sum of $\ell\ge1$ terms with real part at most $-a$. The rest follows from \cref{thm:resolvent,thm:route1} and $|w_m|\le l|e^{Tz_m}|/(2\pi M)$ for the arc-length rule on a contour of length $l$~\cite{JiangAn2026}.
\end{proof}
This is the rigorous form of the time-independence argument of~\cite[Sec.~5.3.3]{LiAn2026}. It needs strict stability of $F_1$, not dissipativity of $A_K$; \cref{sec:ff} gives instances where the lift is not dissipative but \cref{cor:ff} applies.

\paragraph{How many nodes.} On the contour of \cref{cor:ff} we use the arc-length rule of~\cite{JiangAn2026}: with $\rho_*=\rho(A_K)+a$, $\Gamma$ has length $l=(\pi+2)\rho_*$, and for a unit-speed parametrization $z(t)$ the nodes and weights are $z_k=z(lk/M)$ and $w_k=\frac{l}{2\pi iM}e^{Tz_k}z'(lk/M)$. Jiang and An bound the error of this rule for a general matrix in terms of a resolvent bound on $\Gamma$~\cite[Prop.~5]{JiangAn2026}; combined with \cref{thm:resolvent} this gives an explicit node count for the non-normal Carleman lift.
\begin{proposition}[Explicit node count]\label{prop:Mbound}
In the setting of \cref{cor:ff}, let $\gamma\ge\sup_{z\in\Gamma}\norm{N(z)}_2$, for instance $\gamma=\sum_{r<K}a^{-r-1}\bar e^{\,r}$. Then the arc-length rule satisfies $W_M\le l/(2\pi)$ and
\begin{equation}\label{eq:Mbound}
\norm{x_M(T)-x_K(T)}_2\le\frac{\norm{Y_0}}{M}\Big[\frac{(\gamma^2+\gamma/\rho_*+T\gamma)\,l^2}{8\pi}+\frac{2\gamma l}{\pi}\Big].
\end{equation}
Hence $M=O\big((\gamma^2+T\gamma)\rho_*^2\norm{Y_0}/\varepsilon\big)$ nodes give quadrature error at most $\varepsilon$.
\end{proposition}
\begin{proof}
Write $e^{TA_K}=\int_0^lh(t)\,dt$ with $h(t)=\frac1{2\pi i}e^{Tz(t)}(z(t)I-A_K)^{-1}z'(t)$, so that $\sum_kw_k(z_kI-A_K)^{-1}$ is the left-endpoint (equivalently, for a closed curve, trapezoidal) sum of $h$. On $\Gamma$, $|e^{Tz}|\le1$, $|Te^{Tz}|\le T$, $\norm{(zI-A_K)^{-1}}\le\gamma$ by \cref{thm:resolvent}, and the unit tangent varies at rate at most $1/\rho_*$ on the arc and $0$ on the segment. Within each smooth piece, $h$ is therefore Lipschitz with constant $(\gamma^2+\gamma/\rho_*+T\gamma)/(2\pi)$, and the trapezoidal error on a cell of length $l/M$ is at most this constant times $(l/M)^2/4$, exactly as in~\cite[Prop.~5]{JiangAn2026}; summing over $M$ cells gives the first term. The curve has two corners, where the unit tangent jumps and $h$ jumps by at most $2\gamma/(2\pi)$; each of the at most two cells containing a corner contributes at most $(l/M)\gamma/\pi$ more, which gives the second term. Finally $|w_k|\le l/(2\pi M)$, and $\norm{\Pi_1(e^{TA_K}-\sum_kw_k(z_kI-A_K)^{-1})Y_0}\le\norm{e^{TA_K}-\cdots}\norm{Y_0}$.
\end{proof}
The bound is valid but loose: on the running example ($K=2,4$; $T=1,3,10$; $M=256$--$4096$) it exceeds the observed error by factors of $10^3$ to $10^5$. Because $M$ grows only linearly in $T$ and polynomially in $1/\varepsilon$ (in the end-to-end theorems $\varepsilon\propto\xi$, so also like $1/\xi$), while the weights are evaluations of known functions on the contour, the node preparation costs $\mathrm{polylog}(M)$ gates~\cite{GroverRudolph2002,JiangAn2026} and $M$ enters the qubit count as $\lceil\log_2M\rceil$.

\paragraph{A complete end-to-end statement.} \Cref{thm:route1,cor:ff,prop:Mbound} take the truncation error as given. To close the argument in the regime that motivated~\cite{LiAn2026}, non-resonant linear parts whose lift need not be dissipative, we use the non-resonant Carleman error bound of Jennings et al.~\cite[Thm.~5.9]{Jennings2025}. Li and An cite this result for non-resonant convergence but do not prove one themselves~\cite{LiAn2026}. Define the non-resonance gap and number
\begin{equation}\label{eq:RDelta}
\Delta=\min_i\inf_{\alpha\in\mathbb N_0^n,\,|\alpha|\ge2}\frac{|\lambda_i-\sum_j\alpha_j\lambda_j|}{|\alpha|-1},\qquad R_\Delta=\frac{8s\norm{F_2}\bar x}{\Delta},
\end{equation}
where $s$ is the column sparsity of $F_2$ (at most $R$ under \cref{as:route}) and $\bar x\ge\max_{t\in[0,T]}\norm{x(t)}_2$. In our coordinates $F_1$ is already diagonal, so the diagonalizing matrix of~\cite{Jennings2025} is the identity.
\begin{theorem}[End-to-end complexity, non-resonant strictly stable systems]\label{thm:nonres}
Assume \cref{as:hom,as:diag,as:route,as:input}, $\operatorname{Re}\lambda_q\le-a<0$ for all $q$, $\Delta>0$, $R_\Delta<1$, and $\norm{x(T)}_2\ge\xi>0$. Let $\epsilon\in(0,1)$ and choose
\[
K\ \text{the least integer with}\ KT\norm{F_2}\bar x^2R_\Delta^{K-1}\le\epsilon\xi/3,
\]
$M$ from \eqref{eq:Mbound} with right-hand side at most $\epsilon\xi/3$, and the QSVT accuracy $\varepsilon_p$ so that the bound of \cref{thm:route1} is at most $\epsilon\xi/3$. Then \cref{alg:route1} on the contour of \cref{cor:ff}, with amplitude amplification, outputs a state within $2\epsilon$ of $x(T)/\norm{x(T)}_2$ with constant success probability, using
\begin{equation}\label{eq:nonres}
O\Big(\frac{l\,\gamma^2(\alpha_A+\rho_*)\norm{Y_0}}{\xi}\,\log\frac{l\,\gamma\,\norm{Y_0}}{\epsilon\xi}\Big)
\end{equation}
calls to $U_A$, where $\gamma$, $\rho_*$ and $l$ are as in \cref{prop:Mbound} and $\alpha_A$ is as in \cref{lem:UA}.
\end{theorem}
\begin{proof}
\emph{Truncation.} By~\cite[Thm.~5.9]{Jennings2025}, under $\operatorname{Re}\lambda_q\le0$, $\Delta>0$ and the diagonal form of $F_1$, $\norm{x(t)-x_K(t)}_2\le Kt\norm{F_2}\bar x^2R_\Delta^{K-1}$ for $t\in[0,T]$; the choice of $K$ makes this at most $\epsilon\xi/3$, and $K=O(\log(T\norm{F_2}\bar x^2/(\epsilon\xi))/\log(1/R_\Delta))$. \emph{Quadrature.} \Cref{prop:Mbound}. \emph{Implementation.} In \cref{thm:route1} take $c=\delta/2$, which is compatible with $|p|\le1$, and $\delta^{-1}=\gamma(\alpha_A+\rho_*)$, valid by \eqref{eq:sigmin} since $|z_m|\le\rho_*$. Then $\sum_m|w_m|/(\alpha_A+|z_m|)\le W_M/\alpha_A\le l/(2\pi\alpha_A)$, so $\varepsilon_p=\Theta(\epsilon\xi\delta\alpha_A/(l\norm{Y_0}))$ suffices, and $d_Q=O(\delta^{-1}\log(1/\varepsilon_p))$. \emph{Accuracy.} The three errors sum to at most $\epsilon\xi\le\epsilon\norm{x(T)}$, so as in \cref{thm:e2e} the accepted state is within $2\epsilon$ of the target and $\norm{v_I}\ge(1-\epsilon)\xi$. \emph{Repetitions.} $\Lambda_I=\norm c_1\norm{Y_0}\le l\norm{Y_0}/(\pi\delta\alpha_A)$, so amplitude amplification needs $O(\Lambda_I/\xi)$ rounds of $d_Q$ calls. Multiplying gives $O(l\gamma^2(\alpha_A+\rho_*)^2\norm{Y_0}/(\alpha_A\xi)\cdot\log(1/\varepsilon_p))$, and $(\alpha_A+\rho_*)/\alpha_A\le2+a/\alpha_A=O(1)$ because $\alpha_A\ge\norm{A_K}\ge\rho(A_K)$.
\end{proof}
\Cref{thm:nonres} is unconditional: every quantity in \eqref{eq:nonres} is a stated function of the data and of $\bar x$ and $\xi$. The same choices of $K$ and $M$ apply to the node-coherent route through \cref{thm:e2e}. Three points limit its reach, and we state them plainly. First, the time dependence is not removed, only made mild: the truncation bound of~\cite{Jennings2025} grows linearly in $T$, so $K$ grows like $\log T$, and since $\gamma$ may grow geometrically in $K$ the cost can grow like $T^{O(\log(K\bar e/a)/\log(1/R_\Delta))}$ unless $\sup_\Gamma\norm{N(z)}_2$ stays bounded in $K$, as it does numerically for the running example (\cref{tab:resbound}). Second, $\bar x$ and $\xi$ are properties of the solution that must be known in advance. Third, $R_\Delta<1$ is restrictive. For the running-example family, $\Delta=0.913$ and $R_\Delta=0.51$ at $f_2=0.05$, but $R_\Delta=5.3$ at $f_2=0.5$, so the instances of \cref{sec:compiled,sec:ff} lie outside the theorem. Inside it, the lift is usually still dissipative: for $(\eta,f_2)=(0.05,0.05)$ we find $\varsigma_K=+0.050$ for all $K\le8$. Dissipative LCHS combined with the truncation bound of~\cite{Jennings2025} would then also apply, even though the weak-nonlinearity number of~\cite{LiAn2026} is $1.17>1$. We found the lift non-dissipative with $R_\Delta<1$ only at weak damping, for example $(\eta,f_2,K)=(0.002,0.08,6)$ with $\varsigma_6=-0.0003$ and $R_\Delta=0.83$. In the clearly non-dissipative regime of \cref{sec:ff} the bound of~\cite{Jennings2025} does not apply. There the truncation order is supplied by the time-uniform certificates of \cref{sec:certificate}: in closed form by \cref{thm:analytic} when $\vartheta<1$, which gives \cref{thm:nonres-unif} below, and by the computer-assisted \cref{cor:certificate} beyond it.

\begin{theorem}[End-to-end complexity with a time-uniform truncation order]\label{thm:nonres-unif}
Assume \cref{as:hom,as:diag,as:route,as:input}, $\operatorname{Re}\lambda_q\le-a<0$ for all $q$, non-resonance, weights $w$ with $\vartheta<1$ in \eqref{eq:analytic-params}, and $\norm{x(T)}_2\ge\xi>0$. Let $\epsilon\in(0,1)$, $C_w=\norm w_2(\sqrt2-1)/\kappa$, and choose
\[
K\ \text{the least integer with}\ C_we^{-aT}\frac{\vartheta^{K+1}}{1-\vartheta}\le\frac{\epsilon\xi}{3},
\]
and $M$ and $\varepsilon_p$ as in \cref{thm:nonres}. Then \cref{alg:route1} on the contour of \cref{cor:ff}, with amplitude amplification, outputs a state within $2\epsilon$ of $x(T)/\norm{x(T)}_2$ with constant success probability, using \eqref{eq:nonres} calls to $U_A$. The truncation order satisfies
\begin{equation}\label{eq:K-unif}
K\le\max\Big\{1,\ \frac{\log\big(3C_w/(\epsilon(1-\vartheta)\,\xi e^{aT})\big)}{\log(1/\vartheta)}\Big\},
\end{equation}
which depends on $T$ only through $\xi e^{aT}$.
\end{theorem}
\begin{proof}
Replace the truncation step in the proof of \cref{thm:nonres} by \eqref{eq:analytic-trunc} of \cref{thm:analytic}, which applies because \cref{lem:gappos} gives $\Delta_\star>0$ and $\vartheta<1$; the choice of $K$ makes the truncation error at most $\epsilon\xi/3$, and solving for $K$ gives \eqref{eq:K-unif}. The quadrature, implementation, accuracy and repetition steps are unchanged.
\end{proof}

\begin{remark}[What remains time dependent]\label{rem:nonres-unif}
(i) \emph{Output norm.} $T$ enters the query count \eqref{eq:nonres} only through $\xi$, as $1/\xi$ and inside a logarithm. This is the output-norm limitation of every postselected method. (ii) \emph{Truncation order.} By \eqref{eq:K-unif}, $K$ is bounded uniformly in $T$ whenever $\norm{x(T)}_2\ge\xi_0e^{-aT}$. Since $x(T)=h(e^{TF_1}g(x_0))$ and $h(\zeta)-\zeta=O(|\zeta|^2)$, this holds for all large $T$ when $g_q(x_0)\ne0$ for some $q$ with $\operatorname{Re}\lambda_q=-a$, the generic case. Without such a lower bound, $K$ grows only like $\log(1/(\xi e^{aT}))$. (iii) \emph{Nodes.} With accuracy $\epsilon\xi/3$, \eqref{eq:Mbound} gives $M=O\big((\gamma^2+T\gamma)\rho_*^2\norm{Y_0}/(\epsilon\xi)\big)$, which grows like $T/\xi$. It enters the qubit count as $\lceil\log_2M\rceil=O(aT+\log T)$ when $\xi\sim e^{-aT}$, and the node preparation, which costs $\mathrm{polylog}(M)$ gates, but not the query count. (iv) \emph{Constants.} With the closed-form $\gamma=\sum_{r<K}a^{-r-1}\bar e^{\,r}$ and the conservative $K$ of \cref{thm:analytic}, the constants can be astronomically large; at the instance of \cref{cor:model3-analytic} the certificate needs $K\approx106$ for accuracy $10^{-2}$, and $\gamma$ grows like $(\bar e/a)^{K-1}/a$ with $a=10^{-3}$. \Cref{thm:nonres-unif} therefore establishes that no explicit $T$ dependence is needed, not a practical cost. Sharper numbers come from the computed resolvent bound of \cref{thm:resolvent} and the certificate of \cref{cor:certificate}.
\end{remark}

\begin{proposition}[Degree lower bound]\label{prop:lower}
Let $p$ be an odd polynomial of degree $d_Q$ with $|p|\le1$ on $[-1,1]$, and suppose $p(s)\ge\vartheta_0>0$ at $s=\sigma_{\min}(X_m)$. Then
\[
d_Q\ \ge\ \frac{2\vartheta_0}{\pi s}\ \ge\ \frac{2\vartheta_0}{\pi}\,\frac{\alpha_A+|z_m|}{\dist(z_m,\Sig)}\ \ge\ \frac{2\vartheta_0}{\pi}\,\frac{\norm{A_K}}{\dist(z_m,\Sig)} .
\]
For a semidiscretized diffusion with $n$ grid points, $\norm{A_K}\ge\rho(A_K)\ge K\max_q|\lambda_q|=\Omega(K\nu n^2)$.
\end{proposition}
\begin{proof}
By Bernstein's inequality $|p'(t)|\le d_Q/\sqrt{1-t^2}$, so $|p(s)|\le d_Q\arcsin s\le\pi d_Qs/2$. Next, $\gamma(z)\ge1/\dist(z,\spec\Apad)=1/\dist(z,\Sig)$ by \cref{lem:pad}, since the spectral radius of a matrix is at most its norm; with \eqref{eq:sigmin} this gives the middle inequality. Finally $\alpha_A\ge\norm{\Apad}\ge\norm{A_K}$, and the running sums contain $K\lambda_q$.
\end{proof}
The bound concerns QSVT inversion of the uniformly normalized node operators $X_m$; it is a limitation of that implementation, not of contour methods in general. Reducing $\vartheta_0$ to lower $d_Q$ inflates $\norm c_1\propto1/c$ and hence the repetitions.

\paragraph{Summary of the black-box route.} The route is now rigorous: it is correct for any homogeneous quadratic system, its resolvent norms are controlled at resonances, and for strictly stable linear parts its cost has no explicit $T$-dependence. Its weakness is structural. The whole lift, including the stiff diagonal $D$, is inverted by one polynomial, and the polynomial must resolve singular values down to $\dist(z_m,\Sig)/\norm{A_K}$. For diffusion on 24 interior points this already requires $d_Q=1721$ calls to $U_A$ per attempt (\cref{tab:grid}). Yet by \cref{prop:paths} the only inverses ever needed are of the scalars $z_m-\mu$. The node-coherent algorithm applies exactly these scalars and nothing else.

%% file: part_cert.tex
%=====================================================================
\section{Truncation certificates that hold for all times}\label{sec:certificate}
%=====================================================================
The guarantees of \cref{sec:route1,sec:norm} need a bound on the truncation error $E_{\rm Carl}=\sup_t\norm{x(t)-x_K(t)}_2$. For the contour route to have no explicit time dependence, this bound must hold with one $K$ for all $t\ge0$. This section gives such a bound without any dissipativity assumption. It needs strict stability, non-resonance and majorant inequalities that can be checked by a finite computation, and it applies in a regime where every existing sufficient condition fails.

\paragraph{What is known.} Existing time-uniform bounds require the nonlinearity to be small relative to a single damping rate. That rate is the logarithmic norm of $F_1$~\cite{Liu2021,Krovi2023,Costa2025,LiAn2026}, the smallest damping of a diagonal $F_1$~\cite{Amini2022}, the logarithmic norm in a Lyapunov-weighted norm, where the lift itself need not be dissipative~\cite[Thm.~3.6]{Jennings2025}, or an $\ell^\infty$ logarithmic norm together with an a~priori trajectory bound~\cite{Boreale2026}. Jennings et al.\ also relate Carleman linearization to Poincar\'e--Dulac normal forms and introduce the normalized non-resonance gap $\Delta(F_1)=\inf|\lambda_q-\langle\alpha,\lambda\rangle|/(|\alpha|-1)$~\cite[Sec.~5]{Jennings2025}; their bound under $R_\Delta<1$ grows linearly in $t$ and takes a trajectory bound as input. Non-resonant bounds of the same type appear in~\cite{Wu2024}, finite-horizon bounds that need an a~priori solution bound in~\cite{ForetsPouly2017}, and pivot shifting~\cite{Wang2026pivot} gives truncation orders logarithmic in $T$ for systems stable about a shifted state. That Carleman truncation fails beyond the radius of convergence of the solution as a function of its initial condition is also known~\cite{NovikauJoseph2025}; for Koopman eigenfunctions, the corresponding analyticity domain follows from Poincar\'e's linearization theorem~\cite{MauroyMezic2016}.

\paragraph{What is new here.} We combine three classical ingredients, the inverse Laplace (Bromwich) integral, Poincar\'e linearization and the Cauchy estimate, with the terminating resolvent of \cref{sec:structure}. The result is a certificate for $E_{\rm Carl}$ that (i) holds for all $t\ge0$ with one $K$; (ii) needs no bound on the solution as input, and in fact produces one; (iii) keeps the phases $\operatorname{Im}\mu$ and the individual damping rates $\operatorname{Re}\mu$ of every merge history; and (iv) applies when $R<1$, $R_P<1$ and $R_\Delta<1$ all fail. The price is that part of the certificate is a computer-assisted verification (\cref{rem:verify}).

\subsection{The idea in one paragraph}\label{sec:cert-idea}
Scale the initial condition, $x(0)=\varepsilon x_0$. The truncated Carleman solution is exactly the degree-$K$ Taylor polynomial of $x(t;\varepsilon)$ in $\varepsilon$ (\cref{lem:taylor}), so $x-x_K$ is the tail of a power series. A power series converges, and its tail is small, inside the disc that reaches the nearest complex singularity in $\varepsilon$; this radius $\rho(t)$ starts at infinity and moves inward as the nonlinearity acts. Data strictly inside $\inf_t\rho(t)$ give convergence for all times, and data outside it give divergence at some time; on the boundary either can happen. A lower bound $r_\star>1$ on $\inf_t\rho(t)$ is therefore sufficient, not necessary. We bound each Taylor coefficient uniformly in time by listening to the lift at every frequency on the imaginary axis (\cref{thm:bromwich}), and we bound $\inf_t\rho(t)$ from below by straightening the flow: in the coordinates of Poincar\'e's linearization the dynamics is pure decay, so a polydisc of initial conditions is never left, and analyticity at all times follows from analyticity at time zero (\cref{thm:linearization}). The two bounds together give \cref{cor:certificate}.

\subsection{Carleman truncation is the amplitude Taylor polynomial}
Write $x^{(j)}(t)$ for the $j$th Taylor coefficient of the solution in the amplitude, $x(t;\varepsilon)=\sum_{j\ge1}\varepsilon^jx^{(j)}(t)$, whenever this expansion exists.
\begin{lemma}[Carleman truncation as a Taylor polynomial]\label{lem:taylor}
Assume \cref{as:hom}. For every $j\ge1$ and every $K\ge j$, $x^{(j)}(t)=\Pi_1[e^{tA_K}]_{1j}\,x_0^{\otimes j}$, independent of $K$. Consequently the truncated solution with data $\varepsilon x_0$ is $x_K(t;\varepsilon)=\sum_{j=1}^K\varepsilon^jx^{(j)}(t)$, and $x(t)-x_K(t)=\sum_{j>K}\varepsilon^jx^{(j)}(t)$ whenever the series converges. The coefficients satisfy the triangular hierarchy
\begin{equation}\label{eq:coef-hierarchy}
\dot x^{(1)}=F_1x^{(1)},\quad x^{(1)}(0)=x_0;\qquad \dot x^{(j)}=F_1x^{(j)}+\sum_{a+b=j}F_2\big(x^{(a)}\otimes x^{(b)}\big),\quad x^{(j)}(0)=0\ (j\ge2).
\end{equation}
\end{lemma}
\begin{proof}
For fixed $t$ the solution is analytic in $\varepsilon$ near $0$, by analytic dependence on initial data. Let $[\,\cdot\,]_m$ denote the coefficient of $\varepsilon^m$. The exact tensor powers satisfy $\tfrac{d}{dt}x^{\otimes\ell}=D_\ell x^{\otimes\ell}+B_\ell x^{\otimes(\ell+1)}$, and $[x^{\otimes(\ell+1)}]_m=0$ for $m<\ell+1$ because $x=O(\varepsilon)$. For fixed $m$, the vector $([x^{\otimes\ell}]_m)_{\ell=1}^m$ therefore solves the closed linear system with generator $A_m$ and initial value $(0,\dots,0,x_0^{\otimes m})$, so $[x]_m=[e^{tA_m}]_{1m}x_0^{\otimes m}$. The lift is block upper-triangular, so $[e^{tA_K}]_{1m}=[e^{tA_m}]_{1m}$ for $K\ge m$, and the first block of the truncated solution is $\sum_{m\le K}\varepsilon^m[e^{tA_K}]_{1m}x_0^{\otimes m}$. Taking $\ell=1$ and the coefficient of $\varepsilon^m$ in $\dot x=F_1x+F_2(x\otimes x)$ gives \eqref{eq:coef-hierarchy}.
\end{proof}
\noindent For the scalar equation $\dot u=-u-u^2$, $u(0)=\varepsilon$, one has $u=\varepsilon e^{-t}/(1+\varepsilon(1-e^{-t}))$, which is smooth for all real $\varepsilon>0$ and all $t$. Its singularity sits at the negative amplitude $\varepsilon=-1/(1-e^{-t})$, so $\rho(t)=1/(1-e^{-t})$ decreases from $\infty$ to $1$. With $\varepsilon=1.5$, the truncation converges in $K$ for $t<\ln3$ and diverges for later times, although the solution itself decays. This is the mechanism a time-uniform certificate must exclude.

\subsection{Each coefficient, uniformly in time}
\begin{theorem}[Bromwich coefficient bound]\label{thm:bromwich}
Assume \cref{as:hom} and $\operatorname{Re}\lambda\le-a<0$ for every eigenvalue $\lambda$ of $F_1$. Let $T_j(z)$ be the physical block-row operators of \cref{prop:row}. For every $j\ge2$, every $a'\in[0,a)$ and every $t\ge0$,
\begin{equation}\label{eq:bromwich}
e^{a't}\norm{x^{(j)}(t)}_2\le\beta_j(a'):=\frac1{2\pi}\int_{-\infty}^{\infty}\norm{T_j(-a'+iy)\,x_0^{\otimes j}}_2\,dy\le\frac{\norm{x_0}_2^j}{2\pi}\int_{-\infty}^{\infty}N_{1j}(-a'+iy)\,dy,
\end{equation}
with $N$ the block-norm matrix of \cref{thm:resolvent}. In particular $\sup_{t\ge0}\norm{x^{(j)}(t)}_2\le\beta_j:=\beta_j(0)$.
\end{theorem}
\begin{proof}
By \cref{lem:taylor}, $x^{(j)}(t)=\Pi_1[e^{tA_j}]_{1j}x_0^{\otimes j}$, and by the Cauchy integral formula for a closed contour $\Gamma$ around $\spec(A_j)$ together with \cref{prop:row}, $x^{(j)}(t)=\frac1{2\pi i}\oint_\Gamma e^{zt}T_j(z)x_0^{\otimes j}\,dz$. The integrand is analytic outside $\spec(A_j)$, which lies in $\{\operatorname{Re}z\le-a\}$ by \cref{lem:spectrum}. Replace $\Gamma$ by the boundary of the half-disc $\{\operatorname{Re}z\le-a',\ |z+a'|\le\varrho\}$ with $\varrho$ large. For $|z|\ge2\max_\ell\norm{D_\ell}$, a Neumann series gives $\norm{P_\ell(z)}\le2/|z|$, so $\norm{T_j(z)}\le C_j|z|^{-j}$. On the arc $|e^{zt}|\le e^{-a't}$, and the arc integral is at most $\pi\varrho\,e^{-a't}C_j\varrho^{-j}\norm{x_0}^j\to0$ for $j\ge2$. What remains is the integral over the line $\operatorname{Re}z=-a'$, $x^{(j)}(t)=\frac{e^{-a't}}{2\pi}\int e^{iyt}T_j(-a'+iy)x_0^{\otimes j}\,dy$, and $|e^{iyt}|=1$ gives the first inequality. The second follows from $\norm{T_j(z)}\le N_{1j}(z)$, which is the $(1,j)$ entry of the proof of \cref{thm:resolvent}.
\end{proof}
The integrand $T_j(iy)x_0^{\otimes j}$ is the Laplace transform of $x^{(j)}$ on the imaginary axis. It keeps each running sum $\mu$ through its own factor $1/(iy-\mu)$, so frequency mismatches and individual damping rates are both retained; the triangle inequality is applied only once, to the frequency integral. The exact integrand acts on symmetric tensors and can be evaluated in the occupation-number basis of dimension $\binom{n+j-1}{j}$ after symmetrizing $F_2$, which does not change \eqref{eq:ode}. The block-norm form needs only scalar quadrature but forgets which labels carry which eigenvalue sums. For the derivative couplings of KdV this loses a factor of about $5$ per order.

\subsection{From coefficients to all times}
\begin{theorem}[Time-uniform truncation from summable coefficients]\label{thm:summable}
Assume \cref{as:hom}, let $\beta_1\ge\sup_t\norm{e^{tF_1}x_0}_2$, and let $\beta_j\ge\sup_t\norm{x^{(j)}(t)}_2$ for $j\ge2$. If $\sum_j\beta_j|\varepsilon|^j<\infty$, then the solution with data $\varepsilon x_0$ exists for all $t\ge0$, equals $\sum_j\varepsilon^jx^{(j)}(t)$ uniformly in $t$, and
\begin{equation}\label{eq:summable}
\sup_{t\ge0}\norm{x(t)-x_K(t)}_2\le\sum_{j>K}\beta_j|\varepsilon|^j,\qquad \sup_{t\ge0}\norm{x(t)}_2\le\sum_{j\ge1}\beta_j|\varepsilon|^j .
\end{equation}
\end{theorem}
\begin{proof}
Let $S_K=\sum_{j\le K}\varepsilon^jx^{(j)}$ and $S=\lim_KS_K$, a uniform limit on $[0,\infty)$. By \eqref{eq:coef-hierarchy}, $S_K(t)=\varepsilon x_0+\int_0^t\big[F_1S_K+\sum_{j\le K}\varepsilon^j\sum_{a+b=j}F_2(x^{(a)}\otimes x^{(b)})\big]ds$. The double sum is a partial Cauchy product of two absolutely and uniformly convergent series, so it converges uniformly to $F_2(S\otimes S)$. Passing to the limit, $S(t)=\varepsilon x_0+\int_0^t[F_1S+F_2(S\otimes S)]ds$, so $S$ is a bounded $C^1$ solution. By uniqueness for the locally Lipschitz vector field, $S=x$ on $[0,\infty)$. The bounds follow from $x-x_K=\sum_{j>K}\varepsilon^jx^{(j)}$ and the triangle inequality.
\end{proof}
\Cref{thm:bromwich} supplies every $\beta_j$, but \cref{thm:summable} needs the whole infinite sequence. A computation reaches only finitely many orders, so the tail requires a separate argument.

\subsection{Certifying the tail by Poincar\'e linearization}
Assume \cref{as:diag} with $\operatorname{Re}\lambda_q<0$, and write $\Delta_{q,\alpha}=\langle\alpha,\lambda\rangle-\lambda_q$ for multi-indices $\alpha\in\mathbb N^n$, where $\langle\alpha,\lambda\rangle=\sum_p\alpha_p\lambda_p$ is a running eigenvalue sum. Assume \emph{non-resonance}, $\Delta_{q,\alpha}\ne0$ for all $q$ and $|\alpha|\ge2$. Since all eigenvalues lie in the open left half-plane, they are in the Poincar\'e domain, and the formal linearizing map $x=h(\xi)$, with $F_1\xi+F_2(\xi\otimes\xi)$ replaced by $F_1\xi$, exists and is unique with $h(\xi)=\xi+O(|\xi|^2)$. Its inverse $g=h^{-1}$ consists of the Koopman eigenfunctions with eigenvalues $\lambda_q$, $\tfrac{d}{dt}g_q(x(t))=\lambda_qg_q(x(t))$~\cite{MauroyMezic2016}. Writing $(F_2)_{q,pr}=\bra qF_2\ket{p,r}$ and expanding $h_q(\xi)=\sum_\alpha h_{q,\alpha}\xi^\alpha$, $g_q(x)=\sum_\alpha g_{q,\alpha}x^\alpha$, the conjugacy equations $F(h(\xi))=Dh(\xi)F_1\xi$ and $Dg(x)F(x)=F_1g(x)$ give $h_{q,e_p}=g_{q,e_p}=\delta_{qp}$ and, for $|\alpha|\ge2$,
\begin{align}
h_{q,\alpha}&=\frac1{\Delta_{q,\alpha}}\sum_{\alpha'+\alpha''=\alpha}\sum_{p,r}(F_2)_{q,pr}\,h_{p,\alpha'}h_{r,\alpha''},\label{eq:hrec}\\
g_{q,\alpha}&=-\frac1{\Delta_{q,\alpha}}\sum_{p,r,s}\alpha'_p\,(F_2)_{p,rs}\,g_{q,\alpha'},\qquad \alpha'=\alpha+e_p-e_r-e_s .\label{eq:grec}
\end{align}
The divisors $\Delta_{q,\alpha}$ are exactly the gaps between running sums and eigenvalues that appear in the resolvent blocks of \cref{prop:neumann}, evaluated on the spectrum. Define the \emph{majorants} $\hat h_{q,\alpha},\hat g_{q,\alpha}\ge0$ by the same recursions with every coefficient and every divisor replaced by its modulus, and $\hat h_q(s)=\sum_\alpha\hat h_{q,\alpha}s^\alpha$, $\hat g_q(s)=\sum_\alpha\hat g_{q,\alpha}s^\alpha$ for $s\in[0,\infty)^n$.

\begin{theorem}[Linearization certificate]\label{thm:linearization}
Assume \cref{as:hom,as:diag}, $\operatorname{Re}\lambda_q<0$ and non-resonance. Suppose there are $r_\star>0$ and polyradii $\sigma<s$ (componentwise) with
\begin{equation}\label{eq:cert-hyp}
\hat g_q\big(r_\star|x_0|\big)\le\sigma_q\quad\text{and}\quad\hat h_q(s)<\infty\qquad\text{for all }q,
\end{equation}
and set $\bar X_q=\hat h_q(\sigma)$. Then for every complex $|\varepsilon|\le r_\star$ and every $t\ge0$, $x(t;\varepsilon)=h\big(e^{tF_1}g(\varepsilon x_0)\big)$ and $|x_q(t;\varepsilon)|\le\bar X_q$. Consequently, for all $j\ge1$,
\begin{equation}\label{eq:cauchy-cert}
\sup_{t\ge0}\norm{x^{(j)}(t)}_2\le\norm{\bar X}_2\,r_\star^{-j}.
\end{equation}
\end{theorem}
\begin{proof}
\emph{Majorization.} By induction on $|\alpha|$ and the triangle inequality in \eqref{eq:hrec}--\eqref{eq:grec}, $|h_{q,\alpha}|\le\hat h_{q,\alpha}$ and $|g_{q,\alpha}|\le\hat g_{q,\alpha}$. Hence for $|\varepsilon|\le r_\star$ the series $g(\varepsilon x_0)$ converges absolutely, with $|g_q(\varepsilon x_0)|\le\sigma_q$, and $h$ converges absolutely on the closed polydisc $\{|\xi_q|\le s_q\}$, whose interior contains $\{|\xi_q|\le\sigma_q\}$.

\emph{Inverse.} The composition $\phi=g\circ h$ satisfies, formally, $D\phi(\xi)F_1\xi=Dg(h)\,Dh\,F_1\xi=Dg(h)F(h)=F_1\phi(\xi)$, with $\phi(\xi)=\xi+O(|\xi|^2)$. Comparing coefficients gives $\Delta_{q,\alpha}\phi_{q,\alpha}=0$, so $\phi=\mathrm{id}$ by non-resonance. Hence $g$ is the two-sided formal inverse of $h$. The majorant series $\hat h(\hat g(r_\star|x_0|))\le\hat h(\sigma)<\infty$ dominates the composed series $h(g(\varepsilon x_0))$, which therefore converges absolutely and can be rearranged, so $h(g(\varepsilon x_0))=\varepsilon x_0$.

\emph{All times.} Let $\xi(t)=e^{tF_1}g(\varepsilon x_0)$. Since $|e^{t\lambda_q}|\le1$, $|\xi_q(t)|\le\sigma_q$ for every $t\ge0$: in straightened coordinates the polydisc is never left. The function $y(t)=h(\xi(t))$ is therefore defined for all $t$, satisfies $|y_q(t)|\le\hat h_q(\sigma)=\bar X_q$, and solves $\dot y=Dh(\xi)F_1\xi=F(y)$ by the conjugacy identity, which holds as an identity of absolutely convergent series inside the polydisc. Since $y(0)=\varepsilon x_0$, uniqueness gives $y=x(\cdot\,;\varepsilon)$.

\emph{Cauchy estimate.} For each $t$, $\varepsilon\mapsto x(t;\varepsilon)$ is a locally uniform limit of polynomials in $\varepsilon$ on $|\varepsilon|<r_\star$, hence analytic there, bounded componentwise by $\bar X_q$ and continuous up to the boundary. By \cref{lem:taylor} its Taylor coefficients are $x^{(j)}(t)$, so $x^{(j)}(t)=\frac1{2\pi i}\oint_{|\varepsilon|=r}x(t;\varepsilon)\varepsilon^{-j-1}d\varepsilon$ for $r<r_\star$. This gives $\norm{x^{(j)}(t)}_2\le\norm{\bar X}_2r^{-j}$, and letting $r\uparrow r_\star$ gives \eqref{eq:cauchy-cert}.
\end{proof}
Taking moduli in \eqref{eq:hrec}--\eqref{eq:grec} discards cancellations between histories, so the certified radius is smaller than the true one. The divisors are nevertheless kept exactly, including their imaginary parts. This is the decisive difference from bounds through a single damping rate. When the modes oscillate, $|\Delta_{q,\alpha}|$ grows with $|\alpha|$ at a rate set by frequency mismatches as well as damping. For Model~3, $|\Delta_{q,\alpha}|\ge(2/\sqrt5)(|\alpha|-1)$ (\cref{lem:gap}), while the weakest damping is $0.05$. This growth rate is the normalized gap $\Delta(F_1)$ of~\cite{Jennings2025}. Here it enters through an analyticity radius, which yields a time-uniform bound without a trajectory bound as input.

\paragraph{Decay.} Let $-a=\max_q\operatorname{Re}\lambda_q<0$. In the proof of \cref{thm:linearization}, $|\xi_q(t)|\le e^{-at}\sigma_q$, and $\hat h_q$ has nonnegative coefficients and no constant term, so $\hat h_q(e^{-at}\sigma)\le e^{-at}\hat h_q(\sigma)$. The same argument therefore gives $|x_q(t;\varepsilon)|\le e^{-at}\bar X_q$ and
\begin{equation}\label{eq:cauchy-decay}
\norm{x^{(j)}(t)}_2\le e^{-at}\,\norm{\bar X}_2\,r_\star^{-j}\qquad(t\ge0,\ j\ge1).
\end{equation}
The tail of the certificate thus decays at the slowest linear rate, which matters when the target is a relative error (\cref{rem:liAn-complete}).

\subsection{The assembled certificate}
\begin{corollary}[Time-uniform truncation certificate]\label{cor:certificate}
Under the assumptions of \cref{thm:bromwich,thm:linearization} with $r_\star>1$, for every $K<J$,
\begin{equation}\label{eq:certificate}
\sup_{t\ge0}\norm{x(t)-x_K(t)}_2\ \le\ \sum_{j=K+1}^{J}\min\!\big(\beta_j,\ \norm{\bar X}_2r_\star^{-j}\big)\;+\;\frac{\norm{\bar X}_2\,r_\star^{-J}}{r_\star-1},
\end{equation}
and $\sup_{t\ge0}\norm{x(t)}_2\le\norm{\bar X}_2$. The truncation order needed for accuracy $\epsilon_K$ is therefore independent of $T$.
\end{corollary}
\begin{proof}
Apply \cref{thm:summable} at $\varepsilon=1$ with $\beta_j$ replaced by $\min(\beta_j,\norm{\bar X}_2r_\star^{-j})$, using \cref{thm:bromwich} and \eqref{eq:cauchy-cert}, and sum the geometric tail.
\end{proof}
\Cref{thm:bromwich} guarantees an upper bound only, with no universal tightness factor. In our examples the head is within a factor of about two of the true error, because it keeps phases and loses only the triangle inequality in frequency. The existence of a $T$-independent $K$ rests on the tail alone: the Cauchy term $\norm{\bar X}_2r_\star^{-j}$ is summable whenever $r_\star>1$, and the $\beta_j$ only sharpen the numbers. The tail needs only a crude radius $r_\star>1$, because it is multiplied by $r_\star^{-J}$. The solution bound $\norm{\bar X}$ is produced by the certificate, not assumed, so it can also be fed into \cref{prop:timeuniform} without circularity.

\begin{remark}[Time independence in Li and An's programme]\label{rem:liAn-complete}
\Cref{cor:ff} removes the explicit time dependence of the contour solver, and \cref{thm:nc-e2e} gives the end-to-end cost of the node-coherent route at fixed $K$. With $K$ chosen by \cref{cor:certificate}, or by the analytic \cref{thm:analytic} below, the truncation order is also independent of $T$, even when the lift is not dissipative and $R_P,R_\Delta>1$. These certificates bound the absolute error. The target accuracy of an end-to-end statement is relative, $\epsilon\norm{x(T)}_2$, and $\norm{x(T)}_2$ decays. The Cauchy tail \eqref{eq:cauchy-decay} and the bound of \cref{thm:analytic} decay at the slowest linear rate $a$, so with them $K$ depends on $T$ only through $\norm{x(T)}_2e^{aT}$ (\cref{thm:nonres-unif}). The head bound \eqref{eq:bromwich} with the contour on $\operatorname{Re}z=-a'$, $0<a'<a$, decays only at the rate $a'$, which costs a factor $e^{(a-a')T}$ in relative accuracy. The output norm itself enters every postselected method.
\end{remark}

\begin{remark}[How the hypotheses are verified]\label{rem:verify}
The integrand of $\beta_j$ is represented exactly on the symmetric subspace, but the integral itself is evaluated numerically, by quadrature on a truncated frequency window with an analytic $|y|^{-j}$ tail added beyond it. The majorant coefficients are computed to degree $D$, and their tails beyond $D$ are closed by explicit inequalities (\cref{app:certificate}). For $\hat h$ this is an induction that uses the growth of $|\Delta_{q,\alpha}|$. For $\hat g$ it is a per-degree ratio bound below one, checked numerically up to degree $3000$ and by an explicit inequality beyond it (\cref{lem:gasym}). All computations in this paper use double-precision arithmetic. They are therefore computer-assisted verifications, not yet computer-assisted proofs. Two steps would close the gap: repeating the finite majorant computations with directed rounding, which suffices for $r_\star$, $\norm{\bar X}_2$ and hence for the existence of a $T$-independent $K$; and validated quadrature for the $\beta_j$, with rigorous enclosures of the window and frequency-tail errors, which is needed for the sharp values in \cref{tab:cert}.
\end{remark}

\subsection{An analytic certificate under a gap condition}\label{sec:analytic-cert}
\Cref{thm:linearization} leaves $r_\star$ and $\bar X$ to a computation. If every divisor is replaced by a uniform lower bound proportional to $|\alpha|-1$, the majorant recursions can be solved in closed form. The result is a certificate that needs no computation at all. It is far more conservative than \cref{cor:certificate}, and it is a pen-and-paper proof.

\begin{lemma}[Normalized non-resonance gap]\label{lem:gappos}
Assume \cref{as:diag}, $\operatorname{Re}\lambda_q\le-a<0$ for all $q$, and non-resonance. Then
\[
\Delta_\star:=\inf_{q,\ |\alpha|\ge2}\frac{|\Delta_{q,\alpha}|}{|\alpha|-1}>0 .
\]
$\Delta_\star$ coincides with the gap $\Delta$ of \eqref{eq:RDelta}.
\end{lemma}
\begin{proof}
Let $\Lambda=\max_q|\operatorname{Re}\lambda_q|$. For $|\alpha|\ge2$, $\operatorname{Re}\Delta_{q,\alpha}\le-a|\alpha|+\Lambda$, so $|\Delta_{q,\alpha}|\ge a|\alpha|-\Lambda\ge\frac a2(|\alpha|-1)$ whenever $|\alpha|\ge2\Lambda/a-1$. The finitely many pairs $(q,\alpha)$ with $2\le|\alpha|<2\Lambda/a-1$ have $\Delta_{q,\alpha}\ne0$ by non-resonance. The infimum is therefore the minimum of finitely many positive numbers and $a/2$.
\end{proof}

For weights $w_q>0$ define
\begin{equation}\label{eq:analytic-params}
\beta_w=\max_q\sum_{p,r}\frac{|(F_2)_{q,pr}|\,w_pw_r}{w_q},\qquad
\kappa=\frac{\beta_w}{\Delta_\star},\qquad
m_0=\max_q\frac{|(x_0)_q|}{w_q},\qquad
\vartheta=\frac{\kappa\,m_0}{3-2\sqrt2}.
\end{equation}

\begin{theorem}[Analytic time-uniform truncation certificate]\label{thm:analytic}
Assume \cref{as:hom,as:diag} with $\operatorname{Re}\lambda_q\le-a\le0$ for all $q$, a constant $\Delta_\star>0$ with $|\Delta_{q,\alpha}|\ge\Delta_\star(|\alpha|-1)$ for all $q$ and $|\alpha|\ge2$, and $\vartheta<1$ in \eqref{eq:analytic-params}. Then the solution exists for all $t\ge0$, and for all $t\ge0$, $j\ge1$ and $q$,
\begin{align}
|x^{(j)}_q(t)|&\le w_q\,\frac{\sqrt2-1}{\kappa}\,e^{-at}\,\vartheta^{\,j},\qquad |x_q(t)|\le w_q\,\frac{\sqrt2-1}{\kappa}\,e^{-at},\label{eq:analytic-coef}\\
\norm{x(t)-x_K(t)}_2&\le\norm{w}_2\,\frac{\sqrt2-1}{\kappa}\,e^{-at}\,\frac{\vartheta^{K+1}}{1-\vartheta}.\label{eq:analytic-trunc}
\end{align}
\end{theorem}
\begin{proof}
\emph{Normalization.} The substitution $x=Wy$, $W=\mathrm{diag}(w)$, leaves the diagonal $F_1$ and all $\Delta_{q,\alpha}$ unchanged, replaces $(F_2)_{q,pr}$ by $(F_2)_{q,pr}w_pw_r/w_q$, and gives $x^{(j)}=Wy^{(j)}$. It therefore suffices to take $w\equiv1$, so that $\beta:=\beta_w=\max_q\sum_{p,r}|(F_2)_{q,pr}|$ and $m_0=\norm{x_0}_\infty$. For a vector power series $f$ without constant term put $N_d[f]=\max_q\sum_{|\alpha|=d}|f_{q,\alpha}|$. Two facts are used throughout: (i) for scalar series, $\sum_{|\alpha|=d}|(ab)_\alpha|\le\sum_{d_1+d_2=d}\big(\sum_{|\alpha|=d_1}|a_\alpha|\big)\big(\sum_{|\alpha|=d_2}|b_\alpha|\big)$; (ii) if $\max_q|\zeta_q|\le\tau$, then $|f_q(\zeta)|\le\sum_dN_d[f]\tau^d$.

\emph{Step 1: the linearizing map.} Summing the moduli of \eqref{eq:hrec} over $|\alpha|=d$ and using (i) and the gap bound gives $N_d[h]\le\frac{\beta}{\Delta_\star(d-1)}\sum_{d_1+d_2=d}N_{d_1}[h]N_{d_2}[h]$. Since $N_1[h]=1$, induction gives $N_d[h]\le\frac{\beta}{\Delta_\star(d-1)}(d-1)\kappa^{d-2}=\kappa^{d-1}$. Hence $h$ converges absolutely on $\{\max_q|\zeta_q|\le\tau\}$ for every $\tau<1/\kappa$, with
\[
|h_q(\zeta)|\le\varphi(\tau):=\frac{\tau}{1-\kappa\tau},\qquad |h_q(\zeta)-\zeta_q|\le\psi(\tau):=\frac{\kappa\tau^2}{1-\kappa\tau}.
\]
Inside the open polydisc of radius $1/\kappa$ both sides of $F(h(\zeta))=Dh(\zeta)F_1\zeta$ are absolutely convergent series with equal coefficients, so the identity holds there.

\emph{Step 2: the inverse map.} Write $h=\mathrm{id}+\mathcal N$. Since $h$ is tangent to the identity, it has a unique two-sided formal inverse $g$, which satisfies $g=x-\mathcal N\circ g$. Let $G(r)$ be the formal power series solving $G=r+\psi(G)$; its coefficients $G_d$ are nonnegative. The degree-$d$ part of $\mathcal N\circ g$ involves only coefficients of $g$ of degree below $d$, so by (i) and induction on $d$, $N_d[g]\le\sum_{k\ge2}N_k[\mathcal N]\,[S_{<d}(r)^k]_d\le[\psi(G)]_d=G_d$, where $S_{<d}(r)=\sum_{j<d}N_j[g]r^j$. With $u=\kappa G$ the equation becomes $2u^2-(1+\kappa r)u+\kappa r=0$, so
\[
u(r)=\tfrac14\Big[(1+\kappa r)-\sqrt{(1+\kappa r)^2-8\kappa r}\Big].
\]
Its only singularities are the branch points $\kappa r=3\pm2\sqrt2$. Therefore $G$ has radius of convergence $r_c=(3-2\sqrt2)/\kappa$, and $u$ increases on $[0,r_c]$ to $u(r_c)=1-1/\sqrt2$. For $\max_q|x_q|\le r<r_c$, $g(x)$ converges absolutely with $\max_q|g_q(x)|\le G(r)=u(r)/\kappa<1/\kappa$. The composed series $h(g(x))$ is dominated by $\varphi(G(r))<\infty$, so it can be rearranged, and $h(g(x))=x$.

\emph{Step 3: all times.} Let $r<r_c$, $|\varepsilon|m_0\le r$, and $\zeta(t)=e^{tF_1}g(\varepsilon x_0)$. Since $\operatorname{Re}\lambda_q\le-a$, $|\zeta_q(t)|\le e^{-at}G(r)<1/\kappa$ for all $t\ge0$. The curve $y=h\circ\zeta$ is $C^1$ with $\dot y=Dh(\zeta)F_1\zeta=F(y)$ by Step 1, and $y(0)=\varepsilon x_0$ by Step 2. By uniqueness for the locally Lipschitz field $F$, $x(t;\varepsilon)=y(t)$ exists for all $t\ge0$. Since $\varphi(s\tau)\le s\varphi(\tau)$ for $s\in[0,1]$,
\[
|x_q(t;\varepsilon)|\le\varphi\big(e^{-at}G(r)\big)\le e^{-at}\frac{u(r)/\kappa}{1-u(r)}\le e^{-at}\,\frac{\sqrt2-1}{\kappa}.
\]

\emph{Step 4: Cauchy estimate.} For fixed $t$, $\varepsilon\mapsto h(e^{tF_1}g(\varepsilon x_0))$ is a composition of series that converge absolutely and uniformly on $|\varepsilon|\le r/m_0$, so it is analytic there. By \cref{lem:taylor} its Taylor coefficients are $x^{(j)}(t)$. The Cauchy estimate on $|\varepsilon|=r/m_0$ gives $|x^{(j)}_q(t)|\le e^{-at}\frac{\sqrt2-1}{\kappa}(m_0/r)^j$. Letting $r\uparrow r_c$, $m_0/r\to\vartheta$.

\emph{Step 5: truncation.} Since $\vartheta<1$, the point $\varepsilon=1$ lies inside the disc, so $x(t)-x_K(t)=\sum_{j>K}x^{(j)}(t)$ by \cref{lem:taylor}. Summing the geometric series and undoing the normalization gives \eqref{eq:analytic-coef}--\eqref{eq:analytic-trunc}.
\end{proof}

\begin{remark}[Scope of \cref{thm:analytic}]\label{rem:analytic}
(i) \Cref{thm:analytic} needs neither dissipativity of the lift nor a trajectory bound, and it produces the bound $|x_q(t)|\le w_q(\sqrt2-1)/\kappa$. It is the closed-form special case of \cref{thm:linearization} obtained by replacing every divisor by $\Delta_\star(|\alpha|-1)$. It also discards all cancellations between merge histories, so its radius is conservative and its constants are large (\cref{cor:model3-analytic}). (ii) Its smallness condition $\vartheta<1$ has the same form as $R_\Delta<1$ of \cite[Thm.~5.9]{Jennings2025}, nonlinearity times size over the normalized gap, but its conclusion holds for all $t$ with no factor $t$ and no trajectory bound $\bar x$ as input. Neither condition implies the other in general. (iii) The factor $e^{-at}$ makes it usable for relative accuracy (\cref{thm:nonres-unif}).
\end{remark}

\begin{corollary}[A non-dissipative instance]\label{cor:model3-analytic}
For Model~3 with $F_1=\mathrm{diag}(-\eta-i,-2)$, $0<\eta\le1$, and $x_0=(1,0.3)$, take $w=(1,\sqrt2)$. Then $\beta_w=\sqrt2f_2$, \cref{lem:gap} gives $\Delta_\star\ge2/\sqrt5$, so $\kappa\le f_2\sqrt{10}/2$ and $m_0=1$. The hypotheses of \cref{thm:analytic} therefore hold whenever
\[
f_2<\frac{2(3-2\sqrt2)}{\sqrt{10}}\approx0.1085,
\]
uniformly in $\eta\in(0,1]$, and \eqref{eq:analytic-trunc} holds with $a=\eta$.
\end{corollary}
\begin{proof}
Both rows give $\sum_{p,r}|(F_2)_{q,pr}|w_pw_r/w_q=\sqrt2f_2$: the first $f_2w_0w_1/w_0$, the second $(f_2w_0^2+\tfrac12f_2w_1^2)/w_1$. The rest is \eqref{eq:analytic-params} and \cref{lem:gap}.
\end{proof}
At $(\eta,f_2)=(0.001,0.1)$ we have $\vartheta=0.922$. This instance is outside every earlier sufficient condition we know of. The lift is not dissipative, with $\varsigma_K$ between $-0.00025$ and $-0.0088$ for $2\le K\le6$. The best diagonal Lyapunov weight gives $R_P=111.6$, and \eqref{eq:RDelta} with $\bar x=\max_{t\le6000}\norm{x(t)}_2=1.044$ gives $R_\Delta=1.04$. The price of a closed form is the size of the constants. At this instance \eqref{eq:analytic-trunc} gives $45.3$, $38.4$ and $32.7$ at $K=2,4,6$, while the observed $\sup_{t\le6000}\norm{x-x_K}_2$ is $4.5\times10^{-3}$, $2.7\times10^{-5}$ and $1.9\times10^{-7}$; the bound falls below $10^{-2}$ only at $K\approx106$. \Cref{thm:analytic} is therefore an existence result: it proves that a $T$-independent $K$ exists in a non-dissipative regime, and \cref{cor:certificate} supplies sharp numbers. Its algebraic steps (the branch points, $u(r_c)$, $\varphi(G(r_c))$, the Model~3 constants and the core inequality of \cref{lem:gap}) were checked symbolically, and the instance values above by \texttt{analytic\_instance.py}.

\subsection{A simpler entrywise bound}\label{sec:timeuniform}
We also record a cruder time-uniform bound that needs only a solution bound $\bar X$. \Cref{cor:certificate} now supplies such a bound a~priori. Let $\hat P_j=\mathrm{diag}\big(1/(-\operatorname{Re}\mu(q))\big)_{q\in\Lab^j}$ on $\mathcal H_j$, and let $\hat B_j$ be built from the absolute route operator $\hat F_2$ as in \eqref{eq:blocks}.
\begin{proposition}[Entrywise time-uniform bound]\label{prop:timeuniform}
Assume \cref{as:hom,as:diag,as:route}, $\operatorname{Re}\lambda_q\le-a<0$ for all $q$, and $|x_q(s)|\le\bar X_q$ for $s\in[0,t]$. Then, entrywise,
\begin{equation}\label{eq:timeuniform}
|x(t)-x_K(t)|\le\hat P_1\hat B_1\hat P_2\hat B_2\cdots\hat P_K\hat B_K\,\bar X^{\otimes(K+1)},
\end{equation}
and consequently $\norm{x(t)-x_K(t)}_2\le\norm{\bar X}_2\big(\norm{\hat F_2}\norm{\bar X}_2/a\big)^K$. Neither bound depends on $t$.
\end{proposition}
\begin{proof}
The exact tensor powers $Y=(x,x^{\otimes2},\dots,x^{\otimes K})$ satisfy $\dot Y=A_KY+\iota_KB_Kx^{\otimes(K+1)}$, where $\iota_K$ embeds the degree-$K$ block; this is the term dropped by truncation. By Duhamel's formula, $x(t)-x_K(t)=\int_0^t\Pi_1e^{(t-s)A_K}\iota_KB_Kx(s)^{\otimes(K+1)}ds$. By \cref{prop:neumann,prop:paths} and the argument of \cref{thm:dd} with $e^{\tau\,\cdot}$, $\Pi_1e^{\tau A_K}\iota_K\ket{q^{(K)}}$ is a sum over merge histories of their weights times divided differences $e^{\tau\,\cdot}[\mu_1,\dots,\mu_K]$. By the Hermite--Genocchi formula each divided difference is an iterated convolution of the exponentials $e^{\mu_j\tau}$. Its modulus is at most the same integral with $\mu_j$ replaced by $\operatorname{Re}\mu_j\le-ja$, and integrating over $\tau\in[0,\infty)$ gives $\prod_j(-\operatorname{Re}\mu_j)^{-1}$. Bounding the forcing entrywise by $\hat B_K\bar X^{\otimes(K+1)}$ and every coefficient by its modulus gives \eqref{eq:timeuniform}. For the norm bound, $\hat P_j\le(ja)^{-1}I$ entrywise and $\norm{\hat B_j}\le j\norm{\hat F_2}$, so the factorials cancel.
\end{proof}
\Cref{prop:timeuniform} keeps heterogeneous damping but takes the modulus of every phase, so it decreases slowly with $K$, or not at all for Model~3 (\cref{tab:timeuniform}). Its scalar consequence is an $R<1$-type condition with $\norm{\bar X}$ in place of $\norm{x_0}$. \Cref{thm:bromwich} keeps the phases, and this is why it is tight.

\begin{table}[t]
\centering\small
\caption{\Cref{prop:timeuniform} against the true truncation error, $\sup_{t\le60}\norm{x(t)-x_K(t)}_2$, with $\bar X_q=\max_{t\le60}|x_q(t)|$ from the nonlinear solution. Model~3 has $\eta=0.05$; KdV has $\nu=0.05$, $c_3=0.3$, $A=0.1$ and $\norm{x_0}_2=0.079$. The certificate of \cref{cor:certificate} for the first row is in \cref{tab:cert}.}
\label{tab:timeuniform}
\begin{tabular}{@{}lrrrrr@{}}
\toprule
System & $K=2$ & $K=3$ & $K=4$ & $K=5$ & $K=6$\\
\midrule
Model 3, $f_2=0.5$: true & $1.1\times10^{-1}$ & $3.6\times10^{-2}$ & $1.5\times10^{-2}$ & $5.6\times10^{-3}$ & $2.4\times10^{-3}$\\
\phantom{Model 3, $f_2=0.5$:} bound & $3.4$ & $9.2$ & $10.5$ & $26.3$ & $32.2$\\
Model 3, $f_2=0.3$: true & $3.7\times10^{-2}$ & $7.0\times10^{-3}$ & $1.8\times10^{-3}$ & $4.1\times10^{-4}$ & $1.0\times10^{-4}$\\
\phantom{Model 3, $f_2=0.5$:} bound & $1.06$ & $1.71$ & $1.09$ & $1.60$ & $1.10$\\
KdV, $m=4$: true & $3.7\times10^{-4}$ & $1.6\times10^{-5}$ & $2.1\times10^{-6}$ & $1.2\times10^{-7}$ & --\\
\phantom{Model 3, $f_2=0.5$:} bound & $2.8\times10^{-2}$ & $2.1\times10^{-2}$ & $1.5\times10^{-2}$ & $1.1\times10^{-2}$ & --\\
\bottomrule
\end{tabular}
\end{table}

%% file: part3b.tex
%=====================================================================
\section{The node-coherent algorithm}\label{sec:route2}
%=====================================================================
\subsection{Overview}
This section generalizes the $K=2$ circuit of \cref{sec:worked} to any $K$, any number of routes, and eigenvalue sums computed by arithmetic. As there, we want a quantum state proportional to $x_M(T)$. By \cref{prop:row,prop:paths}, $x_M(T)$ is a sum of many terms, indexed by a contour node $m$ with weight $w_m$; a source degree $\ell$; the input labels $q^{(\ell)}$; and a merge history $h$. Each term is a product of simple numbers: input amplitudes $(x_0)_q$, coupling coefficients $b_t$, and reciprocals $1/(z_m-\mu_j)$ of running eigenvalue sums. The circuit builds all terms at once in superposition, gives each the correct product of factors as an amplitude, and lets terms that end at the same output label interfere.
\begin{enumerate}[label=(\alph*),itemsep=2pt]
\item \emph{Choose a term coherently.} Prepare the node $m$ and degree $\ell$ in superposition, with amplitudes chosen so that after the final unpreparation each pair carries total weight $w_m\rho^\ell\Theta_{m,\ell}/\Lambda$. Prepare $\ell$ copies of the input state in the label slots.
\item \emph{Apply the first reciprocal.} Compute $\mu_\ell$ into a work register and rotate a flag so that the success branch acquires $1/(z_m-\mu_\ell)$ up to a known scale; uncompute.
\item \emph{Merge, one degree at a time.} For $d=\ell,\dots,2$: choose a merge position and route in uniform superposition (for $K=2$ there was only one position and one route); replace the pair $(p,r)$ by $(\sigma_t(p,r),r)$ and move the second label to a retired slot; rotate a new flag by the coupling coefficient times the reciprocal of the new running sum. The retired label is erased coherently by projecting its slot onto a fixed state, so that different $(p,r)$ with the same image interfere; this also sums over merge positions.
\item \emph{Close the contour sum} by undoing the node/degree preparation, and \emph{postselect} on every register except the output slot returning to zero. The output slot then holds $x_M(T)/\Lambda$.
\end{enumerate}
Every quantity used to control a rotation is a single number computed coherently from the registers: a node index, a merged label, or an eigenvalue sum. No table of path coefficients is precomputed.

\subsection{Registers and coherent maps}
The registers, all initialized to $\ket0$, are a node register $J$ with $\lceil\log_2M\rceil$ qubits; a degree register $S$ with $\lceil\log_2K\rceil$ qubits; label slots $X_1,\dots,X_K$ with $q_b$ qubits each; for each stage $2\le d\le K$ a route register $G_d$ over $\{1,\dots,d-1\}\times\{1,\dots,R\}$ and a flag register $\Phi_d$ of $f$ qubits; success qubits $f_1,\dots,f_K$; and a clean workspace $W$. The algorithm uses three coherent maps: the eigenvalue-sum map (P1); the input rotation $R^{\rm in}$, controlled on $(m,\mu)$, which gives $f_1$ the amplitude $h^{\rm in}_m(\mu)=[\alpha_m(z_m-\mu)]^{-1}$ on $\ket0$; and the stage rotation $R^{(d)}$, controlled on $m$, the route $t$, the merge data $(s,r,\phi)$ and the post-merge sum $\mu'$, which gives $f_d$ the amplitude $h^{(d)}_m=b_t(p,r)/[\beta_{m,d}(z_m-\mu')]$. The scales
\begin{equation}\label{eq:scales}
\alpha_m\ge\max_\mu\frac1{|z_m-\mu|},\qquad \beta_{m,d}\ge\max\frac{|b_t(p,r)|}{|z_m-\mu'|}
\end{equation}
range over reachable sums and nonzero-coefficient merges at the relevant degree, so every encoded amplitude has modulus at most one and is encoded by \eqref{eq:amp}. When the $\lambda_q$ are real and the nodes come in conjugate pairs, the entry for $\bar z_m$ is the complex conjugate of that for $z_m$ and is obtained by $\phi\mapsto-\phi$. The rotations depend on a history only through scalar quantities; no per-pair or per-history coefficient is stored.

\subsection{Normalization and source preparation}
Define the stage factor, branch scales and total normalization
\begin{equation}\label{eq:Lambda}
\Xi_d=(d-1)R\,2^{f/2}\sqrt L,\qquad \Theta_{m,\ell}=\alpha_m\prod_{d=2}^{\ell}\Xi_d\beta_{m,d},\qquad \Lambda=\sum_{m=0}^{M-1}\sum_{\ell=1}^K|w_m|\rho^\ell\Theta_{m,\ell}.
\end{equation}
Let $A_w\ket0_{JS}=\sum_{m,\ell}e^{i\arg w_m}\sqrt{|w_m|\rho^\ell\Theta_{m,\ell}/\Lambda}\ket{m,\ell}$, and let $A_{|w|}$ denote the same map without phases.

\begin{algorithm}[t]
\caption{Node-coherent finite-path contour circuit}\label{alg:route2}
\begin{algorithmic}[1]
\State Apply $A_w$ to $(J,S)$.
\State For $i=1,\dots,K$, apply $U_x$ to $X_i$ controlled on $\ell\ge i$.
\State Compute $\mu(X_1,\dots,X_\ell)$ into $W$, apply $R^{\rm in}$ to $f_1$ controlled on $(J,W)$, and uncompute $W$.
\For{$d=K,K-1,\dots,2$, each step controlled on $\ell\ge d$}
\State Prepare $G_d$ uniformly over $(a,t)\in\{1,\dots,d-1\}\times\{1,\dots,R\}$.
\State Controlled on $(a,t)$: map $(X_a,X_{a+1},\Phi_d)\mapsto(\sigma_t,X_{a+1},\phi_t)$, then cyclically move $X_{a+1}$ to slot $d$, shifting $X_{a+2},\dots,X_d$ down by one.
\State Copy the merged label into $W$, compute $\mu'=\mu(X_1,\dots,X_{d-1})$ into $W$, apply $R^{(d)}$ to $f_d$, and uncompute $W$.
\State Apply $H^{\otimes q_b}$ to the retired slot $X_d$, $H^{\otimes f}$ to $\Phi_d$, and the inverse uniform preparation to $G_d$.
\EndFor
\State Apply $A_{|w|}^\dagger$ to $(J,S)$.
\State Accept iff $J$, $S$, every $G_d$, $\Phi_d$, $X_2,\dots,X_K$ and every $f_i$ read zero; the output is in $X_1$.
\end{algorithmic}
\end{algorithm}

\begin{figure}[t]
\centering
\includegraphics[width=\textwidth]{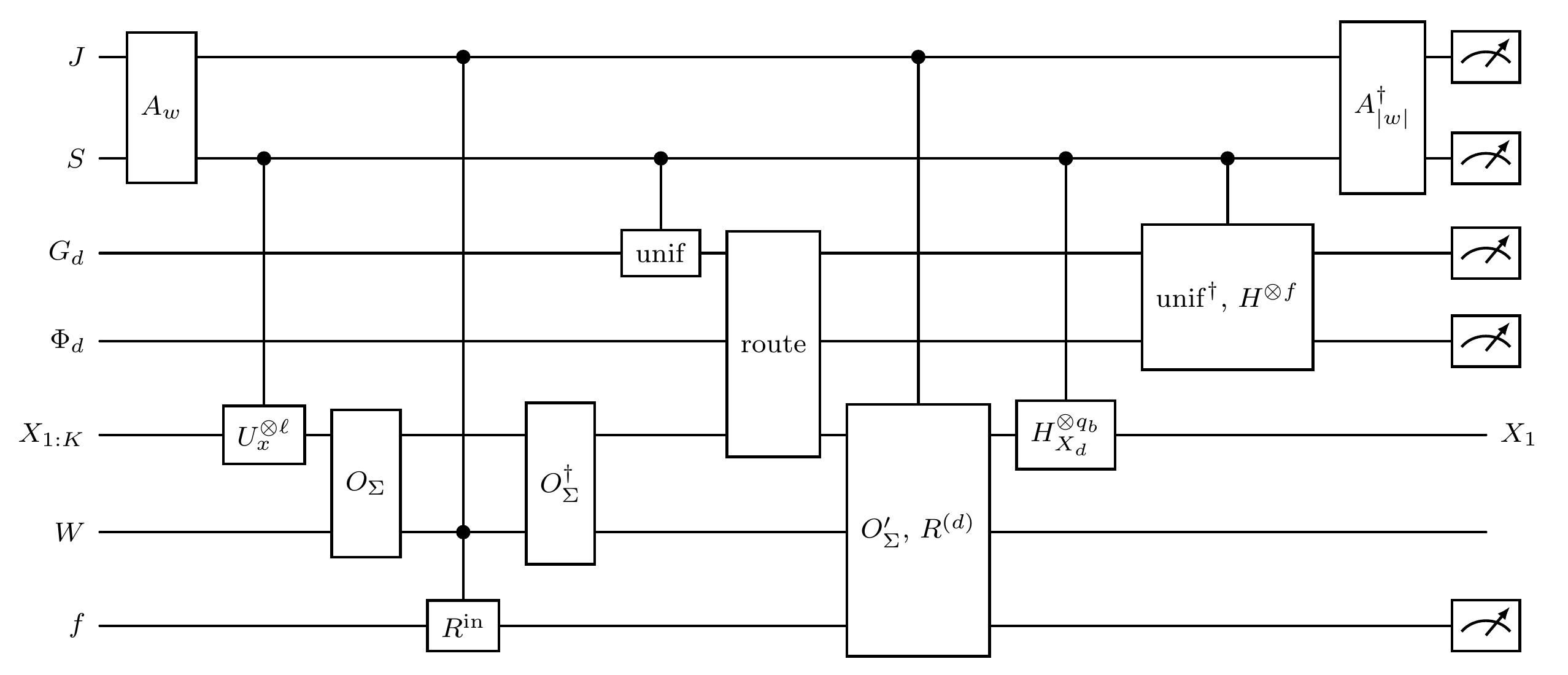}
\caption{Circuit of \cref{alg:route2} with one merge stage shown; the stage is repeated for $d=K,\dots,2$, each controlled on $\ell\ge d$. $A_w$ prepares node $m$ and degree $\ell$. $O_\Sigma$ writes the eigenvalue sum into $W$, so that $R^{\rm in}$ applies $[\alpha_m(z_m-\mu)]^{-1}$. The route block selects an adjacent pair and a route, merges the pair reversibly with a flag, and retires the second label to slot $X_d$. $(O'_\Sigma,R^{(d)})$ computes the post-merge sum and applies $b_t/[\beta_{m,d}(z_m-\mu')]$. Projecting the retired slot, the flags and the route register contributes $1/\Xi_d$. Acceptance on the all-zero record leaves $x_M(T)/\Lambda$ in $X_1$ (\cref{thm:route2}).}
\label{fig:route2}
\end{figure}

\subsection{Correctness}
\begin{lemma}[Merge-stage block-encoding]\label{lem:merge}
Omit $R^{(d)}$. Then steps 5--8 of \cref{alg:route2}, followed by projection of $G_d$, $\Phi_d$ and the retired slot onto $\ket0$, act on $\mathcal H_d$ as $B^\circ_{d-1}/\Xi_d$, where $B^\circ_{d-1}$ is $B_{d-1}$ with every coefficient $b_t$ replaced by $1$. With $R^{(d)}$ included and $f_d$ projected onto $\ket0$, the node-$m$ branch acquires $P_{d-1}(z_m)B_{d-1}/(\Xi_d\beta_{m,d})$.
\end{lemma}
\begin{proof}
Fix a basis input $\ket{q^{(d)}}$. The route preparation contributes $[(d-1)R]^{-1/2}$ on each $(a,t)$. By \cref{as:route}, the merge, flag and cyclic shift map $\ket{q^{(d)}}$ injectively to $\ket{q^{(d-1)}(a,t)}\ket{q^{(d)}_{a+1}}_{X_d}\ket{\phi_t}_{\Phi_d}$, which is reversible. Projecting through $H^{\otimes q_b}$ and $H^{\otimes f}$ contributes $L^{-1/2}2^{-f/2}$ for every retired label and flag. Projecting $G_d$ through the inverse uniform preparation contributes $[(d-1)R]^{-1/2}$ for every $(a,t)$. Summing over $(a,t)$ gives $\Xi_d^{-1}\sum_{a,t}\ket{q^{(d-1)}(a,t)}$. The rotation multiplies branch $(a,t)$ by $c_d(a,t)/[\beta_{m,d}(z_m-\mu_{d-1})]$.
\end{proof}

\begin{theorem}[Accepted output]\label{thm:route2}
If all preparations, coherent maps and rotations are exact, acceptance in \cref{alg:route2} leaves $x_M(T)/\Lambda$ in $X_1$. Consequently $p_{\rm acc}=\norm{x_M(T)}_2^2/\Lambda^2$.
\end{theorem}
\begin{proof}
Fix $(m,\ell)$. Preparation by $A_w$ and projection through $A^\dagger_{|w|}$ contribute $w_m\rho^\ell\Theta_{m,\ell}/\Lambda$. The input copies contribute $x_0^{\otimes\ell}/\rho^\ell$, and $R^{\rm in}$ contributes $P_\ell(z_m)/\alpha_m$. By \cref{lem:merge}, the active stages $d=\ell,\dots,2$ contribute $\prod_dP_{d-1}(z_m)B_{d-1}/(\Xi_d\beta_{m,d})$, while inactive stages leave their registers in $\ket0$. The scales cancel against $\Theta_{m,\ell}$, leaving $w_mT_\ell(z_m)x_0^{\otimes\ell}/\Lambda$. All non-output registers return to $\ket0$ on the accepted branch, so the branches interfere, and summation with \cref{prop:row} gives the claim. Each flag and retired register is untouched after its last use, so rejected components never re-enter the accepted subspace.
\end{proof}
Replacing $R^{\rm in}$ and $R^{(d)}$ by other contractive encodings implements the correspondingly modified coefficients.
\begin{remark}[Zero-mode padding]\label{rem:zeromode}
If some label $0$ satisfies $\lambda_0=0$ (the mean mode in periodic problems), then $\mu(X_1,\dots,X_K)$ equals $\mu(X_1,\dots,X_\ell)$ on degree $\ell$, because unused slots hold $0$. A single input rotation then serves all degrees without control on $S$. This holds for periodic diffusion but not in general, and in particular not for the Dirichlet case.
\end{remark}
In the compiled $n=4$ periodic instance of \cref{sec:compiled-burgers} the registers are $J$ (3 qubits, 8 nodes), $S$ (1 qubit for $K=2$, 2 for $K=3$), two or three 2-qubit label slots, a 3-qubit eigenvalue-sum register, a 2-qubit copy of the merged label ($K=3$), a 1-qubit route register ($K=3$), and $K$ flags: 13 and 20 qubits in total.

\begin{remark}[Comparison with the black-box route]\label{rem:compare}
The node-coherent scale $\alpha_m$ is exactly $1/\dist(z_m,\Sig)$, the node-adaptive normalization of the resolvent, and no polynomial approximation is involved. The black-box route with a global $\delta$ pays $\max_m\gamma(z_m)(\alpha_A+|z_m|)$ in the degree at every node. Normalizing each black-box node by its own resolvent norm would reduce its LCU norm, but it does not remove the degree factor of \cref{prop:lower}.
\end{remark}

%% file: part4.tex
%=====================================================================
\section{Normalization, acceptance, error and cost}\label{sec:norm}

%=====================================================================
Both constructions are correct; what they cost is set by the normalization $\Lambda$, because the expected number of attempts is $\Lambda^2/\norm{x_M}^2$ (or $\Lambda/\norm{x_M}$ with amplitude amplification). This section asks how $\Lambda$ of the node-coherent algorithm behaves as the truncation order $K$ grows (\cref{sec:Kunif}) and as the grid is refined (\cref{sec:gridunif}), and then assembles the error budget and the end-to-end cost (\cref{sec:budget,sec:cost}). In the $K=2$ circuit of \cref{sec:worked}, $\Lambda$ collected three things: the scales $\alpha_m,\beta_m$, the factor $\sqrt L$ from forgetting the retired label, and the contour weights. For general $K$ each merge stage contributes such factors, and the question is whether their product stays bounded.

\subsection{Uniformity in the truncation order}\label{sec:Kunif}
Let $\bar\alpha=\max_m\alpha_m$, $\bar\beta_d=\max_m\beta_{m,d}$, and define the stage-wise dissipation parameters
\begin{equation}\label{eq:kappa}
\kappa_d=\Xi_d\,\rho\,\bar\beta_d=(d-1)R\,2^{f/2}\sqrt L\,\rho\,\bar\beta_d .
\end{equation}
From \eqref{eq:Lambda}, $\Lambda\le W_M\bar\alpha\rho\sum_{\ell=1}^K\prod_{d=2}^\ell\kappa_d$. The factor $(d-1)$ in $\kappa_d$ counts merge positions and is intrinsic to the operator, since $\norm{\hat B_{d-1}}$ grows linearly in $d$.
\begin{corollary}[Degree-uniform normalization]\label{cor:Kuniform}
If $\kappa_d\le c<1$ for $2\le d\le K$, then $\Lambda\le W_M\bar\alpha\rho/(1-c)$, independently of $K$.
\end{corollary}
\begin{proof}
$\sum_{\ell=1}^K\prod_{d=2}^\ell\kappa_d\le\sum_{\ell\ge1}c^{\ell-1}=1/(1-c)$.
\end{proof}
For nodes in a sector, $|z_m|\ge z_*>0$ and $|\arg z_m|\le\theta<\pi$, the inequality $|z+a|\ge c_\theta(|z|+a)$ for $a\ge0$ with $c_\theta=\cos(\theta/2)$ holds because $|z+a|^2=(|z|+a)^2-2|z|a(1-\cos\arg z)$ and $4|z|a\le(|z|+a)^2$.
\begin{proposition}[Strictly dissipative spectra]\label{prop:dissipative}
Suppose $\lambda_q\le-\gamma_0<0$ for all $q\in\Lab$, the nodes lie in the sector above, and $|b_t|\le\bar b$ on nonzero-coefficient routes. Then $\bar\alpha\le1/(c_\theta z_*)$, $\bar\beta_d\le\bar b/[c_\theta(z_*+(d-1)\gamma_0)]$, and
\begin{equation}\label{eq:kappabound}
\kappa_d\le\frac{R\,2^{f/2}\sqrt L\,\rho\,\bar b}{c_\theta\,\gamma_0}\qquad\text{for all }d.
\end{equation}
Hence \cref{cor:Kuniform} applies whenever the right-hand side is below one.
\end{proposition}
\begin{proof}
A post-merge tuple at degree $d-1$ has $d-1$ labels in $\Lab$, so $\mu'\le-(d-1)\gamma_0$ and $|z_m-\mu'|\ge c_\theta(z_*+(d-1)\gamma_0)$. Finally $(d-1)/(z_*+(d-1)\gamma_0)\le1/\gamma_0$.
\end{proof}
Condition \eqref{eq:kappabound} is a small-amplitude condition of the same character as the condition $R<1$ of~\cite{Liu2021}; it is sufficient but not tight, and in \cref{sec:numerics} we evaluate $\kappa_d$ directly. For periodic problems the mean mode has $\lambda_0=0$, so $\gamma_0=0$ and \cref{prop:dissipative} does not apply. The factor $\sqrt L$ arises from uniform unpreparation of the retired label; in a fixed-amplitude convention it grows under grid refinement, so \cref{cor:Kuniform} is uniform in the degree but not in the grid, and the amplitude threshold below which it applies shrinks as the grid is refined. The next subsection removes this factor.

\subsection{Grid-uniform normalization by weighted unpreparation}\label{sec:gridunif}
The factor $\sqrt L$ in $\Xi_d$ arises because the retired label is projected through $H^{\otimes q_b}$, which weights all labels equally. We replace this projection by the inverse of a preparation $U_{g,m}\ket0=G_m^{-1}\sum_rg_{m,r}\ket r$, controlled on the node register, and let the preceding reciprocal rotation absorb the factor $1/g_{m,r}$. This requires knowing, when the reciprocal at degree $j$ is applied, which label will be retired at the merge of stage $j$. We therefore prepare all route registers $G_2,\dots,G_K$ at the start of the circuit; the label to be retired at stage $j$ is then $X_{a_j+1}$, where $a_j$ is held in $G_j$. The resulting weighted schedule uses four kinds of rotation:
\begin{itemize}[itemsep=1pt]
\item linear branch ($\ell=1$): $h=[\alpha^{\rm lin}_m(z_m-\mu_1)]^{-1}$;
\item input rotation ($\ell\ge2$): $h=[\alpha^w_m(z_m-\mu_\ell)g_{m,r_\ell}]^{-1}$;
\item interior rotation after the merge of stage $d$, degree $d-1\ge2$: $h=b_t(p,r)/[\beta^w_m(z_m-\mu_{d-1})g_{m,r_{d-1}}]$;
\item final rotation after the merge of stage $2$: $h=b_t(p,r)/[\beta^{\rm fin}_m(z_m-\mu_1)]$.
\end{itemize}
Here $r_j$ denotes the label retired at stage $j$.

\begin{theorem}[Grid-uniform normalization]\label{thm:grid}
Assume \cref{as:hom,as:diag,as:route,as:input}, real $\lambda_q=-\nu\omega_q$ with $\nu>0$ and $\omega_q\ge0$, and $|b_t(p,r)|\le C_b\sqrt{\omega_{\sigma_t(p,r)}}$ on nonzero routes. Let every node satisfy $|\arg z_m|<\pi$, and write $c_m=\cos(\arg z_m/2)$ and $Z_m=|z_m|$. Assume $\omega_q\ge c_\omega|q|^2$ for one-dimensional signed labels $q$ (or labels $q\ge1$), and define the dyadic-shell weights
\[
g_{m,0}=(c_mZ_m)^{-1/2},\qquad g_{m,r}=\big[c_m(Z_m+\nu c_\omega4^j)\big]^{-1/2}\quad\text{for }2^j\le|r|<2^{j+1},
\]
and $G_m=\norm{g_m}_2$. Set $\alpha^{\rm lin}_m=1/(c_mZ_m)$, $\alpha^w_m=1/\sqrt{c_mZ_m}$, $\beta^w_m=C_b/\sqrt{c_m\nu}$ and $\beta^{\rm fin}_m=C_b/(2c_m\sqrt{\nu Z_m})$. Then:
\begin{enumerate}[label=(\roman*),itemsep=1pt]
\item every amplitude encoded by the weighted schedule has modulus at most one;
\item acceptance leaves $x_M(T)/\Lambda_w$ in $X_1$, with
\begin{equation}\label{eq:Lambdaw}
\Lambda_w=\sum_m|w_m|\Big[\rho\,\alpha^{\rm lin}_m+\sum_{\ell=2}^K\rho^\ell\alpha^w_m\,(\ell-1)!\,\big(R2^{f/2}G_m\big)^{\ell-1}(\beta^w_m)^{\ell-2}\beta^{\rm fin}_m\Big];
\end{equation}
\item $G_m^2\le c_m^{-1}\big[Z_m^{-1}+4/(\nu c_\omega)\big]$, independently of the cutoff; and
\item $U_{g,m}$ can be prepared, controlled on the node register, with $O(M\log n)$ controlled rotations and $O(\log^2n)$ further gates.
\end{enumerate}
Consequently, for fixed $K$, contour, $\nu$, $C_b$ and $\rho$, the normalization $\Lambda_w$ is bounded uniformly in the grid resolution.
\end{theorem}
\begin{proof}
For $a\ge0$, $|z_m+a|\ge c_m(Z_m+a)$, as shown above. Since all $\lambda_q\le0$, every running sum satisfies $-\mu\ge\nu\omega_q$ for each label $q$ it contains. For $2^j\le|r|<2^{j+1}$ we have $\omega_r\ge c_\omega r^2\ge c_\omega4^j$, so in every case
\begin{equation}\label{eq:gkey}
g_{m,r}^{-2}\le c_m(Z_m+\nu\omega_r).
\end{equation}
This inequality is the only property of the weights used in (i).

\emph{Linear and input rotations.} $|z_m-\mu_1|\ge c_mZ_m$. The input sum $\mu_\ell$ contains $\lambda_{r_\ell}$, so $|z_m-\mu_\ell|\ge c_m(Z_m+\nu\omega_{r_\ell})\ge g_{m,r_\ell}^{-2}$ by \eqref{eq:gkey}, and $|(z_m-\mu_\ell)g_{m,r_\ell}|^{-1}\le g_{m,r_\ell}\le(c_mZ_m)^{-1/2}$.

\emph{Interior rotations.} Let $s$ be the merged label and $r'=r_{d-1}$ the label to be retired next; both lie in the post-merge tuple. If they occupy different positions, $|z_m-\mu_{d-1}|\ge c_m(Z_m+\nu\omega_s+\nu\omega_{r'})\ge c_m[(Z_m+\nu\omega_s)(Z_m+\nu\omega_{r'})]^{1/2}$, since $(A+B)(A+C)\le(A+B+C)^2$ for $A,B,C\ge0$. If they coincide, $|z_m-\mu_{d-1}|\ge c_m(Z_m+\nu\omega_s)$. In both cases, using $g_{m,r'}^{-1}\le[c_m(Z_m+\nu\omega_{r'})]^{1/2}$ from \eqref{eq:gkey},
\[
\frac{|b_t|}{|z_m-\mu_{d-1}|\,g_{m,r'}}\le\frac{C_b\sqrt{\omega_s}}{\sqrt{c_m}\sqrt{Z_m+\nu\omega_s}}\le\frac{C_b}{\sqrt{c_m\nu}} .
\]
\emph{Final rotation.} $|b_t|/|z_m-\lambda_s|\le C_b\sqrt{\omega_s}/[c_m(Z_m+\nu\omega_s)]\le C_b/(2c_m\sqrt{\nu Z_m})$ by the arithmetic--geometric mean inequality. This proves (i).

For (ii), argue as in \cref{lem:merge}: the inverse preparation $U_{g,m}^\dagger$ contributes $g_{m,r}/G_m$ for retired label $r$, cancelling the factor $1/g_{m,r}$ of the preceding rotation, so each stage contributes $1/[(d-1)R2^{f/2}G_m]$ in place of $1/\Xi_d$. Route registers that are prepared but belong to inactive stages are returned to $\ket0$ with amplitude one. Then follow \cref{thm:route2}.

For (iii), shell $j$ contains at most $2^{j+1}$ labels, so $c_mG_m^2\le Z_m^{-1}+\sum_{j\ge0}2^{j+1}/(\nu c_\omega4^j)=Z_m^{-1}+4/(\nu c_\omega)$.

For (iv), encode a label as a sign bit and a magnitude, and prepare it by the Grover--Rudolph method~\cite{GroverRudolph2002}, fixing magnitude bits from the most significant down. Each branch point needs the probability mass below a prefix. If the prefix already contains a $1$, its leading one fixes the shell $j$, every completion lies in that shell, and the mass is the number of completions times $g_{m,j}^2$. Otherwise the mass is a prefix sum over smaller shells. Both are classical numbers indexed by at most $O(\log n)$ cases per node. Once the leading one has been placed, all lower bits are uniform and are prepared by controlled Hadamard gates. This uses one flag recording whether the leading one has occurred, $O(\log n)$ distinct rotation angles per node (multiplexed over the node register), and a reversible conversion from sign--magnitude to two's complement, which costs $O(\log n)$ gates. The Nyquist label $|r|=n/2$ is a single extra branch of the top shell.
\end{proof}
Exact weights $[c_m(Z_m+\nu\omega_r)]^{-1/2}$ would also satisfy (i) and (iii), but their prefix masses have no closed form; the dyadic shells make the preparation polylogarithmic. For the centred Burgers stencil \eqref{eq:burgers}, $\omega_q=(4/h^2)\sin^2(\pi q/n)\ge(4/\pi^2)q^2$ and $|b(p,r)|=|d_s|/2\le\sqrt{\omega_s}/2$, so $c_\omega=4/\pi^2$ and $C_b=1/2$. For the Dirichlet routes of \cref{prop:dirichlet}, $\omega_k\ge(4/\pi^2)k^2$ and $C_b=c/4$; in that orthonormal convention $C_b$ and $\rho$ scale reciprocally with $\sqrt{N+1}$, and $p_{\rm acc}$ is invariant under such rescalings. The weighted schedule does not remove the factor $(\ell-1)!$, so \cref{thm:grid} is uniform in the grid at fixed $K$ but not in $K$; simultaneous uniformity in both remains open. For $K=2$ no interior rotation occurs, so the input reciprocal can absorb a full power of the weight: with $g_{m,r}=[c_m(Z_m+\nu c_\omega4^j)]^{-1}$ the input amplitude is bounded by one by the same argument, and $G_m^2$ is finite uniformly in the cutoff for spatial dimension $d<4$. For $K>2$ and dimension at least two, the half-power weights give a divergent $G_m$ under the present schedule.

\begin{figure}[t]
\centering
\includegraphics[width=0.62\textwidth]{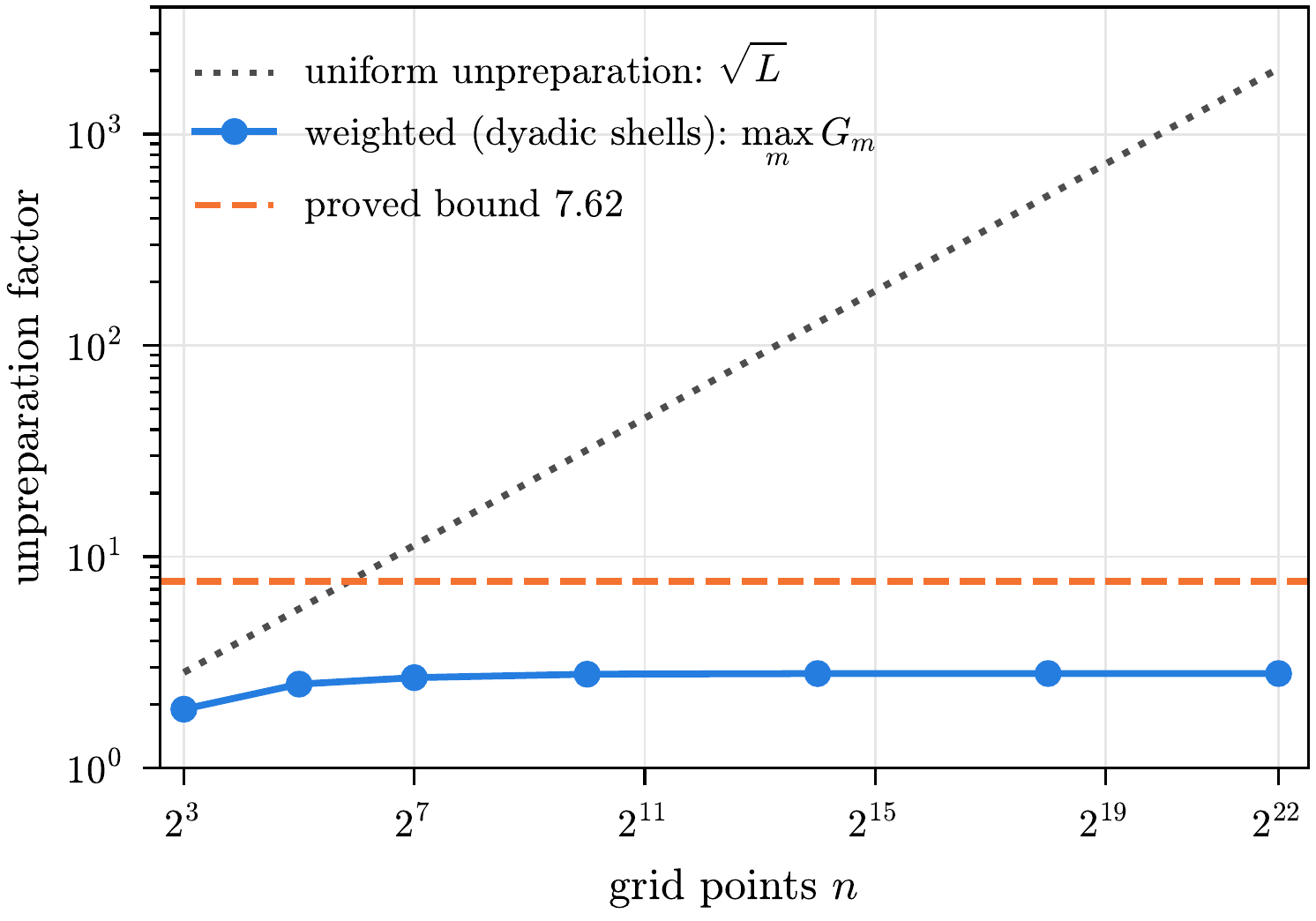}
\caption{The weighted unpreparation factor $\max_mG_m$ for periodic Burgers ($\nu=1/2$, $T=1$, $M=12$) converges to $2.796$, below the bound $7.62$ of \cref{thm:grid}(iii), up to $n=2^{22}$; the uniform factor $\sqrt L$ grows without bound.}
\label{fig:gm}
\end{figure}

We verified \cref{thm:grid} by explicit branch-by-branch emulation, with the dyadic-shell weights, for periodic Burgers dynamics ($\nu=1/2$, $T=1$, $M=12$, $u(0)=0.3+0.2\cos x+0.1\sin2x$). Every encoded amplitude satisfies $|h|\le1+2\times10^{-16}$, and the emulated output equals $x_M/\Lambda_w$ to $6\times10^{-16}$ for $n\in\{4,8,16\}$ and $K\in\{2,3\}$. For this contour, $\max_mG_m$ increases with $n$ to the limit $2.796$, below the bound $7.62$ of (iii) (\cref{fig:gm}). \Cref{tab:grid-uniform} compares the two schedules as the grid is refined; there $\alpha^{\rm lin}_m$ and $\beta^{\rm fin}_m$ are replaced by the exact maxima, which are no larger than the bounds above.

\begin{table}[t]
\centering\small
\caption{Normalization and acceptance under grid refinement for periodic Burgers dynamics, uniform ($\sqrt L$) versus dyadic-shell weighted unpreparation. The weighted normalization is bounded as $n\to\infty$, whereas the uniform one grows like $\sqrt n$; at the smallest grids the uniform schedule can be marginally better. $\epsilon_{\rm quad}=\norm{x_M-x_K}/\norm{x_K}$ and $\epsilon_{\rm Carl}=\norm{x_K-x}/\norm x$ are shown for reference; $\epsilon_{\rm Carl}$ still drifts between $n=8$ and $n=32$ at $K=3$.}
\label{tab:grid-uniform}
\begin{tabular}{@{}rrrrrrrrr@{}}
\toprule
$K$ & $n$ & $\Lambda$ (unif.) & $p_{\rm acc}$ (unif.) & $\Lambda_w$ & $p_{\rm acc}$ (wtd.) & $\max_mG_m$ & $\epsilon_{\rm quad}$ & $\epsilon_{\rm Carl}$\\
\midrule
2 & 8 & 0.792 & 15.7\% & 0.784 & 16.0\% & 1.895 & $7.60\times10^{-6}$ & $1.20\times10^{-2}$\\
2 & 32 & 1.008 & 9.7\% & 0.885 & 12.5\% & 2.491 & $7.81\times10^{-6}$ & $1.56\times10^{-2}$\\
2 & 128 & 1.369 & 5.2\% & 0.908 & 11.9\% & 2.675 & $7.82\times10^{-6}$ & $1.59\times10^{-2}$\\
3 & 8 & 0.845 & 13.7\% & 0.901 & 12.0\% & 1.895 & $8.33\times10^{-6}$ & $1.50\times10^{-3}$\\
3 & 16 & 1.054 & 8.8\% & 1.066 & 8.6\% & 2.265 & $8.28\times10^{-6}$ & $2.56\times10^{-3}$\\
3 & 32 & 1.375 & 5.1\% & 1.170 & 7.1\% & 2.491 & $8.27\times10^{-6}$ & $2.91\times10^{-3}$\\
\bottomrule
\end{tabular}
\end{table}

\subsection{Error budget and end-to-end guarantee}\label{sec:budget}
Let $E_{\rm Carl}=\norm{x_K(T)-x(T)}_2$ and $E_{\rm quad}=\norm{x_M(T)-x_K(T)}_2$, the latter bounded by \cref{thm:certified}. Let the implemented circuit differ from the ideal one by at most $\eta_U\le\sum_j\norm{\tilde U_j-U_j}$ in operator norm, summed over all circuit factors. Since the ideal accepted vector is $x_M/\Lambda$ (\cref{thm:route2}) and projection is a contraction,
\begin{equation}\label{eq:budget}
\norm{v_C-x(T)}_2\le E_{\rm Carl}+E_{\rm quad}+\Lambda\eta_U .
\end{equation}
\begin{theorem}[End-to-end guarantee]\label{thm:e2e}
Assume \cref{as:hom,as:diag,as:route,as:input} and $E_{\rm Carl}+E_{\rm quad}+\Lambda\eta_U\le\epsilon\norm{x(T)}_2$ with $\epsilon<1$. Then an accepted run outputs a state $\ket{\psi_C}$ with $\norm{\ket{\psi_C}-x(T)/\norm{x(T)}_2}_2\le2\epsilon$, and the expected number of attempts satisfies
\begin{equation}\label{eq:attempts}
\frac1{p_{\rm acc}}\le\frac{\Lambda^2}{(1-\epsilon)^2\norm{x(T)}_2^2}\le\frac{W_M^2\bar\alpha^2\rho^2}{(1-c)^2(1-\epsilon)^2\norm{x(T)}_2^2},
\end{equation}
where the second inequality holds under the hypothesis of \cref{cor:Kuniform}. Each attempt uses one call to each of $A_w$ and $A^\dagger_{|w|}$, $K$ controlled calls to $U_x$, $K$ eigenvalue-sum evaluations and their inverses, one input rotation, and, for each $d=2,\dots,K$, one route preparation and unpreparation, one controlled route map with cyclic shift, one stage rotation and $q_b+f$ Hadamard gates.
\end{theorem}
\begin{proof}
By \eqref{eq:budget}, $\norm{v_C-x}_2\le\epsilon\norm x_2$, so $\norm{v_C}_2\ge(1-\epsilon)\norm x_2$. Moreover $\norm{v/\norm v-x/\norm x}\le2\norm{v-x}/\norm x$, and $p_{\rm acc}=\norm{v_C}_2^2/\Lambda^2$. The second inequality follows from \cref{cor:Kuniform}, and the cost count is read off \cref{alg:route2}.
\end{proof}
A lower bound on $\norm{x(T)}_2$ is required separately; for conservative periodic Burgers dynamics, $\norm{x(T)}_2\ge|a_0(0)|$ by conservation of the mean. The same budget applies to the black-box route, with $E_{\rm impl}$ given by \cref{thm:route1} plus $\Lambda_I\eta_U$.

A bound on $E_{\rm Carl}$ that holds with one $K$ for all times, without dissipativity of the lift, is the subject of \cref{sec:certificate}.

\subsection{Rotation synthesis and end-to-end cost}\label{sec:cost}
The rotations are the only components whose angles are not fixed in advance; we compute them coherently with fixed-point arithmetic, using the arithmetic model and the rotation-error lemmas of \cref{app:technical}. The model assumes $\tau$-bit arithmetic for $h$ and its angles, with error $\epsilon_h\le C_h2^{-\tau}$, and doubles every scale (``slack'') so that the angle map is Lipschitz.
\begin{theorem}[Cost per attempt]\label{thm:cost}
Under the arithmetic model, one attempt of \cref{alg:route2} (uniform or weighted schedule) uses
\begin{equation}\label{eq:cost}
C_{\rm try}=O\big(KC_x+K^2C_\lambda(\tau)+KC_{\rm ar}(\tau)+KM\tau+K^2q_b+K\log(KR)\big)
\end{equation}
gates, where $C_x$ is the cost of one controlled call to $U_x$. The implemented circuit satisfies $\eta_U\le K(3C_h+\pi)2^{-\tau}$, apart from the error of $U_x$.
\end{theorem}
\begin{proof}
The terms of \eqref{eq:cost} correspond, in order, to: $K$ controlled input preparations; $O(K)$ eigenvalue sums of at most $K$ terms each, with their inverses; $K$ rotations, each computed and uncomputed; node-data loading for each rotation; $O(K)$ controlled adders, comparators and cyclic slot shifts on $q_b$-qubit words; and uniform or weighted route preparations. For the weighted schedule, each retired-label unpreparation costs $O(M\log n+\log^2n)$ gates by \cref{thm:grid}(iv), which adds $O(K(M\log n+\log^2n))$. For the error, each rotation is block diagonal in its control registers, so its error is the maximum over addresses: by \cref{lem:slack} at most $3\epsilon_h$, plus $\pi2^{-\tau}$ from rounding $\theta$ and $\phi$ to $\tau$ bits. There are $K$ rotation layers per attempt.
\end{proof}

\begin{corollary}[One-dimensional periodic Burgers dynamics]\label{cor:burgers}
Consider \eqref{eq:burgers} with fixed $\nu$ and $T$, and initial data whose Fourier coefficients vanish for $|q|>B$ and whose mean $\bar a=a_0(0)$ is nonzero. Fix $K$ and a contour rule with $|\arg z_m|<\pi$, and use the weighted schedule with slack. Suppose $E_{\rm Carl}+E_{\rm quad}\le\epsilon|\bar a|/3$, and choose $\tau=\lceil\log_2(3K(3C_h+\pi)2^K\Lambda_w/(\epsilon|\bar a|))\rceil$. Then the algorithm outputs a state within $2\epsilon$ of $x(T)/\norm{x(T)}_2$, after an expected number of attempts at most $4^K\Lambda_w^2/((1-\epsilon)^2\bar a^2)$, which is bounded independently of $n$ by \cref{thm:grid}. Each attempt costs $O(KB\log n)$ gates for input preparation~\cite{Gleinig2021} plus $\mathrm{poly}(K,\log n,\tau)+O(KM\tau)$ further gates. The expected total cost is therefore polylogarithmic in $n$ for fixed $K$, $B$, $M$ and $\epsilon$.
\end{corollary}
\begin{proof}
The mean is conserved by \eqref{eq:burgers}, so $\norm{x(T)}_2\ge|\bar a|$. With the slack, $\Lambda\le2^K\Lambda_w$, so the choice of $\tau$ gives $\Lambda\eta_U\le\epsilon|\bar a|/3$ by \cref{thm:cost}. The hypothesis then gives $E_{\rm Carl}+E_{\rm quad}+\Lambda\eta_U\le\epsilon\norm{x(T)}_2$, and \cref{thm:e2e} applies. The initial state has at most $2B+1$ nonzero amplitudes on $q_b=\lceil\log_2n\rceil$ qubits. Eigenvalues and coupling coefficients are evaluated from labels with $O(\log n)$ integer bits.
\end{proof}
The accuracy hypothesis is essential and is not proved here for general data: \cref{prop:carleman} gives a sufficient condition for $E_{\rm Carl}$ that is not grid-uniform, and the explicit second inequality of \cref{thm:certified} grows with resolution for derivative couplings. The dependence on precision is also not polylogarithmic in $1/\epsilon$: $K$ must grow like $\log(1/\epsilon)$, $\Lambda_w$ contains $(K-1)!$, the slack contributes $4^K$ (a smaller slack $1+1/K$ would reduce this to a constant at the price of an $O(\sqrt K)$ Lipschitz constant), and the parabolic rule's weight sum grows with $M$ (\cref{lem:WM}). The corollary concerns state preparation; estimating an observable multiplies the cost by the Hoeffding sample count, and full classical readout would remove any advantage. It does not compare against classical integration of \eqref{eq:burgers}, which costs $\mathrm{poly}(n)$ for the full state but can be far cheaper for band-limited, strongly dissipative data.

\subsection{An unconditional statement at fixed grid}\label{sec:nc-uncond}
\Cref{cor:burgers} treats the grid as a free parameter and is therefore conditional on grid-uniform accuracy. At a fixed grid every hypothesis can be discharged, and the node-coherent route has an unconditional end-to-end complexity of the same kind as \cref{thm:nonres}.
\begin{theorem}[End-to-end complexity of the node-coherent route]\label{thm:nc-e2e}
Assume \cref{as:hom,as:diag,as:route,as:input}, $\operatorname{Re}\lambda_q\le-a<0$ for all $q$, $\norm{x(T)}_2\ge\xi>0$, and $\epsilon\in(0,1)$. Let $K$ be a truncation order with a certified bound $E_{\rm Carl}\le\epsilon\xi/3$, for instance the choice of \cref{thm:nonres} when $R_\Delta<1$, or any $K$ for which the right side of \eqref{eq:timeuniform} has norm at most $\epsilon\xi/3$. Run \cref{alg:route2} on the contour $\Gamma$ of \cref{cor:ff} with the arc-length rule, $M$ nodes chosen by \cref{prop:Mbound} for quadrature error $\epsilon\xi/3$, scales $\alpha_m=1/\delta_m$ and $\beta_{m,d}=\bar b/\delta_m$ with $\delta_m=\dist(z_m,\Omega_K)$, $\Omega_K$ as in \cref{thm:certified}, and $\tau=\lceil\log_2(3K(3C_h+\pi)\Lambda/(\epsilon\xi))\rceil$ bits. Then an accepted run outputs a state within $2\epsilon$ of $x(T)/\norm{x(T)}_2$,
\begin{equation}\label{eq:nc-Lambda}
\Lambda\le\frac{l}{2\pi a}\sum_{\ell=1}^K(\ell-1)!\,\rho\Big(\frac{\rho R\,2^{f/2}\sqrt L\,\bar b}{a}\Big)^{\ell-1},
\end{equation}
and with amplitude amplification the expected cost is $O(\Lambda/\xi)$ attempts, each using
\[
C_{\rm try}=O\big(KC_x+K^2C_\lambda(\tau)+KC_{\rm ar}(\tau)+KC_z(\tau)+C_w+K^2q_b+K\log(KR)\big)
\]
gates. Here $C_z(\tau)$ is the cost of computing $z_m$ and $\delta_m$ from $m$, and $C_w$ the cost of the source preparation $A_w$: $C_w=O(MK)$ for an exact multiplexed preparation, and $\mathrm{polylog}(M)$ when the prefix sums of its squared amplitudes are computable to $\tau$ bits~\cite{GroverRudolph2002}.
\end{theorem}
\begin{proof}
\emph{Admissible scales.} Every reachable running sum and post-merge sum lies in $\Sig\subset\Omega_K$, so $|z_m-\mu|\ge\delta_m$, and $|b_t|\le\bar b$; hence $\alpha_m,\beta_{m,d}$ satisfy \eqref{eq:scales}. Moreover $\delta_m\ge a$: $\Omega_K$ lies in $\{\operatorname{Re}z\le-a\}$ and in the disk of radius $\rho(A_K)$, since every point $j\lambda_q$ is an eigenvalue of $A_K$. \emph{Normalization.} By \eqref{eq:Lambda}, $\Theta_{m,\ell}\le a^{-1}\prod_{d=2}^\ell(d-1)R2^{f/2}\sqrt L\,\bar b/a$, and $W_M\le l/(2\pi)$ by \cref{prop:Mbound}; this gives \eqref{eq:nc-Lambda}. \emph{Errors.} $E_{\rm Carl}\le\epsilon\xi/3$ by hypothesis; $E_{\rm quad}\le\epsilon\xi/3$ by \cref{prop:Mbound}, since $x_M$ is the same object for both routes; and $\Lambda\eta_U\le\Lambda K(3C_h+\pi)2^{-\tau}\le\epsilon\xi/3$ by \cref{thm:cost} and the choice of $\tau$. \Cref{thm:e2e} then gives the output accuracy and $p_{\rm acc}\ge(1-\epsilon)^2\xi^2/\Lambda^2$, and amplitude amplification with this known lower bound needs $O(\Lambda/\xi)$ attempts. \emph{Cost per attempt.} As in \cref{thm:cost}, except for the node data: on $\Gamma$, $z_m=z(lm/M)$ is an elementary function of $m$ (a point on a segment or on an arc), and $\delta_m$ is its distance to an explicit polygon, so both are computed coherently in $C_z(\tau)$ gates in place of a tabulated $O(M\tau)$ load.
\end{proof}
\Cref{thm:nc-e2e} makes no assumption on accuracy: every factor is an explicit function of the data, of $\xi$, and of the bound used for the truncation. Its explicit time dependence is mild. $\Lambda$ does not depend on $T$ or $M$; $T$ enters through $M$, which costs $\lceil\log_2M\rceil$ qubits and $C_w$ gates, through the truncation order when the bound of~\cite{Jennings2025} is used (but not with \cref{prop:timeuniform}), and through $\xi$. The bound \eqref{eq:nc-Lambda} is crude. For the running example with $K=2$, the scales of \cref{thm:nc-e2e} give $\Lambda=34.6$ at $T=1$ and $34.3$ at $T=10$, the same for $M=1024$ and $4096$; node-independent scales $\alpha_m=1/a$ give $537$ and $435$; and \eqref{eq:nc-Lambda} gives $1.1\times10^3$. The price of the time-uniform contour is visible in the acceptance: $p_{\rm acc}=8.9\times10^{-4}$ at $T=1$, against $0.060$ for the 16-node parabolic rule (\cref{tab:compiled}), whose weights grow with $T$. The factors $\sqrt L^{\,K-1}$ and $\bar b$ make \eqref{eq:nc-Lambda} grid-dependent, so \cref{thm:nc-e2e} is a fixed-grid statement; grid-uniform normalization needs the weighted schedule of \cref{thm:grid}, and grid-uniform accuracy remains a hypothesis (\cref{cor:burgers}).

\paragraph{Contour weights.} The parabolic rule's weight sum grows with $M$: by \cref{lem:WM}, $W_M\le\frac{0.791}{T}e^{0.1309M}(1+\sqrt{M/1.5004})$, with observed values $1.96$, $3.86$ and $7.33$ at $M=8,12,16$. Since the contour error falls roughly as $e^{-M}$, $W_M$ grows as a small power of $1/\epsilon_{\rm quad}$ (empirically $\epsilon_{\rm quad}^{-0.16}$). Fixed-geometry contours avoid this: a parabola $z(u)=(\mu_0/T)(1+iu)^2$ with fixed $\mu_0$, refined by decreasing the step in $u$, keeps the right-most node at $\operatorname{Re}z=\mu_0/T$. For periodic Burgers with $n=16$, $K=3$, $\mu_0=1$, the node-coherent $\Lambda$ stays at $1.65$ from $\epsilon_{\rm quad}=1.3\times10^{-4}$ to $3.1\times10^{-9}$, against $1.65$ to $3.29$ for the parabolic rule, at the cost of about twice as many nodes.

\subsection{Using the output, and what the circuit does not do}\label{sec:e2e}
After repeating an attempt until acceptance, the output slot holds a state proportional to $x_M(T)$, which can be used in three ways. The norm $\norm{x_M}=\Lambda\sqrt{p_{\rm acc}}$ is estimated from the acceptance frequency. Spectral observables, such as the energy in a band of modes, are measured directly in the label basis. Grid observables are measured after an inverse quantum Fourier, sine or cosine transform~\cite{Klappenecker2001}. For the periodic case in the $1/n$ convention, $a=n^{-1}\mathrm{DFT}(u)$ is proportional to the unitary DFT of $u$, so the inverse quantum Fourier transform maps the output state to a state proportional to $u(T)$ on the grid. Reconstructing the full classical vector would require $\Omega(n)$ samples and is not the intended use.

Statistical error bounds for observables are given in \cref{app:technical}.

\begin{table}[t]
\centering\small
\caption{Resources per attempt. $C_U$ is the gate cost of one call to $U_A$, $C_{\rm rot}$ that of one address-controlled rotation, $C_x$ that of a controlled $U_x$.}
\label{tab:resources}
\begin{tabular}{@{}P{3.3cm}P{5.6cm}P{5.8cm}@{}}
\toprule
 & Black-box route & Node-coherent route\\
\midrule
qubits & padded lift $+\ a_A+1$ (node LCU) $+\,2$ (QSVT) $+\lceil\log_2M\rceil$ & $\lceil\log_2M\rceil+\lceil\log_2K\rceil+Kq_b+K+\sum_{d=2}^K(\lceil\log_2((d-1)R)\rceil+f)+|W|$\\
oracle calls & $d_Q$ calls to $U_A$; $d_Q+1$ projector rotations & $K$ rotations, $K$ eigenvalue sums, $K-1$ route maps\\
leading gate cost & $d_Q\,(C_U+O(M))$ & \eqref{eq:cost}\\
success amplitude & $\norm{v_I}/(\norm c_1\norm{Y_0})$ & $\norm{x_M}/\Lambda$\\
grid dependence & $d_Q=\Omega(\norm{A_K})$ (\cref{prop:lower}) & $\Lambda_w$ grid-uniform in 1D (\cref{thm:grid})\\
\bottomrule
\end{tabular}
\end{table}
\Cref{tab:resources} summarizes the per-attempt costs. Apart from the rotations and $U_x$, every component of the node-coherent circuit (adders, comparators for flags, cyclic shifts and uniform preparations) has cost polynomial in $(q_b,K,\log M,\log R)$. Its rotation cost depends on how the coherent maps are realized: as a multiplexed rotation over the addressed values $(m,t,s,\mu')$~\cite{Mottonen2004}, it scales with the number of distinct addressed values; with fixed-point reversible arithmetic, it scales polynomially in the working precision (\cref{thm:cost}).

\paragraph{Classical preprocessing and circularity.} A table-based construction could move the entire computation into classical preprocessing. Contour-folded tables, such as $h_{p,r}=b_{p+r}R_M[\lambda_{p+r},\lambda_p+\lambda_r]$ at $K=2$, take $O(MB^2)$ work for bandwidth $B$, after which $x_M$ costs only $O(B^2)$ more; label-indexed node tables storing $1/(z_m-\lambda_p-\lambda_r)$ hold $O(MB^2)$ per-pair data. In both cases the circuit merely loads a classically computable answer. Eigenvalue-sum control uses $O(|\Lab|)$ eigenvalues, the route functions and $M$ nodes, independent of $K$, while classical evaluation of $x_M$ from these data requires summing $\sum_\ell|\Lab|^\ell R^{\ell-1}(\ell-1)!$ histories or solving the lift. This rules out a trivial reduction; it does not establish advantage, since the relevant classical competitor is direct integration of \eqref{eq:ode} at polynomial cost in $n$.

%=====================================================================
\section{Boundary conditions and routed couplings}\label{sec:bc}
%=====================================================================
The node-coherent construction applies whenever \cref{as:diag,as:route} hold. We give the routes explicitly for the standard closures of second-order finite-difference discretizations. All identities in this section were also checked numerically against the transformed operators, agreeing to $10^{-15}$.

\subsection{Periodic problems}
On a periodic grid of $n$ points per direction in $d$ dimensions, the discrete Fourier transform diagonalizes constant-coefficient diffusion, and products of plane waves satisfy $e^{ip\cdot x}e^{ir\cdot x}=e^{i(p+r)\cdot x}$. Quadratic couplings are therefore convolutions: $R=1$, $f=0$, $\sigma(p,r)=p\oplus r$. For the conservative centred Burgers scheme \eqref{eq:burgers} this gives \eqref{eq:burgers-fourier}. In the unitary convention $\tilde a=\sqrt n\,a$, $\tilde b=b/\sqrt n$; relative errors and $p_{\rm acc}$ are invariant under such rescalings, because every degree branch, $\Lambda$ and $\norm{v_C}$ scale by the same factor. For incompressible flow in Fourier coordinates the coupling remains a single convolution route whose coefficient depends on $(p,r)$ and the velocity components, which \cref{as:route} permits.

\subsection{Dirichlet boundaries: Burgers in the sine basis}
Consider \eqref{eq:burgers} on interior nodes $j=1,\dots,N$ with $u_0=u_{N+1}=0$ and $h=\pi/(N+1)$, and use orthonormal DST-I coordinates $a_k=c\sum_ju_j\sin(\theta_kj)$, with $\theta_k=\pi k/(N+1)$ and $c=\sqrt{2/(N+1)}$. Define the reflection $\mathrm{ref}(k)=k$ for $k\le N+1$ and $\mathrm{ref}(k)=2(N+1)-k$ otherwise.
\begin{proposition}[Dirichlet routes]\label{prop:dirichlet}
In these coordinates $\lambda_k=-(4\nu/h^2)\sin^2(\theta_k/2)\le\lambda_1<0$, and $F_2$ satisfies \cref{as:route} with $R=2$, $f=1$, $\Lab=\{1,\dots,N\}$ and $\Lab'=\{0,\dots,N+1\}$:
\begin{equation}\label{eq:dirichlet}
\begin{aligned}
&\text{route A: } \sigma_A=\mathrm{ref}(p+r),\ \ \phi_A=[p+r>N+1],\ \ b_A=-\tfrac{c}{4h}\sin\theta_{\sigma_A},\\
&\text{route B: } \sigma_B=|p-r|,\ \ \phi_B=[p<r],\ \ b_B=+\tfrac{c}{4h}\sin\theta_{\sigma_B}.
\end{aligned}
\end{equation}
The coefficients vanish exactly when $\sigma\in\{0,N+1\}$, and each map $(p,r)\mapsto(\sigma_t,r,\phi_t)$ is injective.
\end{proposition}
\begin{proof}
The DST-I diagonalizes the Dirichlet second difference with the stated eigenvalues. Writing $u_j=c\sum_ka_k\sin(\theta_kj)$, we have $\sin(\theta_pj)\sin(\theta_rj)=\frac12[\cos(\theta_{p-r}j)-\cos(\theta_{p+r}j)]$. At $j=0$ and $j=N+1$ the right-hand side vanishes, consistent with the boundary data, so the identity holds at all stencil points. The central difference satisfies $\cos(\theta(j+1))-\cos(\theta(j-1))=-2\sin\theta\sin(\theta j)$. Hence the advective term equals $\frac{c}{4h}\sum_{p,r}a_pa_r[\sin\theta_{p-r}e_{p-r}-\sin\theta_{p+r}e_{p+r}]$, where $e_k=c\sin(\theta_k\,\cdot)$ is the $k$th orthonormal sine vector. Using $e_{-k}=-e_k$, $\sin\theta_{-k}=-\sin\theta_k$, $e_{2(N+1)-k}=-e_k$ and $\sin\theta_{2(N+1)-k}=-\sin\theta_k$, each product $\sin\theta_k\,e_k$ is invariant under $k\mapsto-k$ and $k\mapsto2(N+1)-k$, which gives \eqref{eq:dirichlet}. Injectivity holds because, given $r$ and the flag, $p=\sigma_A-r$ or $p=2(N+1)-\sigma_A-r$, and $p=r+\sigma_B$ or $p=r-\sigma_B$.
\end{proof}
Since every Dirichlet eigenvalue is strictly negative, \cref{prop:dissipative} applies with $\gamma_0=|\lambda_1|$, so at small amplitude the normalization is uniform in the truncation order; the threshold amplitude shrinks under grid refinement through the factor $\sqrt L$. \Cref{rem:zeromode} does not apply, so the input sum is controlled on $S$. Each merge stage costs a constant factor $R2^{f/2}=2\sqrt2$ in $\Xi_d$ relative to the periodic case.

\subsection{Neumann boundaries: reaction--diffusion in the cosine basis}
For $u_t=Du_{xx}+\varrho_1u+\varrho_2u^2$ with ghost-point Neumann closure on nodes $j=0,\dots,N$, the discrete operator is self-adjoint in the trapezoid-weighted inner product and is diagonalized by orthonormal cosine vectors, with $\lambda_k=-(4D/h^2)\sin^2(\pi k/(2N))+\varrho_1$. The product-to-sum identity for cosines gives two routes, $\sigma_A=\mathrm{ref}_N(p+r)$ (reflection $k\mapsto2N-k$) and $\sigma_B=|p-r|$, each with one flag bit and coefficient $b_A=b_B=\frac{\varrho_2}2c_pc_r/c_\sigma$, where $c_k$ are the cosine normalizations; we verified these to $10^{-15}$. For Fisher--KPP ($\varrho_1>0$) the contour must enclose positive running sums.

\subsection{Mixed boundaries and limits of scope}
Tensor products of the above bases treat mixed periodic, Dirichlet and Neumann directions; route counts multiply and flag widths add. The construction does not directly cover variable coefficients, non-uniform meshes or complex geometries without a fast diagonalizing transform; couplings without a bounded route decomposition (for example, advective Burgers with the Neumann cosine closure, whose transformed coupling has up to five unstructured images per pair in our check); constant forcing, which breaks the degree grading; and time-dependent coefficients, which break \eqref{eq:cauchy}. \Cref{prop:neumann,prop:row} still hold without \cref{as:diag}, and the black-box route of \cref{sec:route1} still applies, but then the diagonal blocks must be inverted by other means.

%% file: part5.tex
%=====================================================================
\section{Numerical verification}\label{sec:numerics}

%=====================================================================
\subsection{Setup and verification protocol}
All computations use Python with NumPy/SciPy, Qiskit~2.6.2 and Qiskit Aer~0.18.4; QSP phases are computed with pyqsp~\cite{Martyn2021} (symmetric-QSP solver~\cite{Dong2021}). Reference nonlinear solutions use the eighth-order Runge--Kutta method DOP853 with relative tolerance $10^{-12}$ on the same semi-discrete system, so all reported errors are errors of the algorithm, not of the spatial discretization. Circuits were verified at three levels: every structured sub-circuit against its defining operator; complete sequences as statevectors against exact values; and gate counts after transpiling to $\{\mathrm{CX},R_z,\sqrt X,X\}$ at optimization level~1. Scripts reproducing every number accompany the manuscript. The experiments are organized by the question they answer: does the circuit compute what the theory says (\cref{sec:q-correct}); how accurate is the output with respect to the nonlinear solution (\cref{sec:q-accuracy}); how does the cost scale under grid refinement (\cref{sec:grid}); how do time and stability enter (\cref{sec:q-time}); and does the method work in a regime that existing theory does not cover (\cref{sec:kdv}). Throughout, the instances are small enough that directly preparing the classically computed output would be far cheaper (any two-qubit state needs one CX gate); these experiments verify correctness and predicted scaling, not performance.

\subsection{Does the circuit compute what the theory says?}\label{sec:q-correct}
\subsubsection{Node-coherent circuits for periodic Burgers}\label{sec:compiled-burgers}
We compiled \cref{alg:route2} with uniform unpreparation for \eqref{eq:burgers} with $n=4$, $\nu=1/2$, $T=1$ and $u_j(0)=0.4+0.3\cos x_j+0.2\sin x_j$, in the $1/n$ Fourier convention, using the parabolic rule with $M=8$ nodes. Here $\lambda_q=-(2\nu/h^2)e_q$ with $e=(0,1,2,1)$, so the eigenvalue-sum register holds the integer $\sum_ie_{q_i}$ exactly in three qubits. The input rotation is controlled by the node and the eigenvalue-sum register; the stage-3 rotation by the node, a copy of the merged label, the post-merge sum register and the degree flag; and the stage-2 rotation by the node, the merged label and the degree flag. No rotation is controlled by a full label tuple. The degree register uses a thermometer code, and the zero-mode padding of \cref{rem:zeromode} applies. The multiplexed rotations are realized as exact uniformly controlled $R_y,R_z,R_y$ sequences; the adders, eigenvalue-sum maps and cyclic shift are small permutation unitaries synthesized generically, so their counts are not optimized arithmetic. We simulated the full circuit as a dense statevector and re-simulated the transpiled circuit.

\begin{table}[t]
\centering\small
\caption{Compiled node-coherent circuits for $n=4$ periodic Burgers dynamics ($M=8$, uniform unpreparation). ``Check'' is $\norm{\Lambda\cdot\mathrm{acc}-x_M}_2/\norm{x_M}_2$ for the transpiled circuit, where acc is the accepted amplitude vector.}
\label{tab:compiled-burgers}
\begin{tabular}{@{}rrrrrrrrr@{}}
\toprule
$K$ & qubits & depth & CX & $R_z$ & $\Lambda$ & $p_{\rm acc}$ & check & $\epsilon_{\rm lift}$ / $\epsilon_{\rm nl}$\\
\midrule
2 & 13 & 5{,}389 & 1{,}483 & 4{,}469 & 0.7642 & 32.64\% & $3.7\times10^{-14}$ & $5.2\times10^{-4}$ / $1.26\times10^{-2}$\\
3 & 20 & 18{,}250 & 5{,}685 & 14{,}728 & 0.8203 & 28.05\% & $2.2\times10^{-13}$ & $6.0\times10^{-4}$ / $1.44\times10^{-3}$\\
\bottomrule
\end{tabular}
\end{table}
The value of $\Lambda$ in \cref{tab:compiled-burgers} is the normalization realized by the compiled circuit: the measured acceptance satisfies $\norm{x_M}=\Lambda\sqrt{p_{\rm acc}}$ to within $3\times10^{-5}$ in both rows. The scales used in compilation satisfy \eqref{eq:scales} with a small slack; the minimal admissible scales (equality in \eqref{eq:scales}, maxima over reachable sums and nonzero-coefficient merges) give $\Lambda=0.7639$ and $0.8090$, i.e.\ $p_{\rm acc}=32.67\%$ and $28.84\%$, within $1.4\%$ of the compiled values. The accepted amplitudes reproduce $x_M(T)/\Lambda$ to $10^{-13}$ (\cref{tab:compiled-burgers}), which confirms \cref{thm:route2} at gate level, including the coherent sums over nodes, source degrees and merge histories. $\epsilon_{\rm lift}$ is set by the eight-node contour. $\epsilon_{\rm nl}$ falls by a factor of $8.8$ from $K=2$ to $K=3$, tracking the Carleman truncation error ($1.27\times10^{-2}$ and $1.08\times10^{-3}$), at $4.5$ times the CX cost per accepted output.

\subsubsection{Both constructions on the running example}\label{sec:compiled}
To compare the two constructions directly we compile both on the running example of \cref{ex:lift}, the damped Model~3 of~\cite{LiAn2026}: $F_1=\mathrm{diag}(-0.05-i,-2)$, $F_2=0.5\begin{psmallmatrix}0&1&0&0\\1&0&0&-0.5\end{psmallmatrix}$, $x_0=(1,0.3)$, $T=1$, $K=2$ (\cref{ex:lift}). Its coupling satisfies \cref{as:route} with one route: $\sigma(0,0)=1$, $\sigma(1,0)=0$ (coefficient $0$), $\sigma(0,1)=0$, $\sigma(1,1)=1$. The lift is non-dissipative from $K=4$ on: $\varsigma_K=-\lambda_{\max}((A_K+A_K^\dagger)/2)=+0.0192,+0.0077,-0.0214$ for $K=2,3,4$. Sub-circuit checks: $\norm{\alpha_A\bra0U_A\ket0-\Apad}_{\max}=8.0\times10^{-15}$, the node blocks of $\mathrm{SEL}$ agree to $3.5\times10^{-15}$, the projector rotation to $1.4\times10^{-15}$, and the valid block of $\Apad$ equals $A_2$ exactly.

\begin{table}[t]
\centering\small
\caption{Both constructions compiled on the damped Model~3 ($K=2$, $T=1$, parabolic rule). ``Check'' compares the accepted amplitudes with the exact value: $x_M/\Lambda$ for the node-coherent route, the exact polynomial output for the black-box route. ``Poly.\ err.''\ is $\norm{\Lambda_I\cdot\mathrm{acc}-x_M}/\norm{x_M}$. Black-box CX counts are $d_Q\cdot\mathrm{CX}(\mathrm{SEL})+(d_Q+1)\cdot\mathrm{CX}(\text{proj.})$ and exclude the cheap node and input preparations.}
\label{tab:compiled}
\begin{tabular}{@{}llrrrrrrr@{}}
\toprule
Route & $M$ & qubits & $d_Q$ & CX/attempt & $p_{\rm acc}$ & CX/accepted & check & poly.\ err.\\
\midrule
node-coherent & 8 & 8 & -- & 415 & 0.106 & $3.9\times10^3$ & $1.1\times10^{-15}$ & -- \\
node-coherent & 16 & 9 & -- & 829 & 0.0602 & $1.4\times10^4$ & $6.5\times10^{-16}$ & -- \\
black-box & 8 & 13 & 395 & $5.4\times10^5$ & $1.95\times10^{-3}$ & $2.8\times10^8$ & $1.7\times10^{-13}$ & $1.0\times10^{-5}$\\
black-box & 16 & 14 & 107 & $1.5\times10^5$ & $2.97\times10^{-3}$ & $5.0\times10^7$ & $3.6\times10^{-14}$ & $2.5\times10^{-5}$\\
\bottomrule
\end{tabular}
\end{table}
Per call, $U_A$ costs 158 CX, $\mathrm{SEL}$ (which contains a controlled $U_A$) 1302--1334 CX, and a projector rotation 68 CX. The black-box degree is set by the worst node: at $M=8$ one node lies at relative distance $\sigma_{\min}(X_m)=0.056$, forcing $\delta=0.053$ and $d_Q=395$; at $M=16$ the nodes are farther from the spectrum and $d_Q=107$. The node-coherent circuit needs $7.1\times10^4$ ($M=8$) and $3.7\times10^3$ ($M=16$) times fewer CX gates per accepted output. The controlled $U_A$ is synthesized generically, so the black-box counts are not optimized; the comparison of query counts ($d_Q$ calls to $U_A$ against a single pass) does not depend on this. Since $\Sig$ has imaginary parts (\cref{fig:contours}), the parabolic rule is accurate only at $M=16$: the contour error is $0.137$ at $M=8$ and $6.9\times10^{-4}$ at $M=16$, so the $M=8$ circuits verify the circuit identities only. At $M=16$ the Carleman error at $K=2$ is $6.8\times10^{-2}$; it falls to $4.5\times10^{-3}$ at $K=4$.

\subsection{How accurate is the output?}\label{sec:q-accuracy}
\subsubsection{Periodic Burgers against the nonlinear solution}\label{sec:benchmark}
We first compare the algorithm's output with an accurate solution of the nonlinear problem: the periodic Burgers scheme \eqref{eq:burgers} with $n=16$, $\nu=0.2$, $T=1$ and $u(x,0)=0.2+A\sin x$ with $A=0.5$, using the parabolic contour with $M=16$ nodes. The algorithm's output is the accepted vector $\Lambda\cdot\mathrm{acc}=x_M(T)$. By \cref{thm:route2} this equals the contour-rule evaluation of the lift, as confirmed at gate level in \cref{sec:q-correct}; here we compute it from the lift directly, which makes $n=16$ and $K=4$ (a lift of dimension $69{,}904$) tractable.

\begin{figure}[t]
\centering
\includegraphics[width=\textwidth]{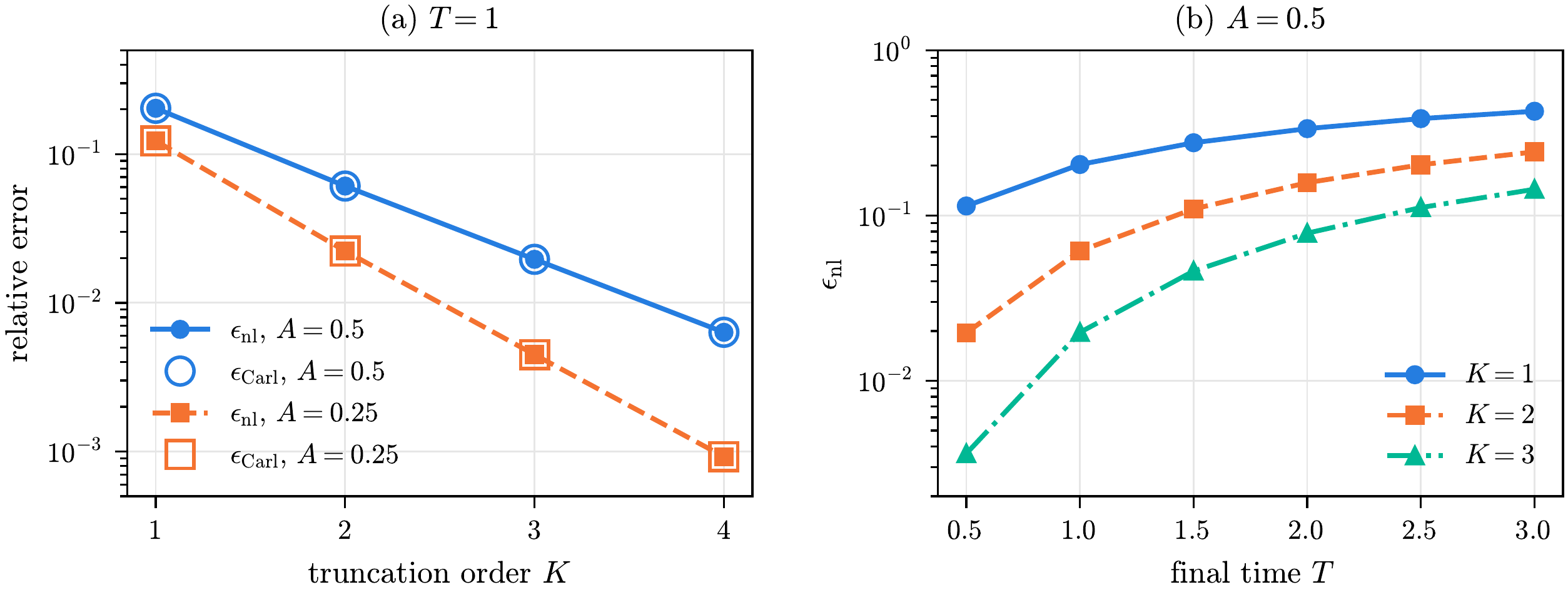}
\caption{Periodic Burgers benchmark ($n=16$, $\nu=0.2$, $u(x,0)=0.2+A\sin x$, $M=16$). (a) Relative error with respect to the nonlinear solution, $\epsilon_{\rm nl}$ (filled), and the Carleman truncation error $\epsilon_{\rm Carl}$ (open), against $K$ at $T=1$; the two coincide because the contour error is below $10^{-6}$, so the remaining error is truncation. (b) $\epsilon_{\rm nl}$ against final time for $K=1,2,3$ ($A=0.5$): the Carleman approximation degrades with time, as expected for a fixed truncation order.}
\label{fig:burgers}
\end{figure}

The relative $\ell^2$ errors for $K=1,\dots,4$ are $20.3\%$, $6.10\%$, $1.96\%$ and $0.633\%$ (\cref{fig:burgers}a). The algorithm reproduces the steepening and phase shift that the linearized problem ($K=1$) misses. The error falls geometrically with $K$, by a factor of about $3.2$ per order at $A=0.5$ and about $5$ at $A=0.25$, consistent with a smaller effective nonlinearity at smaller amplitude. \Cref{fig:burgers}b shows the expected limitation: at fixed $K$ the error grows with $T$, reaching $14\%$ at $K=3$ and $T=3$, so longer times require larger $K$. At $K=2$ the contour error decreases roughly as $e^{-M}$, and \cref{thm:certified}, evaluated rigorously with a grid maximum and an interpolation remainder, gives a valid certificate exceeding the observed error by a factor between $8$ and $19$. For the four-point periodic Burgers lift of \cref{sec:compiled-burgers} at $K=2,3,4$ and parabolic contours with $M=8,12,16$ nodes, the certified bound held in all nine cases and exceeded the observed error by factors between $5.6$ and $152$.

\subsubsection{Dirichlet Burgers: accuracy and normalization at operator level}
For the Dirichlet scheme of \cref{prop:dirichlet} we take $N=6$ interior nodes ($q_b=3$, $L=8$, $\Lab'=\{0,\dots,7\}$), $\nu=0.3$, $h=\pi/7$, $T=1$ and $u_j(0)=A[0.6\sin x_j+0.25\sin2x_j]$, with the $M=12$ parabolic contour ($W_{12}=3.862$). At operator level we verified that the routes \eqref{eq:dirichlet} reproduce the transformed $F_2$ to $5\times10^{-16}$; that the explicit stage map with route selection, flag projection and retired-slot projection equals $B_{d-1}/\Xi_d$ for $d=2,3,4$ to $7\times10^{-17}$ (\cref{lem:merge} with $R=2$, $f=1$); and the resulting normalization and acceptance (\cref{tab:dirichlet}). Here $\alpha_m$ and $\beta_{m,d}$ are obtained by maximizing over all reachable tuples; the analytic sector bounds of \cref{prop:dissipative} also give valid, if looser, scales without enumeration. These are exact-arithmetic emulations of the block-encoded maps, not compiled circuits.

\begin{table}[t]
\centering\small
\caption{Operator-level verification for Dirichlet Burgers ($N=6$, $M=12$). $\epsilon_{\rm Carl}=\norm{x_K-x}_2/\norm x_2$; $\max_d\kappa_d$ is computed directly from \eqref{eq:kappa}.}
\label{tab:dirichlet}
\begin{tabular}{@{}rrrrrrrrr@{}}
\toprule
$A$ & $\rho$ & $K$ & $\Lambda$ & $p_{\rm acc}$ & $\epsilon_{\rm lift}$ & $\epsilon_{\rm nl}$ & $\epsilon_{\rm Carl}$ & $\max_d\kappa_d$\\
\midrule
0.25 & 0.304 & 2 & 0.6356 & 11.43\% & $5.1\times10^{-6}$ & $2.80\times10^{-3}$ & $2.80\times10^{-3}$ & 0.209\\
 & & 3 & 0.6752 & 10.10\% & $5.1\times10^{-6}$ & $1.73\times10^{-4}$ & $1.75\times10^{-4}$ & 0.378\\
 & & 4 & 0.6955 & 9.51\% & $5.0\times10^{-6}$ & $1.21\times10^{-5}$ & $1.04\times10^{-5}$ & 0.518\\
1.00 & 1.216 & 2 & 3.8216 & 5.52\% & $5.3\times10^{-6}$ & $4.40\times10^{-2}$ & $4.40\times10^{-2}$ & 0.836\\
 & & 3 & 6.3507 & 1.91\% & $4.5\times10^{-6}$ & $1.10\times10^{-2}$ & $1.11\times10^{-2}$ & 1.513\\
 & & 4 & 11.540 & 0.58\% & $4.4\times10^{-6}$ & $2.62\times10^{-3}$ & $2.62\times10^{-3}$ & 2.072\\
\bottomrule
\end{tabular}
\end{table}
\Cref{tab:dirichlet} shows both regimes of \cref{cor:Kuniform}. At $A=0.25$ every $\kappa_d<1$, so $\Lambda$ changes by less than $10\%$ from $K=2$ to $K=4$ and $p_{\rm acc}$ stays near $10\%$, while $\epsilon_{\rm nl}$ falls by more than two orders of magnitude. At $A=1$, $\kappa_d$ exceeds one, so $\Lambda$ grows rapidly and acceptance falls from $5.5\%$ to $0.58\%$; the relative errors are $17.5\%$, $4.40\%$, $1.10\%$ and $0.262\%$ for $K=1,\dots,4$. The floor $\epsilon_{\rm lift}\approx5\times10^{-6}$ is set by the 12-node contour.

\subsection{How does the cost scale under grid refinement?}\label{sec:grid}
\begin{figure}[t]
\centering
\includegraphics[width=0.62\textwidth]{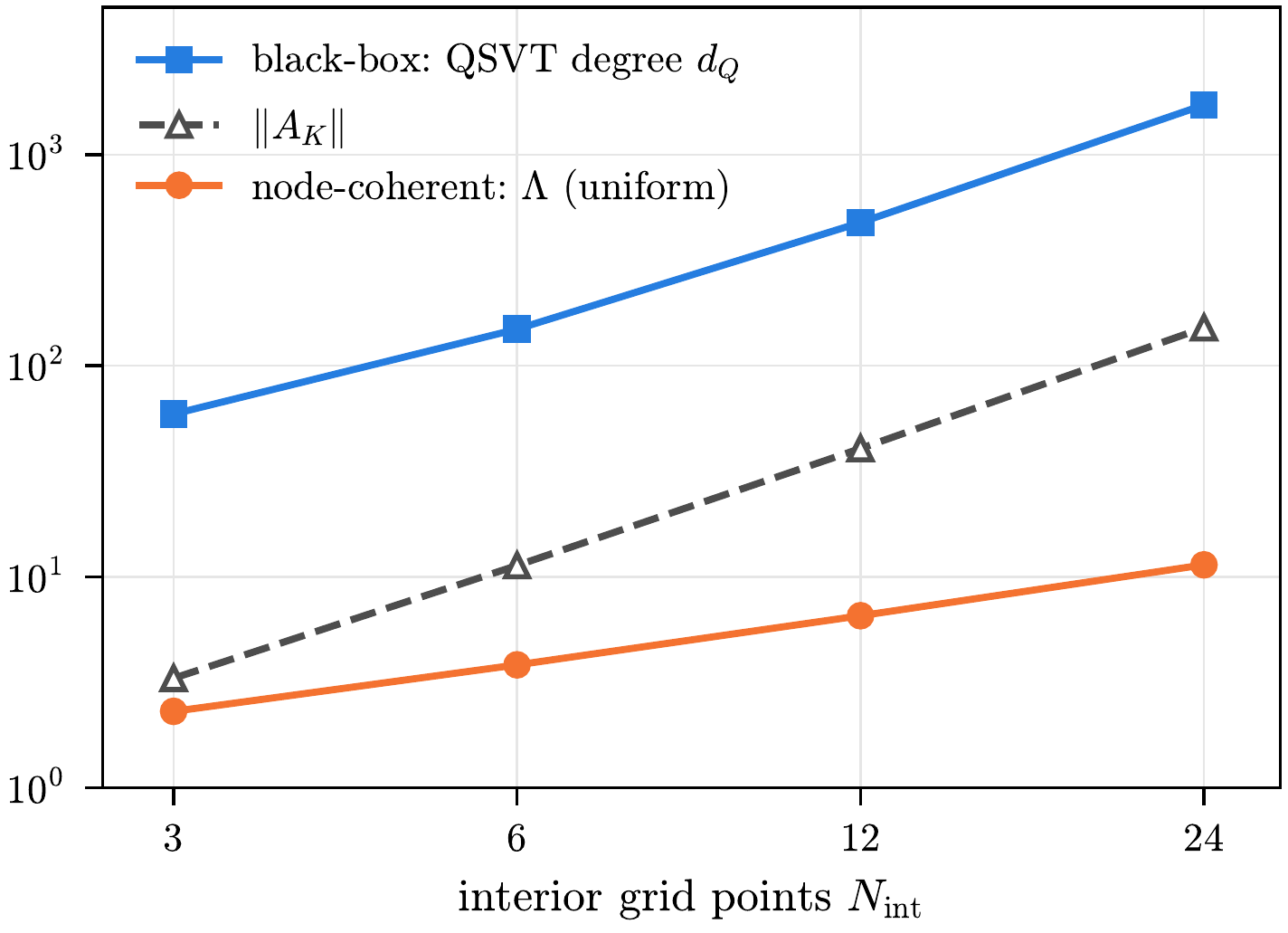}
\caption{Grid refinement (\cref{tab:grid}). The black-box QSVT degree tracks $\norm{A_K}\propto N_{\rm int}^2$, as \cref{prop:lower} predicts; the node-coherent normalization with uniform unpreparation grows only like $\sqrt L$, and with weighted unpreparation it is bounded (\cref{thm:grid,fig:gm}).}
\label{fig:grid}
\end{figure}

For the same Dirichlet problem at $A=1$, $K=2$, $M=12$, we compare the two constructions as the number of interior points $N_{\rm int}$ grows (\cref{tab:grid,fig:grid}). For the black-box route we use the most favourable block-encoding normalization $\alpha_A=\norm{A_K}$ and our odd $1/x$ polynomial with relative accuracy about $10^{-4}$. The QSVT degree grows by a factor $2.5$--$3.6$ per doubling, close to the $n^2$ growth of $\norm{A_K}$ predicted by \cref{prop:lower}, while $\norm c_1$ stays near $5$. The node-coherent route has no degree; its $\Lambda$ with uniform unpreparation grows by about $1.7$ per doubling, because of the $\sqrt L$ factor that \cref{thm:grid} removes.

\begin{table}[t]
\centering\small
\caption{Grid refinement, Dirichlet Burgers, $K=2$, $M=12$.}
\label{tab:grid}
\begin{tabular}{@{}rrrrrrrr@{}}
\toprule
$N_{\rm int}$ & $\norm{A_K}$ & $\delta$ & $d_Q$ & $\norm c_1$ & $p_{\rm acc}$ (black-box) & $\Lambda$ (node-coh., unif.) & $p_{\rm acc}$ (node-coh.)\\
\midrule
3 & 3.3 & 0.363 & 59 & 4.9 & $1.27\times10^{-2}$ & 2.30 & $8.9\times10^{-2}$\\
6 & 11.3 & 0.141 & 149 & 5.1 & $8.6\times10^{-3}$ & 3.82 & $5.5\times10^{-2}$\\
12 & 40.5 & 0.0435 & 477 & 5.2 & $5.4\times10^{-3}$ & 6.53 & $3.5\times10^{-2}$\\
24 & 151.4 & 0.0120 & 1721 & 5.2 & $3.2\times10^{-3}$ & 11.38 & $2.2\times10^{-2}$\\
\bottomrule
\end{tabular}
\end{table}

\subsection{How do time and stability enter?}\label{sec:q-time}
\subsubsection{Stability without dissipativity, and the time dependence}\label{sec:ff}
For Model~3 with damping $\eta$, $F_1=\mathrm{diag}(-\eta-i,-2)$, we scanned $(\eta,f_2)$ at $K=6$. The lift is non-dissipative but strictly stable for, for example, $(\eta,f_2)=(0.02,0.3)$, $(0.05,0.5)$ and $(0.1,1.0)$, with $\varsigma_6=-0.032,-0.098,-0.640$. In these cases \cref{cor:ff} applies and dissipative fast-forwarding does not. At $(\eta,f_2)=(0.2,0.5)$ the lift is dissipative and the contour route offers no new regime. For all of these instances $R_\Delta>1$ (for example $R_\Delta=5.3$ at $(0.05,0.5)$), so \cref{thm:nonres} does not cover them and the truncation error is verified numerically only. Where it does apply, we checked the truncation bound of~\cite[Thm.~5.9]{Jennings2025} for $f_2\in\{0.05,0.08,0.1,0.2,0.5\}$, $T\in\{1,3,10\}$ and $K\in\{2,3,4\}$: it held in all 45 cases and exceeded the true error by factors between $10^2$ and $2\times10^6$.

\begin{table}[t]
\centering\small
\caption{Time dependence for Model~3 with $\eta=0.05$, $f_2=0.5$, $K=4$, on the contour of \cref{cor:ff} ($a=0.05$). $L(T)=\frac1{2\pi}\oint|e^{zT}|\norm{(zI-A_K)^{-1}}|dz|$; ``proxy'' is the leading factor $B\gamma^2(\alpha+R)l/\norm{f(A)\psi}$ of~\cite[Thm.~8]{JiangAn2026}.}
\label{tab:time}
\begin{tabular}{@{}rrrrr@{}}
\toprule
$T$ & $L(T)$ & $\norm{x_K(T)}$ & Carleman error & proxy\\
\midrule
1 & 3.897 & 1.082 & $4.5\times10^{-3}$ & $3.3\times10^5$\\
3 & 3.856 & 0.907 & $9.6\times10^{-3}$ & $4.3\times10^5$\\
10 & 3.842 & 0.661 & $3.1\times10^{-3}$ & $8.0\times10^5$\\
30 & 3.838 & 0.241 & $5.3\times10^{-3}$ & $2.7\times10^6$\\
100 & 3.836 & $7.3\times10^{-3}$ & $4.9\times10^{-3}$ & $9.3\times10^7$\\
\bottomrule
\end{tabular}
\end{table}
\Cref{tab:time} confirms the time-independence argument: $L(T)$ does not grow with $T$, and the Carleman error stays at the $10^{-3}$ level up to $T=100$. On this contour the sup of the resolvent norm is $21.3$ ($K=4$) and $23.6$ ($K=6$), close to the normal-matrix value $1/a=20$, while the bound $\kappa_S/a$ of~\cite{JiangAn2026} gives $37.6$ and $59.4$. The overall cost nevertheless grows by about $290$ from $T=1$ to $100$, because $\norm{x(T)}$ decays like $e^{-\eta T}$; this is the output-norm limitation shared by all postselected methods. The arc-length rule converges only algebraically ($3.6\times10^{-4}$ at $M=4096$, $T=3$), and the required $M$ grows with $T$; $M$ enters the cost only through $\log M$ qubits and the node preparation.

\subsubsection{The resolvent bound}\label{sec:resbound}
\begin{table}[t]
\centering\small
\caption{\Cref{thm:resolvent} against the true $\sup_{z\in\Gamma}\norm{(zI-A_K)^{-1}}$. Model~2 uses the bounded contour with right edge $a=1/T$, $T=3$; Model~3 uses the contour of \cref{tab:time}. $\kappa_S$ is the numerically computed eigenvector condition number.}
\label{tab:resbound}
\begin{tabular}{@{}lrrrrr@{}}
\toprule
Model & $K$ & actual & \cref{thm:resolvent} & ratio & $\kappa_S$\\
\midrule
Model 2 (resonant) & 2 & 3.78 & 10.1 & 2.7 & 2.5\\
 & 4 & 9.59 & 534 & 56 & $6.6\times10^{15}$\\
 & 6 & 29.6 & $9.6\times10^4$ & $3.3\times10^3$ & $1.4\times10^{31}$\\
Model 3, $\eta=0.05$, $f_2=0.5$ & 2 & 20.5 & 22.8 & 1.11 & 1.3\\
 & 4 & 19.9 & 22.9 & 1.15 & 1.9\\
 & 6 & 20.0 & 23.7 & 1.18 & 3.0\\
\bottomrule
\end{tabular}
\end{table}
For the non-resonant model the bound is nearly tight. For the resonant model it remains finite but loose, growing exponentially in $K$, while the true resolvent norm grows by a factor $1.5$--$1.8$ per order and the eigenvector-based bound is effectively infinite.

\subsection{Does the method work beyond existing convergence theory?}\label{sec:kdv}
\begin{figure}[t]
\centering
\includegraphics[width=0.72\textwidth]{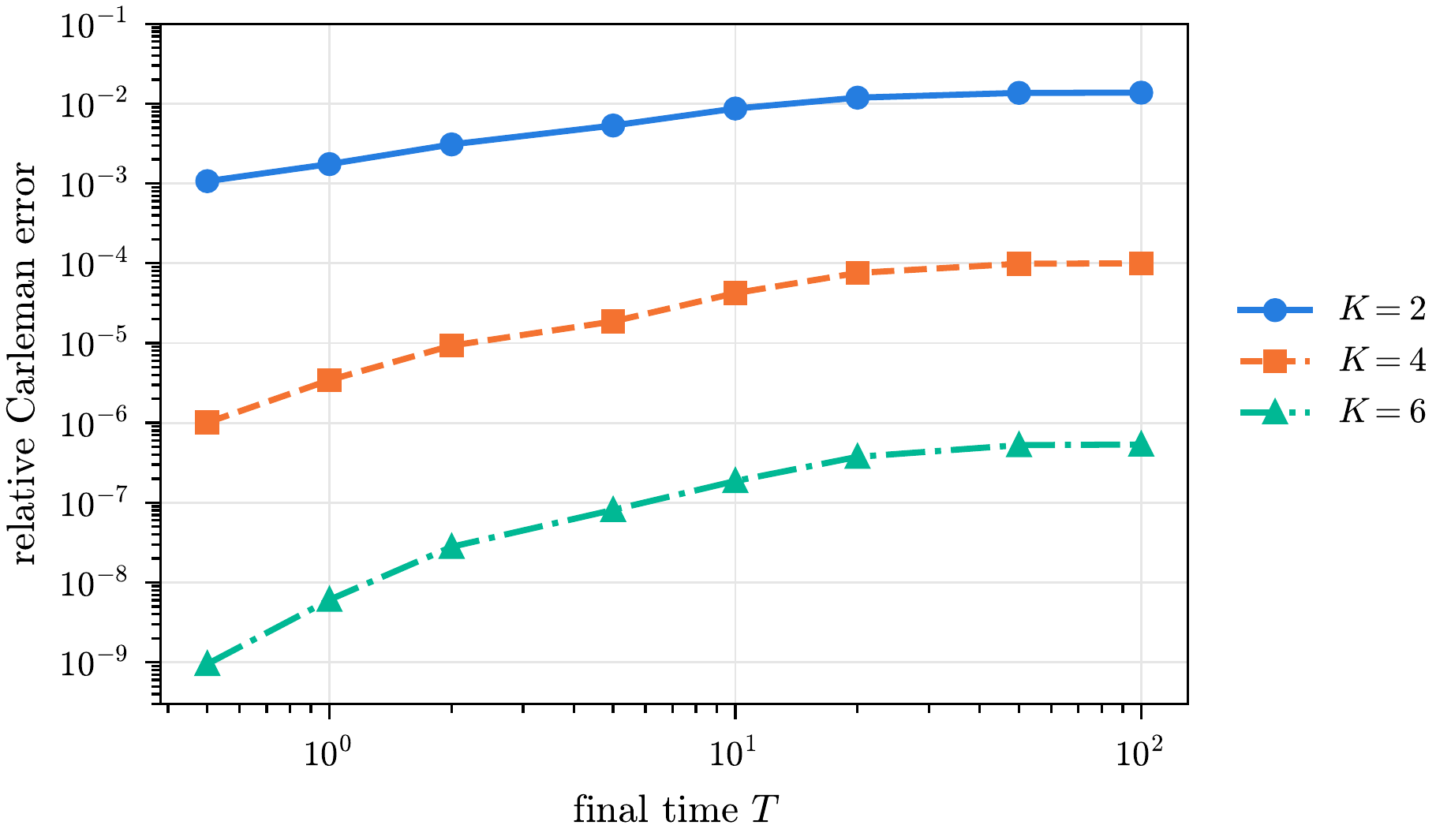}
\caption{Damped KdV ($\nu=0.05$, $c_3=0.3$, $A=0.1$, $m=8$): relative Carleman error against final time. The error saturates instead of growing, although neither the dissipative nor the non-resonant convergence condition holds.}
\label{fig:kdv}
\end{figure}

For the weakly damped Korteweg--de Vries equation $u_t+uu_x+c_3u_{xxx}=\nu u_{xx}$ on $[0,2\pi)$ with zero-mean data $u_0=A(\cos x+0.5\sin2x)$, a Fourier--Galerkin truncation to $|k|\le m$ gives $\lambda_k=-\nu k^2+ic_3k^3$. Real data pair $k$ with $-k$, and $\lambda_k+\lambda_{-k}=-2\nu k^2$, so the non-resonance gap equals $\nu$ and the non-resonant convergence condition of~\cite{Jennings2025,LiAn2026} is not met. For $\nu=0.05$, $c_3=0.3$, $A=0.1$ the dissipativity number of~\cite{LiAn2026} is $R=5.5$, $16.7$ and $49.0$ for $m=4,8,16$, so dissipative convergence theory does not apply either. Numerically the Carleman error is nevertheless uniform in time and in $m$ (\cref{fig:kdv}): at $K=4$ it saturates at $1.0\times10^{-4}$ and at $K=6$ at $5.4\times10^{-7}$; the values for $m=8$ and $m=16$ agree to two digits, and those for $m=4$ to within $12\%$. The node-coherent normalization at $K=2$ on the contour of \cref{cor:ff} is independent of $T$ ($1.54,1.49,1.49$ for $T=1,5,20$ at $m=4$; $7.53$ at $m=16$ for all three) and grows only about linearly in $m$, while the spectral radius grows like $m^3$. We regard this as evidence for, not a proof of, a regime in which a contour algorithm is efficient and no existing convergence theorem applies.

\input{part_cert_num}
%=====================================================================
\section{Discussion and open problems}\label{sec:discussion}
%=====================================================================
The degree grading of an unforced Carleman lift makes its resolvent terminate exactly. Its spectrum is the set of running eigenvalue sums, its norm is controlled by a small matrix of block norms that remains finite at resonances, and, when the linear part is diagonal, its physical block row is a finite sum over merge histories with stage-local reciprocals. From this structure we obtain divided-difference formulas and a certified contour-error bound for the non-normal lift; a rigorous analysis of the black-box contour route sketched in~\cite{LiAn2026}, including its regime without explicit time dependence and a degree lower bound that grows with the grid; and a node-coherent algorithm that applies the contour rule stage by stage while interference performs the sums over histories and nodes, with normalization bounds that make the acceptance independent of the truncation order (under stage-wise dissipation) or of the grid (with weighted unpreparation, in one dimension). For the truncation, the same structure gives a certificate valid for all times: Carleman truncation is the amplitude Taylor polynomial, the Bromwich integral of the terminating resolvent bounds every coefficient uniformly in time, and Poincar\'e linearization bounds the radius of convergence.

\paragraph{Standing relative to existing results.} The established algorithms of~\cite{Liu2021,Krovi2023,Costa2025,LiAn2026} are stronger in one respect: each proves, in a single theorem, convergence of the truncation under its hypotheses together with an end-to-end query complexity, and~\cite{Liu2021} also proves a worst-case lower bound when the nonlinearity is too strong. For the black-box route, \cref{thm:nonres} is such a theorem: it combines the non-resonant truncation bound of~\cite{Jennings2025} with explicit resolvent, quadrature and QSVT bounds into an unconditional end-to-end complexity, and in that sense completes the analysis of the contour approach that~\cite{LiAn2026} left open, within the regime $R_\Delta<1$. For the node-coherent route, \cref{thm:nc-e2e} is the corresponding unconditional statement at a fixed grid, with the truncation certified by~\cite{Jennings2025} or by \cref{cor:certificate}. Our grid-dependent statement, \cref{cor:burgers}, still takes Carleman and contour accuracy as a hypothesis, because none of the available bounds is uniform in the grid for advective couplings, a limitation shared by the convergence conditions of the works above. Our results are stronger in three respects: the coefficient access is constructed rather than assumed, the normalization is grid-uniform in one dimension, and the circuits are compiled and verified. We regard this work as a structural and constructive contribution to the contour route, with complexity guarantees comparable in kind to the established methods: complete for both routes at a fixed grid whenever a truncation bound is available, and conditional on grid-uniform accuracy under refinement; it is not a claim of improved asymptotic complexity. The individual ingredients (a nilpotent Neumann series, divided differences, the Hermite--Genocchi formula, Volterra-kernel path sums, QSVT and uniformly controlled rotations) are standard; the contribution is their combination into a rigorous treatment of the contour route for Carleman lifts, a contour implementation that avoids inverting the lift, and the normalization analysis that controls its acceptance.

\paragraph{Where an advantage might be sought.} We make no claim of advantage, but our analysis suggests where one might be found. Direct classical integration costs roughly $\mathrm{poly}(n)\,T/\Delta t$, whereas the contour route has no explicit $T$ dependence, and the node-coherent route is insensitive to stiffness. A separation would require, at the same time, many active modes; horizons long compared with the oscillation periods; weak damping, so that the acceptance probability $\norm{x_M(T)}_2^2/\Lambda^2$ does not collapse, which is the non-dissipative regime treated here; a small certified $K$; efficient state preparation with only a few observables read out; and no classical shortcut that exploits the same structure. Weak damping, however, tends to shrink $r_\star$ and to increase $\Lambda$. Whether a physically relevant system satisfies all of these at once remains open.

\paragraph{Limitations and open problems.}
\begin{enumerate}[label=(\arabic*),itemsep=1pt]
\item \emph{Accuracy hypotheses.} \Cref{cor:burgers} assumes Carleman and contour accuracy uniformly in the grid. We observe both numerically (\cref{tab:grid-uniform}), but the available proofs are not grid-uniform for derivative couplings.
\item \emph{Over-resolution versus advantage.} \Cref{cor:burgers} keeps the physics fixed and refines the grid. A quantum advantage would require the number of active degrees of freedom to grow, for example with Reynolds number, and in that regime Carleman convergence and the dissipation conditions of \cref{sec:norm} become restrictive.
\item \emph{Small output norm and long times.} For zero-mean data the solution of a dissipative system decays, $p_{\rm acc}$ decays with it, and amplitude amplification only partly compensates; this is the standard limitation of postselected Carleman methods.
\item \emph{Precision.} The dependence on $1/\epsilon$ is polynomial rather than logarithmic (\cref{sec:norm}); fixed-geometry contours remove the growth of the contour weights but not the factorial in $K$.
\item \emph{Higher spatial dimension.} For $K>2$, \cref{thm:grid} gives grid-uniform normalization only in one dimension; two- and three-dimensional problems such as incompressible Navier--Stokes flow, which need $K\ge3$, require a different weighting schedule, as do the complex spectra of dispersive problems (\cref{sec:kdv}).
\item \emph{Simultaneous uniformity.} \Cref{cor:Kuniform} is uniform in $K$ but not in the grid; \cref{thm:grid} is uniform in the grid but not in $K$. A schedule achieving both is open.
\item \emph{Truncation certificates.} \Cref{thm:analytic} proves a time-uniform truncation order in closed form under $\vartheta<1$, and \cref{cor:certificate} certifies one for the running example beyond that condition, where the lift is not dissipative and $R_P,R_\Delta>1$, but four gaps remain. (a) The finite computations are done in floating point (\cref{rem:verify}). Repeating the majorant computations with directed rounding would make the existence of a $T$-independent $K$ a computer-assisted proof, since the ratio bound beyond degree $3000$ is already explicit (\cref{lem:gasym}). The sharp values of \cref{tab:cert} also need validated quadrature for the $\beta_j$. (b) Taking moduli in the majorants discards cancellations between histories, so the certified radius is about half the true one, and the case $f_2=0.7$ is not certified. (c) The exact Bromwich integrand lives on symmetric tensors of dimension $\binom{n+j-1}{j}$, and the scalar block-norm form loses too much for derivative couplings. Certificates for large grids, such as damped KdV or Burgers at many modes, need an intermediate representation, for example by wavenumber shells. Discretization-independent convergence radii for parabolic problems~\cite{Heinzelreiter2025} suggest that this is possible. (d) Resonant systems need the Poincar\'e--Dulac normal form in place of linearization. The tail bounds decay at the slowest linear rate, so the truncation order for relative accuracy depends on $T$ only through $\norm{x(T)}e^{aT}$ (\cref{rem:liAn-complete,thm:nonres-unif}). (e) The constants of \cref{thm:analytic} are far from sharp: it needs $K\approx106$ where $K=2$ already suffices in practice (\cref{cor:model3-analytic}).
\item \emph{Input, output and scale.} State preparation of the initial data is assumed, observables require repeated sampling, and the compiled instances are small. Fault-tolerant resource estimates at large $n$, compared under a common output contract with LCHS-based~\cite{An2023LCHS,LiAn2026} and PMR-based~\cite{Sabharwal2026} implementations, are needed to assess practical value.
\item \emph{Higher-degree nonlinearities.} \Cref{prop:neumann} holds for any polynomial nonlinearity without constant term; the corresponding multi-way merges remain to be implemented.
\end{enumerate}

\paragraph{Acknowledgments.} S.D.\ acknowledges support from the ARC Training Centre for Future Leaders in Quantum Computing Scholarship, with the Pawsey Research Supercomputing Centre as an industry partner. We have used Anthropic's Opus 5.5 to organize the paper.

\appendix
\section{A sufficient Carleman truncation bound}\label{app:carleman}
Suppose $\norm{e^{tF_1}}_2\le e^{\omega t}$ for $0\le t\le T$, let $b=\norm{F_2}_2$, let $L_\omega(t)=(e^{\omega t}-1)/\omega$ for $\omega\ne0$ and $L_0(t)=t$, and set $\chi(t)=b\rho L_\omega(t)$.
\begin{proposition}\label{prop:carleman}
If $\chi(T)<1$, then $\norm{x(T)-x_K(T)}_2\le\rho e^{\omega T}\chi(T)^K/(1-\chi(T))$.
\end{proposition}
\begin{proof}
Let $u_1(t)=e^{tF_1}x_0$ and $u_j(t)=\int_0^te^{(t-s)F_1}F_2\sum_{a=1}^{j-1}u_a(s)\otimes u_{j-a}(s)\,ds$ for $j\ge2$. By induction $\norm{u_j(t)}_2\le\rho e^{\omega t}\chi(t)^{j-1}$, using $\int_0^te^{\omega s}L_\omega(s)^{j-2}ds=L_\omega(t)^{j-1}/(j-1)$. For $\chi(T)<1$ the series $\sum_ju_j$ converges uniformly on $[0,T]$ and solves the integral form of \eqref{eq:ode}, so by uniqueness it equals $x$. Matching homogeneous degrees gives $x_K=\sum_{j\le K}u_j$, and summing the tail proves the bound.
\end{proof}
If $\chi(T)\ge1$ the bound is unavailable, but this does not imply that the truncation fails. Because $b$ can grow with resolution, the bound is not grid-uniform without further structure.

\input{app_technical}

\input{part_cert_app}

\section{Elementary constructions}\label{app:elementary}
\paragraph{Input preparation.} Conditional $R_y$ rotations with angles $2\arcsin\sqrt{P(u1)/P(u)}$, determined by prefix masses $P(u)$, followed by a diagonal phase operation, prepare $\ket{\hat x_0}$. Zero-mass prefixes use zero angles. Controlled copies keep a fixed relative phase with respect to the uncontrolled branch.
\paragraph{Multiplexed rotations.} For $k$ address bits and angles $\vartheta_a$, let $\eta_u=2^{-k}\sum_a(-1)^{u\cdot a}\vartheta_a$. Applying the rotations in cyclic Gray-code order, interleaved with CX gates controlled by the changing bit, implements the multiplexer with $2^k$ rotations and $2^k$ CX gates before simplification~\cite{Mottonen2004}.
\paragraph{Modular and signed addition.} With the quantum Fourier transform $F_q$ on the target word, the diagonal $\ket{c,r,k}\mapsto e^{2\pi ic\,\mathrm{val}(r)k/2^q}\ket{c,r,k}$ and $F_q^\dagger$, the composition maps $\ket{c,p,r}\mapsto\ket{c,p+c\,\mathrm{val}(r)\bmod2^q,r}$~\cite{Draper2000}. A controlled phase $P(\omega)$ cannot be replaced by a controlled $R_z(\omega)$ without restoring its control-dependent phase.
\paragraph{Reflected and absolute-difference routes.} Route A of \cref{prop:dirichlet} computes $p\leftarrow p+r$, sets the flag by comparison with $N+1$, and applies $p\leftarrow2(N+1)-p$ controlled on the flag. Route B computes $p\leftarrow p-r$, sets the flag from the sign, and negates controlled on the flag. Both maps are reversible given $(r,\phi)$.
\paragraph{Cyclic slot shift.} Moving $X_{a+1}$ to slot $d$, controlled on $a$, is a product of controlled swaps of $q_b$-qubit words, with at most $d-a-1$ word swaps for route position $a$.

\section{QSVT phase conventions}\label{app:qsvt}
With $W_x(x)=\begin{psmallmatrix}x&i\sqrt{1-x^2}\\i\sqrt{1-x^2}&x\end{psmallmatrix}$ and the reflection $R(x)=\begin{psmallmatrix}x&\sqrt{1-x^2}\\\sqrt{1-x^2}&-x\end{psmallmatrix}$ one has $W_x(x)=i\,e^{-i\pi Z/4}R(x)e^{-i\pi Z/4}$. Hence $e^{i\phi_0Z}\prod_{j=1}^{d}[W_xe^{i\phi_jZ}]=i^{d}e^{i\psi_0Z}\prod_j[Re^{i\psi_jZ}]$ with $\psi_0=\phi_0-\pi/4$, $\psi_j=\phi_j-\pi/2$ for $0<j<d$, and $\psi_{d}=\phi_{d}-\pi/4$. Replacing $R$ by alternating $U,U^\dagger$ and $e^{i\psi Z}$ by $e^{i\psi(2\Pi-I)}$ gives the matrix version. Negating all phases conjugates the complex polynomial, so $(i^{d}U_\Psi-(-i)^{d}U_{-\Psi})/(2i)$ projects to $(\operatorname{Im}P)^\diamond$. The odd $1/x$ approximant used here is the Chebyshev interpolant of $c(1-e^{-(x/\epsilon)^2})/x$ with $\epsilon=\delta/3.5$, scaled so that $\max|p|=0.9$; for $\delta=0.2$ our default degree is $105$, with relative error below $10^{-4}$ on $[\delta,1]$, against degree $309$ for the built-in construction of pyqsp at the same condition number.

%% file: part_cert_num.tex
\subsection{Can the truncation order be certified for all times?}\label{sec:q-cert}
We apply \cref{cor:certificate} to the running example, Model~3 with $f_2=0.5$ and $x_0=(1,0.3)$. Its lift is not dissipative from $K=4$ (\cref{sec:ff}), and the existing time-uniform conditions all fail: $R_P\ge11.1$ for every diagonal Lyapunov weight, and $R_\Delta=5.3$. The scripts are listed in \cref{app:certificate}.

\paragraph{Head.} The integrals $\beta_j$ of \cref{thm:bromwich} were evaluated for $2\le j\le40$, with the integrand represented exactly on the symmetric subspace and the frequency integral computed by quadrature. Against the true $\sup_{t\le300}\norm{x^{(j)}(t)}_2$, obtained from the hierarchy \eqref{eq:coef-hierarchy}, $\beta_j$ is an upper bound at every order checked. The ratio $\beta_j/\sup_t\norm{x^{(j)}}$ falls from $1.42$ at $j=3$ to $1.22$ at $j=10$ and $1.10$ at $j=25$ (\cref{tab:cert}, right). The block-norm form of \eqref{eq:bromwich} has ratio $\beta_{j+1}/\beta_j\to1.115$ and does not converge here.

\paragraph{Tail.} With majorants to degree $D=120$ and the tail closures of \cref{app:certificate}, \cref{thm:linearization} holds with $r_\star=1.36$, $\sigma=(1.879,1.303)$ and $\norm{\bar X}_2\le7.41$. The certified tail beyond $J=40$ is $\norm{\bar X}_2r_\star^{-40}/(r_\star-1)=9.4\times10^{-5}$.

\paragraph{Certificate.} \Cref{tab:cert} (left) compares \eqref{eq:certificate} with the true error. The certified bound holds for all $t\ge0$ and is within a factor $1.7$--$1.9$ of the truth at every $K$. The entrywise bound of \cref{prop:timeuniform} is $17$ to $7\times10^3$ times weaker, and the existing conditions certify nothing.

\begin{table}[t]
\centering\small
\caption{Time-uniform truncation certificate for the running example (Model~3, $f_2=0.5$). Left: \cref{cor:certificate} with $J=40$, $r_\star=1.36$, $\norm{\bar X}_2\le7.41$, against the true error and \cref{prop:timeuniform}. Right: the Bromwich integrals against the true coefficient bounds, and the Cauchy bound $\norm{\bar X}_2r_\star^{-j}$ used for the tail.}
\label{tab:cert}
\begin{tabular}{@{}r@{\hspace{6pt}}lll@{}}
\toprule
$K$ & true $\sup_{t\le60}$ & certified, all $t$ & \cref{prop:timeuniform}\\
\midrule
2 & $0.112$ & $0.201$ & $3.4$\\
3 & $0.0366$ & $0.0689$ & $9.2$\\
4 & $0.0159$ & $0.0276$ & $10.5$\\
5 & $0.00591$ & $0.0106$ & $26.3$\\
6 & $0.00250$ & $0.00432$ & $32.2$\\
\bottomrule
\end{tabular}\hspace{14pt}
\begin{tabular}{@{}r@{\hspace{6pt}}llll@{}}
\toprule
$j$ & $\sup_t\norm{x^{(j)}}_2$ & $\beta_j$ & ratio & $\norm{\bar X}r_\star^{-j}$\\
\midrule
3 & $9.29\times10^{-2}$ & $1.32\times10^{-1}$ & $1.42$ & $2.95$\\
5 & $1.28\times10^{-2}$ & $1.70\times10^{-2}$ & $1.33$ & $1.59$\\
10 & $1.31\times10^{-4}$ & $1.61\times10^{-4}$ & $1.22$ & $0.34$\\
15 & $1.48\times10^{-6}$ & $1.73\times10^{-6}$ & $1.16$ & $7.4\times10^{-2}$\\
20 & $1.70\times10^{-8}$ & $1.91\times10^{-8}$ & $1.12$ & $1.6\times10^{-2}$\\
25 & $1.94\times10^{-10}$ & $2.13\times10^{-10}$ & $1.10$ & $3.4\times10^{-3}$\\
\bottomrule
\end{tabular}
\end{table}

\paragraph{Attempt to falsify.} \Cref{thm:linearization} claims $\norm{x(t;\varepsilon)}_2\le7.41$ for every complex $|\varepsilon|\le1.36$ and every $t\ge0$. We integrated the equation with complex data $\varepsilon x_0$ on circles $|\varepsilon|\in\{0.5,1,1.2,1.3,1.36\}$, $720$ phases each, to $t=1000$. The largest norms were $0.52$, $1.11$, $1.44$, $1.64$ and $1.77$, with no blow-up. At $|\varepsilon|=1.36$ this is consistent with the intermediate bound $\sum_j\beta_j1.36^j=2.68$. The true radius is about $2.45$. Both the decay $\beta_{j+1}/\beta_j\approx0.41$ and the growth of complex solutions near $|\varepsilon|\approx2.4$ point to it. The certified radius is therefore conservative by a factor of about $1.8$, because taking moduli in \eqref{eq:hrec}--\eqref{eq:grec} discards cancellations between histories.

\paragraph{Other cases.} For $f_2=0.3$ the certificate gives $r_\star=1.98$ and $\norm{\bar X}_2\le5.39$. For $f_2=0.7$, whose lift is non-dissipative from $K=2$, the head is tight: the bounds $0.514$, $0.142$ and $0.043$ at $K=2,4,6$ compare with true errors $0.234$, $0.065$ and $0.020$. The majorants then do not reach $r_\star>1$, so the tail is not certified. For damped KdV with $m=4$, the exact $\beta_j$ for $j\le9$ decrease by a factor of about $12$ per order. With a geometric extrapolation of the tail, the resulting bounds $9.4\times10^{-4}$, $4.6\times10^{-5}$, $5.1\times10^{-6}$ and $3.0\times10^{-7}$ at $K=2$--$5$ are within a factor of $3$ of the true errors (\cref{tab:timeuniform}). This is not a certificate. The majorants for eight modes have not been computed, and the block-norm form loses a factor of about $5$ per order.

%% file: app_technical.tex
\section{Error and cost lemmas}\label{app:technical}
\begin{lemma}[Rotation errors]\label{lem:roterr}
For $\sigma\in\{y,z\}$, $\norm{R_\sigma(\hat\vartheta)-R_\sigma(\vartheta)}=2|\sin((\hat\vartheta-\vartheta)/4)|\le|\hat\vartheta-\vartheta|/2$. The encoding $R_y(\theta)R_z(2\phi)R_y(\theta)$ therefore has error at most $|\Delta\theta|+|\Delta\phi|$, and an address-controlled rotation has error equal to the maximum over its addresses.
\end{lemma}
\begin{proof}
$R_\sigma(\hat\vartheta)R_\sigma(\vartheta)^\dagger=R_\sigma(\Delta)$ has eigenvalues $e^{\mp i\Delta/2}$. The second claim follows by telescoping the product, and the third because address control yields a block-diagonal operator.
\end{proof}
Since $\vartheta=2\arccos t$ has unbounded derivative at $t=\pm1$, rounding a normalized amplitude to fixed precision does not bound the angle error; angle precision must be budgeted through \cref{lem:roterr}.

\begin{lemma}[Lipschitz encoding with slack]\label{lem:slack}
If every scale in \eqref{eq:scales} or \cref{thm:grid} is multiplied by $2$, every encoded amplitude satisfies $|h|\le1/2$. For $|h|,|\hat h|\le1/2$ the encoding $U(h)=R_y(\theta)R_z(2\phi)R_y(\theta)$ of \eqref{eq:amp} satisfies $\norm{U(\hat h)-U(h)}\le3|\hat h-h|$. The slack multiplies the branch scale of degree $\ell$ by at most $2^\ell$.
\end{lemma}
\begin{proof}
On the disk $|h|\le1/2$: $|\partial\phi/\partial\operatorname{Im}h|\le(1-\frac14)^{-1/2}=2/\sqrt3$. With $u=\operatorname{Re}h/(1-\operatorname{Im}^2h)^{1/2}$ we have $|u|\le1/\sqrt3$, $|d\theta/du|\le(1-\frac13)^{-1/2}=\sqrt{3/2}$, $|\partial u/\partial\operatorname{Re}h|\le2/\sqrt3$ and $|\partial u/\partial\operatorname{Im}h|\le\frac14(3/4)^{-3/2}=2/(3\sqrt3)$. Hence $|\Delta\theta|\le\sqrt{3/2}\,(4/3+4/27)^{1/2}|\Delta h|\le1.50|\Delta h|$ and $|\Delta\phi|\le1.16|\Delta h|$ by the mean-value theorem on the convex disk, and \cref{lem:roterr} gives $\norm{\Delta U}\le|\Delta\theta|+|\Delta\phi|\le3|\Delta h|$. Each branch of degree $\ell$ passes through $\ell$ rotations.
\end{proof}
\paragraph{Arithmetic model.} Each rotation is realized by reversibly computing, from the node index and the eigenvalue-sum and label registers, the amplitude $h$ and then the angles $(\theta,\phi)$ in $\tau$-bit fixed point; applying $\tau$ bit-controlled $R_y$ and $R_z$ rotations with fixed angles $2^{-k}$; and uncomputing. The elementary functions needed are a constant number of multiplications, one complex division, square roots (for the weights), $\sin$ (for eigenvalues and coupling coefficients), and $\arcsin$ and $\arccos$. Reversible fixed-point circuits for these have gate counts polynomial in $\tau$~\cite{Bhaskar2016,Haner2018}; we write $C_{\rm ar}(\tau)$ for their combined cost and $C_\lambda(\tau)$ for the cost of one eigenvalue evaluation. Loading $z_m$ and $w_m$ costs $O(M\tau)$ gates. We assume that $h$ is computed to absolute error $\epsilon_h\le C_h2^{-\tau}$ with $C_h$ independent of the grid; this is justified here because every denominator is bounded below by $c_mZ_m$ (\cref{thm:grid}), and every numerator and weight is a Lipschitz function of its arithmetic inputs once intermediate quantities carry $\lceil\log_2n\rceil+O(1)$ integer bits.

\begin{lemma}[Contour weight sum]\label{lem:WM}
For the parabolic rule of~\cite{WeidemanTrefethen2007}, $z(\vartheta)=(M/T)(0.1309-0.1194\vartheta^2+0.25i\vartheta)$ with midpoint nodes on $[-\pi,\pi]$,
\[
W_M\le\frac{0.791}{T}e^{0.1309M}\Big(1+\sqrt{M/1.5004}\Big).
\]
\end{lemma}
\begin{proof}
$|w_m|=|e^{Tz_m}||z'(\vartheta_m)|/M$ and $|z'|\le(M/T)\max_{|\vartheta|\le\pi}|-0.2388\vartheta+0.25i|\le0.791M/T$. Moreover $|e^{Tz_m}|=e^{0.1309M}e^{-0.1194M\vartheta_m^2}$, and for a unimodal function sampled with spacing $2\pi/M$, $\sum_mf(\vartheta_m)\le\max f+\frac{M}{2\pi}\int f$, where $\int_\R e^{-0.1194M\vartheta^2}d\vartheta=\sqrt{\pi/(0.1194M)}$.
\end{proof}

\paragraph{Certifying the contour error.} The suprema $\Delta_\ell$ in \cref{thm:certified} can be certified numerically: on a grid of spacing $\Delta$ over $[a,0]$, $\sup|f|\le\max_{\rm grid}|f|+\frac\Delta2\sup|f'|$, and $|f'|$ is bounded analytically by $\ell\sum_m|w_m|\dist(z_m,[a,0])^{-(\ell+1)}+T^\ell/(\ell-1)!$ for $f=(R_M^{(\ell-1)}-T^{\ell-1}e^{T\cdot})/(\ell-1)!$.

\paragraph{Observables.} For a projector $\Pi$ and nonzero $v,x$, projecting $x-v$ onto the orthogonal complement of $v$ gives
\begin{equation}\label{eq:obs}
\Big|\frac{v^\dagger\Pi v}{\norm v_2^2}-\frac{x^\dagger\Pi x}{\norm x_2^2}\Big|\le\min\Big\{1,\frac{\norm{v-x}_2}{\norm x_2}\Big\}.
\end{equation}
If the systematic bias is at most $b_{\rm obs}<\epsilon_{\rm obs}$, then $\lceil\log(2/\zeta)/[2(\epsilon_{\rm obs}-b_{\rm obs})^2]\rceil$ accepted samples suffice at confidence $1-\zeta$ by Hoeffding's inequality.

%% file: part_cert_app.tex
\section{Closing the majorant tails}\label{app:certificate}
This appendix gives the inequalities used to verify \eqref{eq:cert-hyp} from finitely many computed coefficients, and the parameters for Model~3. Write $\eta_d(s)=\max_q\sum_{|\alpha|=d}\hat h_{q,\alpha}s^\alpha$, $\Gamma_d(v)=\max_q\sum_{|\alpha|=d}\hat g_{q,\alpha}v^\alpha$ and $\beta_F=\max_q\sum_{p,r}|(F_2)_{q,pr}|$.

\begin{lemma}[Gap growth for Model~3]\label{lem:gap}
For $\lambda_1=-\eta-i$ with $0\le\eta\le1$ and $\lambda_2=-2$, $|\Delta_{q,\alpha}|\ge\frac{2}{\sqrt5}(|\alpha|-1)$ for all $q$ and $|\alpha|\ge2$.
\end{lemma}
\begin{proof}
Write $\alpha=(k,l)$ and $d=|\alpha|-1$. For $q=1$ and $k\ge1$, $\Delta=(k-1)\lambda_1+l\lambda_2$ has $|\operatorname{Im}\Delta|=k-1$ and $|\operatorname{Re}\Delta|\ge2l$, so $|\Delta|^2\ge u^2+4l^2$ with $u+l=d$, $u=k-1\ge0$. The minimum of $u^2+4l^2$ on this line is $4d^2/5$. For $q=1$ and $k=0$, $|\Delta|\ge2l-\eta\ge\frac2{\sqrt5}(l-1)$. For $q=2$ and $l\ge1$, $|\Delta|^2\ge k^2+4(l-1)^2\ge4d^2/5$. For $q=2$ and $l=0$, $|\operatorname{Im}\Delta|=k=d+1$.
\end{proof}

\begin{lemma}[Tail of $\hat h$]\label{lem:htail}
Suppose $|\Delta_{q,\alpha}|\ge\gamma(|\alpha|-1)$ for $|\alpha|>D$, and that $\eta_d(s)\le A\theta^d/d^2$ for $1\le d\le D$ with $0<\theta\le1$. If $C\beta_FA\le\gamma D$ with $C=2\zeta(2)+2<5.3$, then $\eta_d(s)\le A\theta^d/d^2$ for all $d\ge1$. In particular, $\sum_{d>D}\eta_d(s)\le A\theta^{D+1}/((D+1)^2(1-\theta))$ if $\theta<1$, and $\sum_{d>D}\eta_d(s)\le A/D$ if $\theta=1$.
\end{lemma}
\begin{proof}
Multiplying \eqref{eq:hrec} for the majorants by $s^\alpha$ and summing over $|\alpha|=d$ gives $\eta_d\le\beta_F\,(\min_{|\alpha|=d}|\Delta_{q,\alpha}|)^{-1}\sum_{d_1+d_2=d}\eta_{d_1}\eta_{d_2}$. Using $1/(d_1d_2)=(1/d)(1/d_1+1/d_2)$, one gets $\sum_{d_1+d_2=d}(d_1d_2)^{-2}=d^{-2}\big(2\sum_{i<d}i^{-2}+4H_{d-1}/d\big)\le C/d^2$, since $H_{d-1}/d\le1/2$. For $d>D$ the induction hypothesis then gives $\eta_d\le\beta_FA^2C\theta^d/(\gamma(d-1)d^2)\le A\theta^d/d^2$.
\end{proof}

\begin{lemma}[Tail of $\hat g$]\label{lem:gtail}
Let $v>0$ with $v\ge r_\star|x_0|$ componentwise, write $\Gamma_{q,d}(v)=\sum_{|\alpha|=d}\hat g_{q,\alpha}v^\alpha$, $\Gamma_d(v)=\max_q\Gamma_{q,d}(v)$, and
\begin{equation}\label{eq:rhotilde}
\tilde\rho_d(v)=\max_{q}\ \max_{|\alpha'|=d-1}\ \sum_{\substack{p,r,s\\ \alpha'_p>0}}\frac{\alpha'_p\,|(F_2)_{p,rs}|\,v_rv_s}{v_p\,|\Delta_{q,\alpha'-e_p+e_r+e_s}|}.
\end{equation}
Then $\Gamma_d(v)\le\tilde\rho_d(v)\,\Gamma_{d-1}(v)$. If $\tilde\rho_d(v)\le\bar\rho<1$ for all $d>D$, then for each $q$
\[
\hat g_q(r_\star|x_0|)\le\sum_{d=1}^{D}\Gamma_{q,d}(v)+\Gamma_D(v)\frac{\bar\rho}{1-\bar\rho}.
\]
\end{lemma}
\begin{proof}
In \eqref{eq:grec} each $\alpha'$ of degree $d-1$ feeds $\alpha=\alpha'-e_p+e_r+e_s$ with $v^\alpha=v^{\alpha'}v_rv_s/v_p$, and each contribution keeps its own divisor $\Delta_{q,\alpha}$. Summing the majorant recursion against $v^\alpha$ and exchanging the sums gives $\Gamma_{q,d}\le\tilde\rho_d\,\Gamma_{d-1}$, hence the first claim. The second follows from $r_\star|x_0|\le v$, the finite head of component $q$, and the geometric series for the remaining tail.
\end{proof}
Replacing every divisor in \eqref{eq:rhotilde} by a common minimum gives a valid but generally larger ratio. The next lemma bounds $\tilde\rho_d$ explicitly for all large $d$, so no asymptotic estimate is needed.

\begin{lemma}[Explicit ratio bound for large degree, Model~3]\label{lem:gasym}
For Model~3, let $\kappa_p(v)=v_p^{-1}\sum_{r,s}|(F_2)_{p,rs}|v_rv_s$, $R=(\kappa_1^2+\kappa_2^2/4)^{1/2}$, $\gamma=2/\sqrt5$, and $c=4\max_q|\lambda_q|$. Then for every $d$ with $\gamma(d-1)>c$,
\[
\tilde\rho_d(v)\le\frac{R}{1-c/(\gamma(d-1))}.
\]
\end{lemma}
\begin{proof}
Write $\alpha'=(k,l)$ and $n=k+l=d-1$. Every divisor in \eqref{eq:rhotilde} is $\Delta=k\lambda_1+l\lambda_2+c'$ with $c'=-\lambda_p+\lambda_r+\lambda_s-\lambda_q$, so $|c'|\le c$. Since $\operatorname{Re}\lambda_1\le0$, $|k\lambda_1+l\lambda_2|^2=(\eta k+2l)^2+k^2\ge k^2+4l^2$, and $\sqrt{k^2+4l^2}\ge\gamma n$. Hence $|\Delta|\ge\sqrt{k^2+4l^2}-c$. The numerator of \eqref{eq:rhotilde} sums to $k\kappa_1+l\kappa_2\le R\sqrt{k^2+4l^2}$ by the Cauchy--Schwarz inequality for the vectors $(k,2l)$ and $(\kappa_1,\kappa_2/2)$. Therefore $\tilde\rho_d\le R\sqrt{k^2+4l^2}/(\sqrt{k^2+4l^2}-c)=R/(1-c/\sqrt{k^2+4l^2})\le R/(1-c/(\gamma n))$.
\end{proof}

\paragraph{Parameters for Model~3.} With $f_2=0.5$: $D=120$, $\theta=0.995$, $\beta_F\le1$ (the true value is $0.75$) and $\gamma=2/\sqrt5$ by \cref{lem:gap}. In the computation we used the constant $6.7$ in place of $C$, which is more conservative. The auxiliary radius is $v=(1.36,0.53)\ge r_\star|x_0|=(1.36,0.408)$ and the induction constant is $A=13.22$, so $6.7\,\beta_FA=88.6\le\gamma D=107.3$. The values were $r_\star=1.36$, $\sigma=(1.879,1.303)$ and $s=1.02\,\sigma$. Here $\norm{\bar X}_2\le7.41$ is evaluated as $\norm{\hat h(s)}_2\ge\norm{\hat h(\sigma)}_2$.

\emph{Ratio bound.} With this $v$, $\kappa_1=0.265$, $\kappa_2=1.8774$ and $R<0.976$. The ratio \eqref{eq:rhotilde} was evaluated for $121\le d\le3000$, with maximum $0.9805$, so $\bar\rho=0.981$. For $d\ge3001$, \cref{lem:gasym} with $c=8$ (since $\max_q|\lambda_q|=2$) and $\gamma>0.89$ gives $\tilde\rho_d<0.976/(1-8/(0.89\cdot3000))<0.979<\bar\rho$. The ratio condition therefore holds for every $d>D$, and no asymptotic estimate is used. What remains for a computer-assisted proof is to repeat the finite computations with directed rounding (\cref{rem:verify}).

%% file: main.bbl
\begin{thebibliography}{99}\small
\bibitem{HHL2009} A.~W. Harrow, A. Hassidim, S. Lloyd, Quantum algorithm for linear systems of equations, \emph{Phys. Rev. Lett.} \textbf{103}, 150502 (2009).
\bibitem{Berry2017} D.~W. Berry, A.~M. Childs, A. Ostrander, G. Wang, Quantum algorithm for linear differential equations with exponentially improved dependence on precision, \emph{Commun. Math. Phys.} \textbf{356}, 1057 (2017).
\bibitem{GSLW2019} A. Gily\'en, Y. Su, G.~H. Low, N. Wiebe, Quantum singular value transformation and beyond, in \emph{Proc. 51st ACM STOC} (2019), pp.~193--204.
\bibitem{An2023LCHS} D. An, J.-P. Liu, L. Lin, Linear combination of Hamiltonian simulation for nonunitary dynamics with optimal state preparation cost, \emph{Phys. Rev. Lett.} \textbf{131}, 150603 (2023).
\bibitem{Liu2021} J.-P. Liu, H.~{\O}. Kolden, H.~K. Krovi, N.~F. Loureiro, K. Trivisa, A.~M. Childs, Efficient quantum algorithm for dissipative nonlinear differential equations, \emph{PNAS} \textbf{118}, e2026805118 (2021).
\bibitem{Krovi2023} H. Krovi, Improved quantum algorithms for linear and nonlinear differential equations, \emph{Quantum} \textbf{7}, 913 (2023).
\bibitem{Costa2025} P.~C.~S. Costa, P. Schleich, M.~E.~S. Morales, D.~W. Berry, Further improving quantum algorithms for nonlinear differential equations via higher-order methods and rescaling, \emph{npj Quantum Inf.} \textbf{11}, 141 (2025).
\bibitem{Jennings2025} D. Jennings, K. Korzekwa, M. Lostaglio, A.~T. Sornborger, Y. Subasi, G. Wang, Quantum algorithms for general nonlinear dynamics based on the Carleman embedding, arXiv:2509.07155 (2025).
\bibitem{Wu2024} H.-C. Wu, J. Wang, X. Li, Quantum algorithms for nonlinear dynamics: revisiting Carleman linearization with no dissipative conditions, arXiv:2405.12714 (2024).
\bibitem{Amini2022} A. Amini, C. Zheng, Q. Sun, N. Motee, Carleman linearization of nonlinear systems and its finite-section approximations, arXiv:2207.07755 (2022).
\bibitem{ForetsPouly2017} M. Forets, A. Pouly, Explicit error bounds for Carleman linearization, arXiv:1711.02552 (2017).
\bibitem{MauroyMezic2016} A. Mauroy, I. Mezi\'c, Global stability analysis using the eigenfunctions of the Koopman operator, IEEE Trans.\ Automat.\ Control 61, 3356--3369 (2016).
\bibitem{NovikauJoseph2025} I. Novikau, I. Joseph, Globalizing the Carleman linear embedding method for nonlinear dynamics, arXiv:2510.15715 (2025).
\bibitem{Heinzelreiter2025} B. Heinzelreiter, J.~W. Pearson, Carleman linearization of parabolic PDEs: well-posedness, convergence, and efficient numerical methods, arXiv:2510.00722 (2025).
\bibitem{Boreale2026} M. Boreale, L. Collodi, New convergence results for Carleman linearization, arXiv:2606.24473 (2026).
\bibitem{Wang2026pivot} K. Wang, Z. Jia, S. Veerapaneni, Z. Ding, Quantum algorithms for nonlinear differential equations via pivot-shifted Carleman linearization, arXiv:2605.20071 (2026).
\bibitem{LiAn2026} Y. Li, D. An, Fast-forwarding quantum algorithms for weakly nonlinear dissipative differential equations and beyond, arXiv:2608.25822 (2026).
\bibitem{Sabharwal2026} H. Sabharwal, A. Kalev, I. Hen, Quantum algorithm for differential equations via permutation matrix representation with application to the Burgers equation, arXiv:2608.19508 (2026).
\bibitem{Takahira2020} S. Takahira, A. Ohashi, T. Sogabe, T.~S. Usuda, Quantum algorithm for matrix functions by Cauchy's integral formula, \emph{Quantum Inf. Comput.} \textbf{20}, 14 (2020).
\bibitem{Takahira2021} S. Takahira, A. Ohashi, T. Sogabe, T.~S. Usuda, Quantum algorithms based on the block-encoding framework for matrix functions by contour integrals, \emph{Quantum Inf. Comput.} \textbf{22}, 965 (2021).
\bibitem{Tong2021} Y. Tong, D. An, N. Wiebe, L. Lin, Fast inversion, preconditioned quantum linear system solvers, fast Green's-function computation, and fast evaluation of matrix functions, \emph{Phys. Rev. A} \textbf{104}, 032422 (2021).
\bibitem{JiangAn2026} S. Jiang, D. An, Contour-integral based quantum eigenvalue transformation: analysis and applications, arXiv:2601.11959v3 (2026).
\bibitem{Wang2025CBMD} C. Wang, H.-Y. Liu, C. Xue, X.-N. Zhuang, M. Dou, Z.-Y. Chen, G.-P. Guo, Quantum simulation of non-Hermitian special functions and dynamics via contour-based matrix decomposition, arXiv:2511.10267 (2025).
\bibitem{Rugh1981} W.~J. Rugh, \emph{Nonlinear System Theory: The Volterra/Wiener Approach} (Johns Hopkins University Press, 1981).
\bibitem{WeidemanTrefethen2007} J.~A.~C. Weideman, L.~N. Trefethen, Parabolic and hyperbolic contours for computing the Bromwich integral, \emph{Math. Comp.} \textbf{76}, 1341 (2007).
\bibitem{deBoor2005} C. de Boor, Divided differences, \emph{Surv. Approx. Theory} \textbf{1}, 46 (2005).
\bibitem{Higham2008} N.~J. Higham, \emph{Functions of Matrices: Theory and Computation} (SIAM, 2008).
\bibitem{Mottonen2004} M. M\"ott\"onen, J.~J. Vartiainen, V. Bergholm, M.~M. Salomaa, Quantum circuits for general multiqubit gates, \emph{Phys. Rev. Lett.} \textbf{93}, 130502 (2004).
\bibitem{GroverRudolph2002} L. Grover, T. Rudolph, Creating superpositions that correspond to efficiently integrable probability distributions, arXiv:quant-ph/0208112 (2002).
\bibitem{Bhaskar2016} M.~K. Bhaskar, S. Hadfield, A. Papageorgiou, I. Petras, Quantum algorithms and circuits for scientific computing, \emph{Quantum Inf. Comput.} \textbf{16}, 197 (2016).
\bibitem{Haner2018} T. H\"aner, M. Roetteler, K.~M. Svore, Optimizing quantum circuits for arithmetic, arXiv:1805.12445 (2018).
\bibitem{Gleinig2021} N. Gleinig, T. Hoefler, An efficient algorithm for sparse quantum state preparation, in \emph{Proc. 58th ACM/IEEE Design Automation Conference} (2021).
\bibitem{Klappenecker2001} A. Klappenecker, M. R\"otteler, Discrete cosine transforms on quantum computers, in \emph{Proc. 2nd Int. Symp. Image and Signal Processing and Analysis} (IEEE, 2001).
\bibitem{Draper2000} T.~G. Draper, Addition on a quantum computer, arXiv:quant-ph/0008033 (2000).
\bibitem{Martyn2021} J.~M. Martyn, Z.~M. Rossi, A.~K. Tan, I.~L. Chuang, Grand unification of quantum algorithms, \emph{PRX Quantum} \textbf{2}, 040203 (2021).
\bibitem{Dong2021} Y. Dong, X. Meng, K.~B. Whaley, L. Lin, Efficient phase-factor evaluation in quantum signal processing, \emph{Phys. Rev. A} \textbf{103}, 042419 (2021).
\end{thebibliography}
